\documentclass[11pt]{article}

\usepackage[margin=1in]{geometry}
\usepackage{amsmath,amssymb,amsthm}
\usepackage{booktabs}
\usepackage{array}
\usepackage{graphicx}
\usepackage{hyperref}
\usepackage{microtype}
\usepackage{xcolor}
\usepackage{xurl}
\hypersetup{
  colorlinks=true,
  linkcolor=blue!60!black,
  citecolor=teal!70!black,
  urlcolor=blue!60!black
}

\newtheorem{theorem}{Theorem}
\newtheorem{lemma}{Lemma}[section]

\newtheorem{proposition}{Proposition}[section]
\theoremstyle{definition}

\theoremstyle{remark}
\newtheorem{remark}{Remark}[section]

\newcommand{\F}{\mathbb{F}}
\newcommand{\GF}{\mathrm{GF}}
\newcommand{\Tr}{\operatorname{Tr}}
\newcommand{\Norm}{\operatorname{N}}
\newcommand{\rank}{\operatorname{rank}}
\newcommand{\PG}{\mathrm{PG}}
\newcommand{\PGL}{\mathrm{PGL}}
\newcommand{\GL}{\mathrm{GL}}

\title{Exact Bit-Level Trace-Repair Bandwidth on a Baer Subline, with Applications to Multi-Site Maximally Recoverable Grid Codes}
\author{James Kurz \\ \textit{Filecoin Foundation} \\ \texttt{james@fil.org}}
\date{January 2027 (Version 2)}

\begin{document}

\maketitle

\begin{abstract}
Trace repair lets a helper transmit fewer bits than its stored symbol holds. We determine exact bit-level vs.\ subfield-symbol optima for an infinite family of standard Reed--Solomon (GRS) and off-conic MDS codes on a Baer subline, and prove characteristic~$2$ is exponentially unique. For $q = 2^s$ ($s \ge 3$), consider the $[q+2, q-1]$ MDS code over $\F_{q^2}$ on $\mathbb{P}^1(\F_q)$ plus \emph{any} off-subline point $u_T \in \F_{q^2}\setminus\F_q$ (GRS) or an off-conic point (non-GRS). Every all-helper $\F_2$-linear scheme downloads at least $P_1^*(s) = (2s-1)2^{s-1} + s$ bits total, and at least $B_{\mathrm{unt}}^*(s) = (2s-1)2^{s-1} - s$ bits across any $(q-1)$-subset $A \subset \mathbb{P}^1(\F_q)$; both are attained for every target by a trace-adjoint map $\Gamma$ via $u_0 = x_T/\sqrt{\Norm(x_T)}$, an Artin--Schreier identity, and $\mathrm{Stab}_{\PGL(2,q)}(u_T)$, saving $2^{s-1} - s$ bits over $\F_q$-linear repair. While $Q^+(3,q)$ rigidity closes the $1$-bit Grassmann slack on $B_{\mathrm{unt}}^*(s)$ for all $s \ge 3$, we prove analytically that row- and null-space mixed-alphabet Delsarte LPs for this partial-column objective leave $B_{\mathrm{unt}}^*(s)-1$ feasible. In every odd characteristic $p \ge 3$, rank-$1$-free Gauss-sum rigidity, projective caps, and bucketed Ellenberg--Gijswijt bounds prove unconditionally an exponential collapse $S^*(p, s) \le \max(m_2(s-1, p), s + \frac{2}{p}(\sqrt{p\,\Gamma_{p,3}})^s) = O_p(p^{(1-\varepsilon_p)s})$ (vs.\ $2^{s-1}$ at $p=2$), with exact conic optimum $P_1^*(p, 3) = 3p^3 - p + 2$. On $T_{3\times(2^s+1)}(1,1,2)$ grids, a Vieta--M\"obius proof resolves unrestricted MR multipliers and gives $4$-cycle optimum $(2s-1)2^{s-1}+3s$ bits; we also prove a mod-$3$ $\F_{q^t}/\F_q$ dichotomy, shortened-RS anchor bounds, and $84 \le B_{\mathrm{lin}}^*(Z) \le 110$ on $T_{3\times 12}(0,1,2)/\GF(256)$ (Appendix~\ref{app:mrlrc}).
\end{abstract}

\section{Introduction}
\label{sec:intro}

A helper node storing a symbol of $\F_{2^\ell}$ can transmit any number of its bits. Most exact results on scalar linear trace repair~\cite{SPDC2014,GW2017,DM2017,DDKLM2021} operate over an intermediate subfield, where each helper transmits whole symbols of $\F_q$ rather than arbitrary $\F_2$-linear bit projections. This paper gives an infinite family of MDS codes over $\F_{q^2}$ ($q = 2^s$, $s \ge 3$) where both optima are determined in closed form, and they differ: sending individual bits costs $(2s-1)2^{s-1} + s$ bits, whereas sending $\F_q$-symbols costs $s\cdot 2^s$ bits, a strict separation of $2^{s-1} - s$ bits.

This bit-level separation is motivated by geo-distributed cloud storage (such as multi-AZ object stores and Ceph/MinIO clusters) and wide-stripe archival arrays ($n = 17 \to 65 \to 257$), where Maximally Recoverable (MR) $2\text{D}$ grid codes~\cite{GHJY2014,Gopalan2017,GGY2020,BDG2025} and shortened Reed--Solomon (RS) codes must be repaired across geographic regions without migrating existing data or routing traffic through cross-shard intra-site relay proxies. Decentralized storage networks (such as independent storage providers in Filecoin) form one natural deployment instance of the same direct-helper model.

\subsection{Summary of Main Results}
\label{sec:summary}

Throughout, every lower bound and optimality statement is for \emph{$\F_2$-linear} (or $\F_q$-linear, where noted) repair schemes; nonlinear repair schemes~\cite{CT2022} are outside our scope. For multi-site MR grids, we distinguish two cross-site WAN models: the \emph{per-shard direct-helper model} (each surviving remote shard independently transmits its own $\F_2$-linear projection directly to the reconstructor, with no cross-shard relay aggregation) and the \emph{rack-aware site-aggregated model}~\cite{HLSH2019,CB2020} (where a remote site locally combines its surviving shards before WAN egress).

\begin{enumerate}
\item \textbf{Theorem~\ref{thm:baer-all-s} (Abstract Baer-Subline Trace Repair, all $s \ge 3$) and Theorem~\ref{thm:delsarte-all-s} (All-$s$ Analytic Delsarte LP Separation).}
Let $q = 2^s$, $\F = \F_{q^2}$ ($\ell = 2s$), and $U = \{x \in \F^\times : x^{q+1} = 1\}$ ($|U| = q+1$). For the $\le 2$-zeros evaluation family $d_x(v) = \sigma(v) + a(v)x + b(v)x^{-1}$ with bijective target map $t(v) = \alpha a(v) + \beta b(v)$ ($\Norm(\alpha) \neq \Norm(\beta)$), the exact $\F_2$-linear minima over all $q+1$ helpers and over any $q-1$ untouched helpers $A = U \setminus \{x_0, x_d\}$ are
\begin{equation}
\label{eq:intro-opt}
P_1^*(s) = s(q+1) - \frac{q}{2} = (2s-1)2^{s-1} + s, \qquad
B_{\mathrm{unt}}^*(s) = s(q-1) - \frac{q}{2} = (2s-1)2^{s-1} - s.
\end{equation}
Both optima are attained simultaneously by an explicit trace-adjoint map $\Gamma(u^2 + u + \varepsilon\sqrt{\delta}) = u^2 + \varepsilon\theta$ rotated by $u_0 \in U$. While Grassmann kernel counting is exact for $P_1^*(s)$, it leaves a $1$-bit slack on $B_{\mathrm{unt}}^*(s)$ for every $s \ge 3$; we remove that $1$-bit slack uniformly and without computer assistance for all $s \ge 3$ via a $Q^+(3,q)$ hyperbolic-quadric regulus rigidity lemma (Lemma~\ref{lem:rigidity}). Theorem~\ref{thm:delsarte-all-s} proves \emph{analytically for every $s \ge 3$} (via a closed-form bivariate Krawtchouk dual and $10$ explicit nonnegative integer polynomials in $r = 2^{s-3}$) that the forbidden $(B_{\mathrm{unt}}^*(s)-1)$-bit profile satisfies the row-space and complementary null-space mixed-alphabet Delsarte LP relaxations (along with their ordered-support lifts and flattened binary Griesmer test), demonstrating unconditionally that $Q^+(3,q)$ geometry strictly surpasses these LP relaxations.

\item \textbf{Theorem~\ref{thm:mr-dichotomy} and Theorem~\ref{thm:normone-mr} (Unrestricted Norm-One MR Dichotomy and Exact Per-Shard $4$-Cycle Optimality, all even $s \ge 4$).}
Building on the $q = 16^a$ subfamily of Norm-One MR grids introduced in companion work~\cite{Kurz2026Grid}, Theorem~\ref{thm:mr-dichotomy} resolves maximal recoverability across all $s \ge 2$ for \emph{completely unrestricted} multipliers $(\lambda, \mu) \in (\F_{q^2} \setminus \{0, 1\})^2$ (removing any subfield assumption analytically for all $s \ge 3$ via a Vieta--M\"obius theta-core proof, with $s = 2$ necessity verified across all $182$ unequal ordered pairs out of $196$ total pairs): MR holds if and only if $s \ge 2$ is even and $\{\lambda, \mu\} = \F_4 \setminus \F_2$. For every even $s \ge 4$, combining Column-Parity Absorption, cleaned target coordinates, and a generalized-$k$ chord plus triple-injectivity reduction proves exact global optimality across all per-shard $\F_2$-linear $4$-cycle repair schemes:
\begin{equation}
\label{eq:intro-total}
\mathrm{Total}^*_{\textup{per-shard}\,\F_2}(s) = (2s-1)2^{s-1} + 3s
\end{equation}
($60/68$ bits at $s=4$, $358/370$ at $s=6$, $1{,}928/1{,}944$ at $s=8$), contrasted with the $2s$-bit single-target and $6s$-bit completed $4$-cycle optima under rack-aware site aggregation ($8/24$, $12/36$, $16/48$ bits; Proposition~\ref{prop:rack-pair}).

\item \textbf{Theorem~\ref{thm:mobius-sep} and Theorem~\ref{thm:on-conic-uncond} (M\"obius Pullback to Off-Conic Non-GRS and Standard On-Conic $[q+2,q-1]$ GRS Codes, all $s \ge 3$).}
The M\"obius bijection $\phi(u) = (u+\rho)/(u+\rho^q)$ identifies $\mathbb{P}^1(\F_q) \leftrightarrow U$, showing that the $q+1$ helper coordinates form the dual of the extended $[q+1, q-2]$ GRS code on the Baer subline $\mathbb{P}^1(\F_q)$, while adjoining an off-conic target $P_T = (0, \alpha, \beta)$ yields a $[q+2, q-1]$ \emph{non-GRS} MDS code whose target has exact $\F_2$-linear repair bandwidth $P_1^*(s)$ and untouched optimum $B_{\mathrm{unt}}^*(s)$. Crucially, Theorem~\ref{thm:on-conic-uncond} proves \emph{unconditionally} that for \emph{every} $s \ge 3$ and \emph{every} off-subline evaluation point $u_T \in \F_{q^2} \setminus \F_q$ of a standard on-conic $[q+2, q-1]$ GRS code, choosing $\rho \notin \{u_T, u_T^q\}$ and setting the norm-balancing rotation $u_0 := x_T / \sqrt{\Norm(x_T)} \in U$ makes the target map bijective by an Artin--Schreier trace identity $T(y/(y+1)^2) = 0 \neq 1$, while pulling back by $\mathrm{Stab}_{\PGL(2,q)}(u_T)$ rotates the saving set simply transitively across $\mathbb{P}^1(\F_q)$ to concentrate all $q/2$ bit savings inside any prescribed $(q-1)$-subset $A \subset \mathbb{P}^1(\F_q)$ (leaving the remaining two active helpers at $s$ bits each). Hence \emph{standard on-conic $[q+2, q-1]$ GRS codes} inherit both the exact all-helper optimum $P_1^*(s)$ and the exact $(q-1)$-column partial-bandwidth optimum $B_{\mathrm{unt}}^*(s)$ (together with $Q^+(3,q)$ rigidity and Theorem~\ref{thm:delsarte-all-s}'s all-$s$ Delsarte LP separation for that partial-column objective), strictly beating optimal $\F_q$-linear repair by
\[
P_1^{\F_q}(s) - P_1^*(s) = B_{\mathrm{unt}}^{\F_q}(s) - B_{\mathrm{unt}}^*(s) = \mathrm{Total}^{\F_q}(s) - \mathrm{Total}^*(s) = 2^{s-1} - s \text{ bits}
\]
($4, 26, 120$ bits at $s = 4, 6, 8$; asymptotically $1/2$ bit per helper column, or a $1/(2s)$ relative reduction below optimal subfield-linear repair).

\item \textbf{Theorem~\ref{thm:odd-char-capset} (Exponential Odd-Characteristic Cap-Set Collapse, Exact All-Odd-$p$ $s = 3$ Optimum, and Characterization of Characteristic~$2$) and Proposition~\ref{prop:mod3-extensions} (Higher-Degree $\F_{q^t}/\F_q$ Extensions).}
For every odd prime $p \ge 3$ and every $s \ge 3$ (unconditionally covering both off-conic and standard on-conic $[q+2, q-1]$ GRS codes, without computer search), Theorem~\ref{thm:odd-char-capset} proves via rank-$1$-free homogeneous Gauss-sum $Q^+(3,q)$ rigidity, a Norm-Cross-Term Lemma, and bucketed $3$-AP-free Ellenberg--Gijswijt bounds~\cite{EG2017} that total $\F_p$-symbol savings collapse \emph{exponentially} below the Grassmann chord bound:
\[
S^*(p, s) \le \max\!\left(m_2(s - 1, p),\; s + \frac{2}{p}\bigl(\sqrt{p\,\Gamma_{p,3}}\bigr)^s\right) = O_p\!\bigl(p^{(1 - \varepsilon_p)s}\bigr),
\]
where $\Gamma_{p,3} < p$ is the Ellenberg--Gijswijt cap-set base and $\varepsilon_p = \frac{1}{2}(1 - \log_p \Gamma_{p,3}) > 0$ (so $S^*(p, s)/q = O_p(p^{-\varepsilon_p s}) \to 0$ exponentially in every odd characteristic, versus constant $1/2$ in characteristic~$2$). This characterizes $p = 2$ as the \emph{unique} characteristic attaining $S_{\mathrm{chord}}(p, s)$ for all $s \ge 3$, determines the exact optimum $P_1^*(p, 3) = 3p^3 - p + 2$ $\F_p$-symbols for \emph{every} odd prime $p \ge 3$ via an explicit conic construction (matching Bose's $(p+1)$-arc bound~\cite{Bose1947} and recovering $80$ at $p = 3$ analytically), yields the exact ovoid bound $S^*(p, 4) \le p^2 + 1 = S_{\mathrm{chord}}(p, 4) - (p+1)$ at $s = 4$~\cite{Barlotti1955}, and proves unconditional on-conic GRS separation $\ge p - 2$ for all $s \ge 3$. Over higher-degree characteristic-$2$ extensions $\F_{q^t}/\F_q$, Proposition~\ref{prop:mod3-extensions} proves a mod-$3$ dichotomy using a ratio-set direct-sum lemma: $t \equiv 0 \pmod{3}$ yields zero separation ($\F_q$-linear attains the MDS cut-set bound), $t \equiv 2 \pmod{3}$ yields strict separation $\ge 2^{s-1} - s$ bits, and $t \equiv 1 \pmod{3}$ ($t \ge 4$) yields strict separation $\ge 2^s - 2s$ bits, while polynomial multiplication guarantees separation $\ge 2^{s-1} - s$ bits across all redundancies $3 \le r \le 2^{s-1} + 3$.

\item \textbf{Theorem~\ref{thm:anchor-general} (Generalized $(q,\ell,z)$ Anchor Bounds) and Appendix~\ref{app:mrlrc} (3-Site MR-LRC $T_{3\times 12}(0,1,2)/\GF(256)$).}
Extending the anchor method to arbitrary $(q, \ell, N, z)$ yields a closed-form bound $C_{q,\ell,z}(N)$ and a simultaneous-anchor tightening giving $35, 42, 56, 147, 315$ bits on $\mathrm{RS}(14,10)$, $\mathrm{RS}(16,12)$, $\mathrm{RS}(20,16)$ over $\GF(256)$ and $\mathrm{RS}(32,28)$, $\mathrm{RS}(64,60)$ over $\GF(65536)$ directly without LP solvers. Appendix~\ref{app:mrlrc} develops Baer-subline coset intersection bounds ($79$b universal, $82/84$b computer-assisted subfield-coset bounds) and uniform $110$-bit all-site witnesses on the concrete $3$-site MR-LRC $T_{3\times 12}(0,1,2)/\GF(256)$.
\end{enumerate}

\subsection{Related Work and Positioning}
\label{sec:related}

The scalar-MDS linear repair literature builds on the regenerating-code cut-set bound of Dimakis et al.~\cite{Dimakis2010} and the linear repair framework of Shanmugam et al.~\cite{SPDC2014}. Guruswami and Wootters~\cite{GW2017} (STOC~2016 / Trans.~IT~2017) introduced trace-based RS repair and proved a universal counting lower bound. Dau and Milenkovic~\cite{DM2017} (ISIT~2017) refined the integral counting bound ($b_{\mathrm{AVE}}$) and proved exact optimality for families of full-length RS codes, later developed in~\cite{DDKLM2021}; Duursma and Dau~\cite{DD2017} (ITA~2017) exploited projective cross-ratio geometry for low-bandwidth repair of shortened $\mathrm{RS}(14,10)$ codes; Dau, Duursma, and Chu~\cite{DDC2018} analyzed I/O costs; Dau, Duursma, Kiah, and Milenkovic~\cite{DDKM2018} and Mardia, Bartan, and Wootters~\cite{MBW2019} studied centralized multi-failure scalar MDS repair; Tamo, Ye, and Barg~\cite{TYB2018} (FOCS~2017 / Trans.~IT~2019) constructed cut-set-achieving RS codes and proved sub-packetization lower bounds under simultaneous repair; Li, Wang, and Jafarkhani~\cite{LWJ2019} and Berman, Buzaglo, Dor, Shany, and Tamo~\cite{BBDST2022} constructed improved repair schemes on subspace-evaluated RS codes (including $52$-bit repair for a particular $\mathrm{RS}(14,10)/\GF(256)$ code); Shutty and Wootters~\cite{SW2022} studied linear-function recovery; and Dinh et al.~\cite{Dinh2022} (ISIT~2022) derived the GRS equivalence for Intel ISA-L Cauchy codes and tabulated practical schemes for $n \le 16$ (with subsequent heuristic searches in~\cite{Vignesh2026}, I/O studies in~\cite{LXZ2024}, and helper selection in~\cite{KKK2025}). Con and Tamo~\cite{CT2022} (ITCS~2022 / Trans.~IT~2022) demonstrated that nonlinear repair can strictly beat linear repair in certain regimes, which is why all lower bounds in this paper are stated explicitly for $\F_2$-linear (or $\F_q$-linear) schemes. Recently, geometric and LP lower-bound frameworks for MDS array codes have advanced rapidly: Liu and Wu~\cite{LW2026} (Apr.~2026) introduced a projective-counting lower bound and analyzed its attainability via Desarguesian spreads, Wu~\cite{Wu2026} (Apr.~2026) sharpened this to an incidence-multiplicity bound for $r \ge 3$ using field reduction of normal rational curves, and Zhang, Li, and Hu~\cite{ZLH2026} (Oct.~2026) formulated a mixed-alphabet Delsarte linear-programming framework for the bandwidth-subpacketization tradeoff of MDS array codes (evaluated numerically at $\ell = 2$ for $q = 5, 256$ in their paper). Our $Q^+(3,q)$ hyperbolic-quadric regulus rigidity (Theorem~\ref{thm:baer-all-s} and Theorem~\ref{thm:delsarte-all-s}) complements these general MDS array bounds by settling exact bit-level optimality on a concrete infinite Baer-subline family and proving analytically for all $s \ge 3$ a strict separation over mixed-alphabet Delsarte LPs.

For clustered and multi-rack topologies where intra-rack aggregation is free, Hou, Lee, Shum, and Hu~\cite{HLSH2019} and Chen and Barg~\cite{CB2020} established the rack-aware regenerating code model; our Theorem~\ref{thm:normone-mr} and Proposition~\ref{prop:rack-pair} present per-shard direct-helper repair and rack-aware site-aggregated repair side-by-side as a theorem pair. For maximally recoverable codes with locality and grid topologies $T_{m\times n}(a,b,h)$, Gopalan et al.~\cite{GHJY2014,Gopalan2017}, Gopi, Guruswami, and Yekhanin~\cite{GGY2020}, Brakensiek, Dhar, and Gopi~\cite{BDG2025}, and our companion papers~\cite{Kurz2026Gap,Kurz2026Grid} established explicit constructions and field-size bounds, while Holzbaur, Puchinger, Yaakobi, and Wachter-Zeh~\cite{HPYW2021} constructed partial MDS codes with built-in MSR regeneration (requiring code redesign rather than zero-migration repair of existing codes).

\begin{remark}[Scope Split: Theory Paper vs.\ Companion Systems Artifacts]
\label{rem:split}
This manuscript focuses on the coding-theoretic and finite-geometric theory (Theorems~\ref{thm:baer-all-s}--\ref{thm:anchor-general}, Proposition~\ref{prop:mod3-extensions}, and Appendix~\ref{app:mrlrc}). Companion systems artifacts in the public repository, including the buffer-isolated split-slice C11 SIMD codec (\texttt{bench\_normone\_68b.c}, SHA-256 verified on Apple M4~Pro NEON and AMD Zen~5 AVX-512 GFNI) and wide-stripe Intel ISA-L Cauchy $\mathrm{RS}(20,16)$ empirical evaluations, are documented briefly in Section~\ref{sec:artifacts} and deferred for full systems benchmarking to companion systems work.
\end{remark}

\section{Preliminaries, Communication Models, and Column-Parity Absorption}
\label{sec:prelims}

Let $\F = \F_{q^\ell}$ be a degree-$\ell$ extension of a finite field $\F_q$ (in our main theorems, $q=2$ with $\ell = 2s$ and intermediate subfield $\F_{2^s}$, or general prime power $q$ in Section~\ref{sec:anchor}). Let $\Tr_{\F/\F_q}(x) = \sum_{i=0}^{\ell-1} x^{q^i}$ denote the field trace. Because $(x, y) \mapsto \Tr_{\F/\F_q}(xy)$ is a nondegenerate $\F_q$-bilinear pairing, every $\F_q$-basis $(\zeta_0, \dots, \zeta_{\ell-1})$ of $\F$ admits a unique trace-dual basis $(\delta_0, \dots, \delta_{\ell-1})$ satisfying $\Tr_{\F/\F_q}(\zeta_t \delta_u) = \mathbf{1}_{t=u}$, so every $x \in \F$ is recovered from its $\ell$ traces by $x = \sum_{t=0}^{\ell-1} \Tr_{\F/\F_q}(\zeta_t x)\,\delta_t$.

Let $C = \ker_{\F}(H) \subseteq \F^N$ be an $\F$-linear code with dual $C^\perp = \operatorname{RowSpace}_{\F}(H)$, and let $E \subseteq \{0, \dots, N-1\}$ be a recoverable erasure set containing target $i^*$. By the dual characterization of linear exact repair~\cite{GW2017}, an $\F_q$-linear repair scheme recovering $c_{i^*}$ from surviving coordinates $j \notin E$ corresponds to an $\ell$-dimensional $\F_q$-subspace $S \le C^\perp$ such that every $v \in S$ vanishes on $E \setminus \{i^*\}$, the target evaluation $v \mapsto v_{i^*}$ is an $\F_q$-linear isomorphism $S \xrightarrow{\sim} \F$, and each surviving helper $j \notin E$ transmits $b_j = \dim_{\F_q}\{v_j : v \in S\}$ symbols of $\F_q$ (the traces $\Tr_{\F/\F_q}(\beta_{j,r} c_j)$ for an $\F_q$-basis $\{\beta_{j,r}\}$ of $\{v_j : v \in S\}$). For recovering $m_{\mathrm{er}}$ independent erased symbols simultaneously, a joint $\F_q$-linear repair scheme corresponds to an $(m_{\mathrm{er}}\ell)$-dimensional $\F_q$-subspace $V \le C^\perp$ whose restriction to the $m_{\mathrm{er}}$ target coordinates is an $\F_q$-linear isomorphism onto $\F^{m_{\mathrm{er}}}$. (In the repository, the abstract characteristic-$2$ binary trace-recovery identity and the concrete $\GF(256)$ \texttt{0x11d} dual-basis pairing are also checked in pure-kernel Lean~4.20.0 in \texttt{TraceRepair.lean}, $0$ \texttt{sorry}.)

\subsection{Communication Models for Multi-Site MR Grids}
\label{sec:models}

In a multi-site grid topology $T_{m\times n}(a, b, h)$~\cite{Gopalan2017,Kurz2026Grid}, an $m \times n$ codeword array has $m$ geographic sites (rows) and $n$ shards (columns) per site, with $a$ column parities per column, $b$ local row parities per site, and $h$ global parities. When a reconstructor at Site~$0$ repairs erasures using its own local surviving shards plus remote helpers in Sites~$1$ and~$2$, two distinct WAN communication models arise:
\begin{itemize}
\item \textbf{Per-shard direct-helper $\F_2$-linear model:} Local Site-$0$ reads use the intra-site fabric, while each surviving remote shard $(i, j)$ ($i \in \{1, 2\}$) independently computes and transmits its own $b_{i,j} = \dim_{\F_2}\{v_{i,j} : v \in V\}$ linear projection bits directly to the reconstructor, with \emph{no free cross-shard aggregation} across distinct remote shards. The cross-site WAN bandwidth is $\sum_{i \in \{1,2\}} \sum_{(i,j) \notin E} b_{i,j}$ bits per symbol. This models stateless direct-pull cloud object stores (such as multi-AZ object nodes and Ceph/MinIO OSDs exposing stateless read endpoints) as well as decentralized storage networks (such as independent storage providers in Filecoin) where cross-shard relay proxies are avoided.
\item \textbf{Rack-aware site-aggregated model~\cite{HLSH2019,CB2020}:} Surviving shards within each remote site may linearly combine their symbols inside that site at zero WAN cost before transmitting an aggregated bit vector to Site~$0$. As shown in Proposition~\ref{prop:rack-pair}, this reduces WAN traffic from $\Theta(s\cdot 2^s)$ to $O(s)$ bits per symbol when an intra-site aggregation relay coordinates reads across shards in the remote site.
\end{itemize}

\begin{lemma}[Column-Parity Absorption]
\label{lem:absorption}
Let $C \subseteq \F_{2^\ell}^{3\times n}$ be any three-row grid code containing all column parities $C_j : c_{0,j} + c_{1,j} + c_{2,j} = 0$ ($0 \le j < n$), and let $E = \{(0,j_0), (0,j_d), (1,j_0), (1,j_d)\}$ be an erased $4$-cycle repaired at Site~$0$. For any $\F_2$-linear recovery subspace $V \le C^\perp$, replacing each $v \in V$ by $\tilde{v} = v + \sum_{j \notin \{j_0, j_d\}} v_{1,j} C_j \in C^\perp$ leaves all four erased coordinates untouched, zeroes Site~$1$ identically on every untouched column ($\tilde{v}_{1,j} = 0$), sets $\tilde{v}_{2,j} = v_{1,j} + v_{2,j}$, and never increases per-shard WAN bandwidth:
\[
\rank_{\F_2}(\tilde{v}_{2,j}) = \rank_{\F_2}(v_{1,j} + v_{2,j}) \le \rank_{\F_2}(v_{1,j}) + \rank_{\F_2}(v_{2,j}) \qquad (\forall j \notin \{j_0, j_d\}).
\]
\end{lemma}

\begin{proof}
In characteristic~$2$, $C_j$ is supported only on column $j \notin \{j_0, j_d\}$, so adding $v_{1,j} C_j$ preserves $v|_E$, cancels $v_{1,j}$, and maps $(v_{1,j}, v_{2,j}) \mapsto (0, v_{1,j} + v_{2,j})$. Since $\operatorname{span}_{\F_2}\{v_{1,j}+v_{2,j} : v \in V\} \subseteq \operatorname{span}_{\F_2}\{v_{1,j} : v \in V\} + \operatorname{span}_{\F_2}\{v_{2,j} : v \in V\}$, subadditivity of $\F_2$-dimension gives the rank inequality.
\end{proof}

\begin{figure}[t]
\centering
\includegraphics[width=\textwidth]{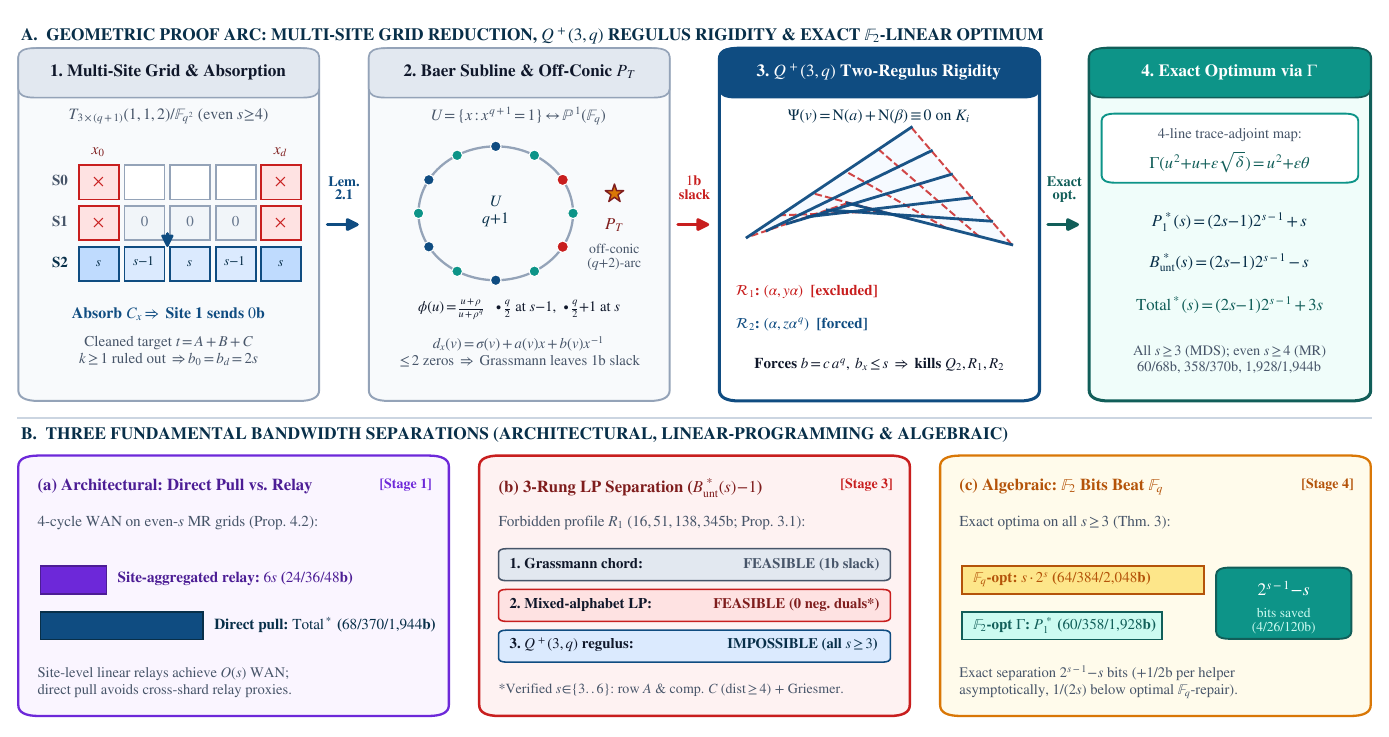}
\caption{\textbf{Top (A):} Four-stage geometric proof arc from the $3$-site Norm-One MR grid $T_{3\times(q+1)}(1,1,2)$ via Column-Parity Absorption (Lemma~\ref{lem:absorption}) and the Baer subline $U \leftrightarrow \mathbb{P}^1(\F_q)$ with off-conic target $P_T$ to $Q^+(3,q)$ two-regulus rigidity (Lemma~\ref{lem:rigidity}), where dashed crimson generators in $\mathcal{R}_1$ (constant second root) are excluded and bold navy generators in $\mathcal{R}_2$ force $b = c\,a^q$ trace schemes, yielding the exact optima attained by $\Gamma$ (Lemma~\ref{lem:gamma-constr}). \textbf{Bottom (B):} Three bandwidth separations contrasted directly: (a) site-aggregated relay ($6s$) vs.\ direct-helper pull ($\mathrm{Total}^*$), (b) the three-rung LP separation where Grassmann counting and the bivariate mixed-alphabet support-enumerator Delsarte LP (Theorem~\ref{thm:delsarte-all-s}) leave $B_{\mathrm{unt}}^*(s)-1$ feasible for all $s \ge 3$ while $Q^+(3,q)$ rigidity eliminates it, and (c) bit-level $\F_2$-linear repair beating optimal $\F_q$-subfield repair by $2^{s-1}-s$ bits (Theorem~\ref{thm:mobius-sep}).}
\label{fig:proof-arch}
\end{figure}

Lemma~\ref{lem:absorption} shows that in the per-shard direct-helper model, minimizing WAN bandwidth reduces without loss of generality to dual subspaces that are Site-$2$-absorbed on all untouched columns ($v_{1,j} = 0$ for all $j \notin \{j_0, j_d\}$; endpoint coordinates $(1, j_0), (1, j_d)$ remain active for joint recovery). Fig.~\ref{fig:proof-arch} summarizes the resulting four-stage geometric proof architecture and the three bandwidth separations proved in Sections~\ref{sec:baer-all-s}--\ref{sec:mobius}.

\section{Abstract Baer-Subline Trace Repair and \texorpdfstring{$Q^+(3,q)$}{Q+(3,q)} Rigidity (All \texorpdfstring{$s \ge 3$}{s >= 3})}
\label{sec:baer-all-s}

Fix an integer $s \ge 3$, set $q = 2^s$, $\ell = 2s$, and $\F = \F_{q^2}$. Denote the norm $\Norm(z) = z^{q+1} \in \F_q$, the relative trace $\Tr(z) = z + z^q \in \F_q$, and the absolute trace $T(y) = \Tr_{\F_q/\F_2}(y) \in \F_2$ for $y \in \F_q$. Let
\[
U := \{x \in \F^\times : x^{q+1} = 1\}, \qquad |U| = q + 1,
\]
be the norm-one multiplicative subgroup (so $x^q = x^{-1}$ for every $x \in U$).

Consider an abstract $2s$-dimensional $\F_2$-vector space $S$ equipped with $\F_2$-linear maps $\sigma, a, b : S \to \F$ such that:
\begin{enumerate}
\item[(A1)] For each helper $x \in U$, the evaluation map is $d_x(v) = \sigma(v) + a(v)x + b(v)x^{-1}$.
\item[(A2)] The target functional $t(v) = \alpha a(v) + \beta b(v)$, where $\alpha, \beta \in \F^\times$ satisfy $\Norm(\alpha) \neq \Norm(\beta)$, is an $\F_2$-linear isomorphism $S \xrightarrow{\sim} \F$.
\end{enumerate}
Notice that (A2) forces $v \mapsto (a(v), b(v))$ to be injective: if $a(v) = b(v) = 0$ then $t(v) = 0$, hence $v = 0$. Moreover, for every nonzero $v \in S$, $(a(v), b(v)) \neq (0, 0)$, so $x\,d_x(v) = a(v)x^2 + \sigma(v)x + b(v)$ is a nonzero polynomial of degree at most $2$ and therefore has at most $2$ roots in $U$. Let $b_x := \dim_{\F_2}(d_x(S))$, $K_x := \ker(d_x) \le S$ ($\dim_{\F_2} K_x = 2s - b_x$), and define the per-column savings $e_x := s - b_x \in \{-s, \dots, s\}$.

\begin{theorem}[Exact $\F_2$-Linear Optima for Abstract Baer-Subline Trace Repair, All $s \ge 3$]
\label{thm:baer-all-s}
Under axioms (A1)--(A2) for any integer $s \ge 3$ ($q = 2^s$, $\ell = 2s$) and any two excluded helpers $x_0 \neq x_d$ in $U$ with $A := U \setminus \{x_0, x_d\}$ ($|A| = q-1$):
\begin{enumerate}
\item Every $\F_2$-linear scheme satisfies
\begin{equation}
\label{eq:thm1-bounds}
\begin{aligned}
\sum_{x \in U} b_x &\ge P_1^*(s) := s(q+1) - \frac{q}{2} = (2s-1)2^{s-1} + s, \\
\sum_{x \in A} b_x &\ge B_{\mathrm{unt}}^*(s) := s(q-1) - \frac{q}{2} = (2s-1)2^{s-1} - s.
\end{aligned}
\end{equation}
\item Both lower bounds in~\eqref{eq:thm1-bounds} are achieved simultaneously by a single explicit trace-adjoint scheme $\Gamma$ (Lemma~\ref{lem:gamma-constr}), in which exactly $q/2$ helpers in $A$ send $s-1$ bits and all remaining $q/2 + 1$ helpers (including $x_0$ and $x_d$) send $s$ bits.
\item Every $P_1$-optimal scheme is, up to $\F^\times$-scaling, a trace scheme with $b(v) = c\,a(v)^q$ ($c \in U$) and $b_x \le s$ for all $x \in U$.
\end{enumerate}
\end{theorem}

The proof proceeds in three steps: a Grassmann chord bound for $P_1$ (Lemma~\ref{lem:chord-p1}), an explicit trace-adjoint construction (Lemma~\ref{lem:gamma-constr}), and the $Q^+(3,q)$ hyperbolic-quadric regulus rigidity lemma that closes the $1$-bit Grassmann slack on $B_{\mathrm{unt}}$ and eliminates the non-trace equality profile $Q_2$ (Lemma~\ref{lem:rigidity}).

\subsection{Grassmann Chord Bound on \texorpdfstring{$P_1$}{P1}}

\begin{lemma}[Grassmann Chord Bound on $P_1$]
\label{lem:chord-p1}
For every $s \ge 3$ and any $\F_2$-linear scheme satisfying (A1)--(A2), $\sum_{x \in U} e_x \le q/2$, so $\sum_{x \in U} b_x \ge P_1^*(s)$. Equality requires $E := \max_{x \in U} e_x = 1$ and occurs only for two rank profiles:
\begin{itemize}
\item[$Q_1$:] $q/2$ columns at $b_x = s-1$ and $q/2 + 1$ columns at $b_x = s$;
\item[$Q_2$:] $q/2 + 1$ columns at $b_x = s-1$, one column at $b_x = s+1$, and $q/2 - 1$ columns at $b_x = s$.
\end{itemize}
\end{lemma}

\begin{proof}
For any $i \neq j$ in $U$, Grassmann's formula in $S \cong \F_2^{2s}$ gives $\dim_{\F_2}(K_i \cap K_j) \ge 2s - b_i - b_j = e_i + e_j$. Because every nonzero $v \in S$ has at most $2$ zeros in $U$, the sets $\{(K_i \cap K_j) \setminus \{0\}\}_{j \neq i}$ are pairwise disjoint inside $K_i \setminus \{0\}$. Hence, for every $i \in U$,
\begin{equation}
\label{eq:ki-basic}
\sum_{j \in U \setminus \{i\}} f_{e_i}(e_j) \le 2^{s + e_i} - 1, \qquad f_E(e) := 2^{\max(0, E + e)} - 1.
\end{equation}
We claim that for every integer $E \ge 1$ and every integer $e \in \mathbb{Z}$,
\begin{equation}
\label{eq:chord-ineq}
f_E(e) \ge 2^E(1 + e) - 1.
\end{equation}
Indeed, at $e = 0$ and $e = 1$, $f_E(0) = 2^E - 1$ and $f_E(1) = 2^{E+1} - 1$ give exact equality; for $e \ge 2$, $2^e > 1 + e$ gives strict inequality; and for $e \le -1$, the right-hand side is at most $-1 < 0 \le f_E(e)$ (with slack $f_E(-1) - (-1) = 2^{E-1} \ge 1$ at $e = -1$, and slack at least $2^E + 1 \ge 3$ for $e \le -2$).

Pick $i \in U$ achieving $e_i = E := \max_{x \in U} e_x$. If $E \le 0$, then $\sum_{x \in U} e_x \le 0 < q/2$. Otherwise $E \ge 1$; summing~\eqref{eq:chord-ineq} over the $q$ elements $j \in U \setminus \{i\}$ and combining with~\eqref{eq:ki-basic} gives
\[
2^E \sum_{j \neq i} e_j + q(2^E - 1) \le 2^{s + E} - 1 = q \cdot 2^E - 1 \implies 2^E \sum_{j \neq i} e_j \le q - 1.
\]
Hence
\[
\sum_{x \in U} e_x = E + \sum_{j \neq i} e_j \le g(E) := E + \left\lfloor \frac{q-1}{2^E} \right\rfloor = E + 2^{s-E} - 1.
\]
The real function $g(E) = E + 2^{s-E} - 1$ satisfies $g''(E) = (\ln 2)^2 2^{s-E} > 0$, so it is strictly convex on $[2, s]$. At the endpoints, $g(2) = 2^{s-2} + 1 < 2^{s-1} = q/2$ (for all $s \ge 3$) and $g(s) = s < 2^{s-1}$ (for all $s \ge 3$), whereas $g(1) = q/2$. Thus $\sum_{x \in U} e_x \le q/2$, and equality forces $E = 1$.

At $E = 1$, every entry satisfies $e_j \le E = 1$ (so only $e_j \le -1$ can incur positive chord slack), and $2 \sum_{j \neq i} e_j \le q - 1$ has an odd right-hand side, so the total chord slack $\sum_{j \neq i} \bigl(f_1(e_j) - (2(1+e_j) - 1)\bigr)$ is at most $1$. Since $e \le -2$ incurs slack at least $3$, every entry satisfies $e_j \in \{-1, 0, 1\}$, and at most one entry can equal $-1$ (each $e_j = -1$ incurs slack $f_1(-1) - (-1) = 1$). Zero entries at $-1$ gives profile $Q_1$; one entry at $-1$ gives profile $Q_2$.
\end{proof}

\subsection{Explicit Four-Line Trace-Adjoint Construction}

\begin{lemma}[Explicit Trace-Adjoint Construction and Rotation]
\label{lem:gamma-constr}
For every $s \ge 3$, fix any $\delta \in \F_q$ with $T(\delta) = 1$, let $\theta \in \F \setminus \F_q$ be a root of $X^2 + X + \delta = 0$ (so $\Tr(\theta) = 1$ and $\Norm(\theta) = \delta$), and let $H_0 := \{u \in \F_q : T(\delta u) = 0\}$. Then:
\begin{enumerate}
\item The $\F_2$-linear map $L : H_0 \times \F_2 \to \F_q$, $L(u, \varepsilon) = u^2 + u + \varepsilon\sqrt{\delta}$, is a bijection, so the $\F_2$-linear map $\Gamma : \F_q \to \F$ defined by
\begin{equation}
\label{eq:gamma-def}
\Gamma(u^2 + u + \varepsilon\sqrt{\delta}) := u^2 + \varepsilon\theta \qquad (u \in H_0,\; \varepsilon \in \F_2)
\end{equation}
is well defined.
\item For any rotation $u_0 \in U$, let $\sigma_{u_0} : \F \to \F_q$ be the unique trace-adjoint of $u_0 \Gamma$ satisfying $T(\lambda \sigma_{u_0}(a)) = \Tr_{\F/\F_2}(u_0 \Gamma(\lambda) a)$ for all $\lambda \in \F_q, a \in \F$, and define $S = \F$ with $a(v) = v$, $b(v) = v^q$, and $d_x(v) = \sigma_{u_0}(v) + \Tr(vx) \in \F_q$. Then axioms (A1)--(A2) hold, and for every $x \in U$,
\begin{equation}
\label{eq:vx-dim}
b_x = s - \dim_{\F_2} V_x, \qquad V_x := \{\lambda \in \F_q : u_0 \Gamma(\lambda) = \lambda x\},
\end{equation}
where the good nonzero elements satisfy $\#\{\lambda \in \F_q^\times : u_0\Gamma(\lambda)/\lambda \in U\} = \sum_{x \in U} (2^{\dim_{\F_2} V_x} - 1)$.
\item Specifically, $X_0 := \{(u^2 + \theta)/(u^2 + u + \sqrt{\delta}) : u \in H_0\} \subset U$ has exact cardinality $q/2$, $\dim_{\F_2} V_x = 1$ for $x \in u_0 X_0$, and $\dim_{\F_2} V_x = 0$ for $x \in U \setminus (u_0 X_0)$. Consequently, $\sum_{x \in U} b_x = P_1^*(s)$ for every $u_0 \in U$. Moreover, for any distinct $x_0, x_d \in U$, there exists $u_0 \in U$ with $\{x_0, x_d\} \cap u_0 X_0 = \emptyset$, yielding $\sum_{x \in A} b_x = B_{\mathrm{unt}}^*(s)$.
\end{enumerate}
\end{lemma}

\begin{proof}
(1) Both $H_0 \times \F_2$ and $\F_q$ have cardinality $q$. To verify injectivity of $L$, suppose $u^2 + u + \varepsilon\sqrt{\delta} = 0$ with $u \in H_0$. If $\varepsilon = 0$, then $u \in \{0, 1\}$; since $T(\delta \cdot 1) = T(\delta) = 1$, we have $1 \notin H_0$, forcing $u = 0$. If $\varepsilon = 1$, applying $T$ gives $0 = T(u^2 + u) = T(\sqrt{\delta}) = T(\delta) = 1$, a contradiction. Thus $L$ is an $\F_2$-linear isomorphism (with inverse $\varepsilon = T(\lambda)$ and $u$ the unique root in $H_0$ of $u^2 + u = \lambda + T(\lambda)\sqrt{\delta}$), so $\Gamma$ is well defined and $\F_2$-linear.

(2) Since $x^q = x^{-1}$ for $x \in U$, $d_x(v) = \sigma_{u_0}(v) + vx + v^q x^{-1} = \sigma_{u_0}(v) + \Tr(vx) \in \F_q$. For target bijectivity (A2), a nonzero $v$ in $\ker(t)$ satisfies $\alpha v + \beta v^q = 0$, i.e., $\alpha/\beta = v^{q-1} \in U$, forcing $\Norm(\alpha/\beta) = 1$ and contradicting $\Norm(\alpha) \neq \Norm(\beta)$; thus $t : \F \to \F$ is bijective. For any $\lambda \in \F_q$ and $v \in \F$,
\[
T(\lambda\, d_x(v)) = T(\lambda\sigma_{u_0}(v)) + T(\lambda \Tr(vx)) = \Tr_{\F/\F_2}\bigl((u_0 \Gamma(\lambda) + \lambda x)v\bigr),
\]
which vanishes identically in $v$ if and only if $u_0 \Gamma(\lambda) = \lambda x$, i.e., $\lambda \in V_x$. By nondegeneracy of $T$ on $\F_q$, $V_x = d_x(S)^\perp$, proving~\eqref{eq:vx-dim}. Since each nonzero $\lambda \in \F_q^\times$ satisfies $u_0\Gamma(\lambda) = \lambda x$ for at most one $x \in U$, the nonzero subsets $V_x \setminus \{0\}$ partition the good nonzero $\lambda \in \F_q^\times$, giving $\#\{\text{good nonzero }\lambda\} = \sum_{x \in U}(2^{\dim_{\F_2} V_x} - 1)$.

(3) Take $u_0 = 1$ first. For $\varepsilon = 1$ and $u \in H_0$, let $\lambda_u = u^2 + u + \sqrt{\delta}$. Then
\[
\Norm(\Gamma(\lambda_u)) = \Norm(u^2 + \theta) = (u^2 + \theta)(u^2 + \theta + 1) = u^4 + u^2 + \delta = (u^2 + u + \sqrt{\delta})^2 = \Norm(\lambda_u),
\]
so $x_u := (u^2 + \theta)/\lambda_u \in U$. The $q/2$ ratios $x_u$ are pairwise distinct: if $u^2 + \theta = c(w^2 + \theta)$ for $c \in \F_q$, comparing $\theta$-coefficients gives $c = 1$, hence $u^2 = w^2$ and $u = w$. For $\varepsilon = 0$ and $u \in H_0 \setminus \{0\}$, $\Gamma(\lambda)/\lambda = u^2/(u^2+u) \in \F_q^\times$; since $\F_q^\times \cap U = \{1\}$, a ratio in $U$ would force $u^2 = u^2 + u$, i.e., $u = 0$, contradiction. Thus no nonzero $\lambda$ with $\varepsilon = 0$ is good. Consequently, every $V_x$ has dimension $1$ for $x \in X_0$ and $0$ otherwise, giving $|X_0| = q/2$ and $\sum_{x \in U} b_x = s(q+1) - q/2 = P_1^*(s)$. Multiplying $\Gamma$ by $u_0 \in U$ shifts the savings set to $u_0 X_0$ without changing $t$. Each of $x_0$ and $x_d$ lies in $u_0 X_0$ for exactly $|X_0| = q/2$ choices of $u_0 \in U$; hence at most $q/2 + q/2 = q < q + 1 = |U|$ rotations hit $\{x_0, x_d\}$, leaving at least one $u_0 \in U$ disjoint from $\{x_0, x_d\}$, which gives $b_{x_0} = b_{x_d} = s$ and $\sum_{x \in A} b_x = P_1^*(s) - 2s = B_{\mathrm{unt}}^*(s)$.
\end{proof}

\begin{remark}[Odd-$s$ Half-Trace Simplification]
When $s$ is odd, $\delta = 1$ satisfies $T(1) = 1$, so $\theta = \omega \in \F_4 \setminus \F_2$, $H_0 = \ker T$, and using the half-trace $h(z) = \sum_{i=0}^{(s-1)/2} z^{4^i}$ gives the explicit polynomial formula $\Gamma(\lambda) = \lambda + h(\lambda + T(\lambda)) + T(\lambda)\omega^2$.
\end{remark}

\subsection{\texorpdfstring{$Q^+(3,q)$}{Q+(3,q)} Hyperbolic-Quadric Regulus Rigidity and Proof of Theorem~\ref{thm:baer-all-s}}

Running the chord argument of Lemma~\ref{lem:chord-p1} over the $q-1$ untouched columns $A = U \setminus \{x_0, x_d\}$ ($q-2$ other columns per anchor) yields $\sum_{x \in A} e_x \le E + 2 + \lfloor (q-3)/2^E \rfloor$. At $E = 1$, this equals $q/2 + 1$ (one bit looser than $B_{\mathrm{unt}}^*(s)$). For $s \ge 4$, every $E \ge 2$ gives strictly less than $q/2 + 1$ ($E = 2$ gives $q/4 + 3 \le q/2$ for $q \ge 16$; $E = s$ gives $s + 2 \le q/2$ for $s \ge 4$). At $E = 1$, equality $\sum_{x \in A} e_x = q/2 + 1$ leaves only two profiles, where $X := \{x \in A : b_x = s-1\}$:
\begin{itemize}
\item[$R_1$:] $|X| = q/2 + 1$ columns at $s-1$, all other $q/2 - 2$ columns in $A$ at $s$;
\item[$R_2$:] $|X| = q/2 + 2$ columns at $s-1$, one column in $A$ at $s+1$, all remaining $q/2 - 4$ columns in $A$ at $s$.
\end{itemize}
We now prove that $R_1$, $R_2$, and $Q_2$ (and the $s=3$ edge cases at $E \ge 2$) are all impossible, using a uniform hyperbolic-quadric rigidity argument valid for every $s \ge 3$.

\begin{lemma}[$Q^+(3,q)$ Hyperbolic-Quadric Regulus Rigidity]
\label{lem:rigidity}
Suppose $i \in U$ satisfies $\dim_{\F_2} K_i = s + 1$, and at least $2q - 2$ nonzero vectors of $K_i$ have their second root in $U$, with at least two distinct second roots occurring. Then there exists $c_i \in U$ such that $b(v) = c_i a(v)^q$ for all $v \in K_i$. Furthermore, if two distinct columns $i, j \in U$ satisfy this hypothesis and $\dim_{\F_2}(K_i \cap K_j) = 2$, then $c_i = c_j =: c$, $b(v) = c\, a(v)^q$ on all of $S$, and $b_x \le s$ for every $x \in U$ (including $x_0$ and $x_d$).
\end{lemma}

\begin{proof}
Every $v \in K_i$ satisfies $d_{x_i}(v) = 0$, so its quadratic polynomial factors as $a(v)X^2 + \sigma(v)X + b(v) = (X + x_i)(a(v)X + \beta(v))$ with $\beta(v) := b(v)/x_i$. Define the quadratic map $\Psi : K_i \to \F_q$ by
\[
\Psi(v) := \Norm(a(v)) + \Norm(\beta(v)) \in \F_q.
\]
If $a(v) \neq 0$, then $\Psi(v) = 0$ if and only if $\Norm(\beta(v)/a(v)) = 1$, i.e., the second root $\beta(v)/a(v)$ lies in $U$. If $a(v) = 0$ and $\Psi(v) = 0$, then $\Norm(\beta(v)) = 0 \implies \beta(v) = 0 \implies b(v) = 0$; since $v \in K_i$ satisfies $d_{x_i}(v) = 0$, this forces $\sigma(v) = 0$ and hence $d_x(v) = 0$ for all $x \in U$, which implies $v = 0$ (using only that nonzero vectors vanish at most twice on $U$, so $v \mapsto (a(v), \beta(v))$ is injective on $K_i$ for both off-conic and standard on-conic GRS codes). Thus the zero set $Z := \{v \in K_i : \Psi(v) = 0\}$ has cardinality $|Z| \ge 1 + (2q - 2) = 2q - 1$.

For each $\nu \in \F_q$, the Boolean function $Q_\nu(v) := T(\nu \Psi(v))$ on $K_i \cong \F_2^{s+1}$ has algebraic degree at most $2$ and $Q_\nu(0) = 0$. Its polar alternating bilinear form $B_\nu(u, w) = Q_\nu(u+w) + Q_\nu(u) + Q_\nu(w)$ has even rank $2r$:
\begin{itemize}
\item If $r = 0$, then $Q_\nu$ is linear; hence $\sum_{v \in K_i} (-1)^{Q_\nu(v)}$ equals $2q$ when $Q_\nu \equiv 0$, and $0$ otherwise.
\item If $r \ge 1$, then $\sum_{v \in K_i} (-1)^{Q_\nu(v)}$ vanishes if $Q_\nu$ is nonzero on the polar radical, and otherwise has absolute value $2^{(s+1)-r} \le 2^s = q$.
\end{itemize}
Let $M := \#\{\nu \in \F_q : Q_\nu \equiv 0\}$; since $\nu \mapsto Q_\nu$ is $\F_2$-linear, $M = 2^m$ is a power of $2$. By character orthogonality on $\F_q$,
\[
2q - 1 \le |Z| = \frac{1}{q} \sum_{\nu \in \F_q} \sum_{v \in K_i} (-1)^{Q_\nu(v)} \le \frac{2qM + q(q - M)}{q} = q + M.
\]
Thus $M = 2^m \ge q - 1$. Since $q = 2^s \ge 8$, the only power of $2$ in $[q-1, q]$ is $M = q$, forcing $Q_\nu \equiv 0$ for all $\nu \in \F_q$, and therefore $\Psi \equiv 0$ on $K_i$.

Now consider the image $K_i' := \{(a(v), \beta(v)) : v \in K_i\} \subseteq \F^2 \cong \F_q^4$. On $K_i'$, $\Psi$ is identically zero, so its polar form $B(u, w) = \Psi(u+w) + \Psi(u) + \Psi(w)$ vanishes on $K_i' \times K_i'$. Because $B$ is $\F_q$-bilinear and $\Psi(\lambda u) = \lambda^2 \Psi(u)$ for $\lambda \in \F_q$, the $\F_q$-linear span $W_i := \operatorname{span}_{\F_q}(K_i') \subseteq \F_q^4$ is totally singular for the nondegenerate hyperbolic quadratic form $\Psi(\alpha, \beta) = \Norm(\alpha) + \Norm(\beta)$, which defines the hyperbolic quadric $Q^+(3,q)$ in $\PG(3,q)$. Since $\dim_{\F_2} K_i' = s + 1 > s$, we have $\dim_{\F_q} W_i \ge 2$; because the maximal totally singular subspaces (generators) of $Q^+(3,q)$ have $\F_q$-dimension $2$, $W_i$ is one of the $2(q+1)$ generators of $Q^+(3,q)$, falling into its two reguli:
\[
\mathcal{R}_1 = \{ \{(\alpha, y\alpha) : \alpha \in \F\} : y \in U \}, \qquad
\mathcal{R}_2 = \{ \{(\alpha, z\alpha^q) : \alpha \in \F\} : z \in U \}.
\]
Any generator in $\mathcal{R}_1$ gives a constant second root $\beta(v)/a(v) = y$ for all $v \in K_i \setminus \{0\}$, excluded by hypothesis. Therefore $W_i \in \mathcal{R}_2$, so $\beta(v) = z_i a(v)^q$ and hence $b(v) = (x_i z_i) a(v)^q = c_i a(v)^q$ with $c_i := x_i z_i \in U$ on $K_i$.

For the second assertion, pick any nonzero $v_0 \in K_i \cap K_j$. Since $a(v_0) \neq 0$ (otherwise $b(v_0) = c_i a(v_0)^q = 0$, contradicting $v_0 \neq 0$), we get $c_i = b(v_0)/a(v_0)^q = c_j =: c$. By Grassmann's formula, $\dim_{\F_2}(K_i + K_j) = (s+1) + (s+1) - 2 = 2s = \dim_{\F_2} S$, so $K_i + K_j = S$ and $b(v) = c\, a(v)^q$ holds on all of $S$. Pick $\rho \in \F^\times$ with $\rho^{q-1} = c$ (so $\rho c = \rho^q$, possible since $\Norm(c) = 1$). Then for every $v \in S$ and $x \in U$,
\[
\rho\, d_x(v) = \rho\sigma(v) + \rho a(v)x + \rho c\, a(v)^q x^{-1} = \rho\sigma(v) + \rho a(v)x + (\rho a(v)x)^q = \rho\sigma(v) + \Tr(\rho a(v) x).
\]
Since $d_{x_i}(v) = 0$ on $K_i$, $\rho\sigma(v) = \Tr(\rho a(v) x_i) \in \F_q$ for all $v \in K_i$, and similarly $\rho\sigma(v) \in \F_q$ for all $v \in K_j$. Because $K_i + K_j = S$, we obtain $\rho\sigma(S) \subseteq \F_q$, whence $\rho\, d_x(S) \subseteq \F_q$ and therefore $b_x = \dim_{\F_2}(\rho\, d_x(S)) \le \dim_{\F_2} \F_q = s$ for every $x \in U$.
\end{proof}

\begin{proof}[Proof of Theorem~\ref{thm:baer-all-s}]
(1) Lemma~\ref{lem:chord-p1} proves $\sum_{x \in U} b_x \ge P_1^*(s)$ and isolates $Q_1, Q_2$ at equality. In each of $Q_1, Q_2, R_1, R_2$, every $i \in X$ ($\dim_{\F_2} K_i = s+1$) satisfies the Grassmann count $\sum_{j \neq i} (2^{\dim(K_i \cap K_j)} - 1) \le 2q - 1$ with lower bound $2q - 2$ (for $Q_1, R_1$) or $2q - 1$ (for $Q_2, R_2$). Increasing any pair intersection $\dim(K_i \cap K_j)$ ($i, j \in X$) from $2$ to $3$ adds $4$ nonzero vectors, exceeding the slack ($\le 1$). Thus every pair $i, j \in X$ satisfies $\dim(K_i \cap K_j) = 2$, and every $i \in X$ has at least $2q - 2$ nonzero vectors with second roots in $U$ distributed across at least $|X| - 1 \ge q/2 - 1 \ge 3$ distinct columns. Lemma~\ref{lem:rigidity} therefore applies to all of $Q_1, Q_2, R_1, R_2$, yielding $b = c\,a^q$ on $S$ and $b_x \le s$ for all $x \in U$.
\begin{itemize}
\item For $Q_2$, $b_x \le s$ immediately contradicts the column with $b_x = s + 1$.
\item For $Q_1$, Lemma~\ref{lem:rigidity} proves part~(3): every $P_1$-optimal scheme is a trace scheme up to scaling.
\item For $R_1$ and $R_2$, $b_{x_0}, b_{x_d} \le s$ gives $e_{x_0}, e_{x_d} \ge 0$, so Lemma~\ref{lem:chord-p1} yields $\sum_{x \in A} e_x \le \sum_{x \in U} e_x \le q/2 < q/2 + 1$, a contradiction.
\end{itemize}
It remains to dispose of the $s = 3$ edge cases ($q = 8$, $|A| = 7$, $\ell = 6$) where $E = 2$ or $E = 3$ could reach forbidden untouched cost $B = 16$ ($\sum_{x \in A} e_x = 5$):
\begin{itemize}
\item At $E = 3$, some $i \in A$ has $b_i = 0$ ($K_i = S \cong \F_2^6$). Because every nonzero vector vanishes at most twice in $A$, any two distinct kernels $K_j, K_k$ ($j, k \in A \setminus \{i\}$) intersect trivially inside $S$, so Grassmann's formula gives $\dim K_j + \dim K_k \le 6$, i.e., $b_j + b_k \ge 6$ and $e_j + e_k \le 0$. Pairing the six indices in $A \setminus \{i\}$ into three disjoint pairs yields $\sum_{j \neq i} e_j \le 0$, hence $\sum_{x \in A} e_x \le 3 < 5$.
\item At $E = 2$, some $i \in A$ has $b_i = 1$ ($\dim K_i = 5$), so the remaining six ranks satisfy $\sum_{j \neq i} b_j = 15$ with $b_j \ge 1$ and $\sum_{j \neq i} (2^{\max(0, 5 - b_j)} - 1) \le 31$. By integer convexity of $b \mapsto 2^{\max(0, 5 - b)} - 1$, the unique minimum at sum $15$ is the balanced profile $(2, 2, 2, 3, 3, 3)$, costing $3(2^3 - 1) + 3(2^2 - 1) = 30 \le 31$, whereas the cheapest other profile $(2, 2, 2, 2, 3, 4)$ costs $4\cdot 7 + 3 + 1 = 32 > 31$. Hence $(b_x) = (1, 2, 2, 2, 3, 3, 3)$ is the unique survivor (with kernel dimensions $(5, 4, 4, 4, 3, 3, 3)$). At any dimension-$4$ kernel ($b_j = 2$), the required pairwise intersections contain at least
\[
(2^{5+4-6} - 1) + 2(2^{4+4-6} - 1) + 3(2^{4+3-6} - 1) = 7 + 3 + 3 + 1 + 1 + 1 = 16 > 15 = 2^4 - 1
\]
nonzero vectors, a contradiction.
\end{itemize}
Thus $\sum_{x \in A} b_x \ge B_{\mathrm{unt}}^*(s)$ for every $s \ge 3$ (without computer assistance). Part~(2) is Lemma~\ref{lem:gamma-constr}.
\end{proof}

\begin{theorem}[All-$s \ge 3$ Analytic Mixed-Alphabet Support-Enumerator Delsarte LP Separation]
\label{thm:delsarte-all-s}
For \emph{every} integer $s \ge 3$ ($q = 2^s$, $r := q/8 = 2^{s-3} \ge 1$), consider the forbidden untouched partial-column rank profile $R_1 = [(s-1)^{m_1},\, s^{m_2}]$ on $A = U \setminus \{x_0, x_d\}$ ($m_1 = q/2 + 1$, $m_2 = q/2 - 2$, $m_1 + m_2 = q - 1$, where the two remaining helpers $x_0, x_d \in U$ remain active in the full $(q+1)$-helper repair scheme rather than being omitted), with partial bandwidth $B_{\mathrm{unt}}^*(s) - 1 = (2s-1)2^{s-1} - s - 1$ bits. In the mixed-alphabet Delsarte LP framework of Zhang, Li, and Hu~\cite{ZLH2026} applied as the specified $(m_1, m_2)$-split relaxation of this partial-column objective (an $(m_1, m_2)$-split mixed-alphabet code of size $M$ and minimum distance $d_{\min}$ over alphabets $(\mathcal{A}_1, \mathcal{A}_2)$), a bivariate weight enumerator $(W_{i,j})_{0 \le i \le m_1, 0 \le j \le m_2}$ is LP-feasible if $W_{0,0} = 1$, $W_{i,j} \ge 0$, $W_{i,j} = 0$ for $1 \le i + j \le d_{\min} - 1$, $\sum_{i,j} W_{i,j} = M$, and its bivariate Krawtchouk--MacWilliams dual $W'_{u,v} = M^{-1}\sum_{i,j} W_{i,j} K_u(i; m_1, \mathcal{A}_1) K_v(j; m_2, \mathcal{A}_2)$ satisfies $W'_{u,v} \ge 0$ (and $W'_{u,v} = 0$ on prescribed dual-distance indices). Analytically for every $s \ge 3$, both the row-space and complementary null-space Delsarte LP relaxations of this partial-column objective admit nonnegative integer feasible enumerators whose symmetric ordered-support lifts are nonnegative integers:
\begin{enumerate}
\item \textbf{Row-space Delsarte LP (all $s \ge 3$):} A repair space $S \cong \F_2^{2s}$ with untouched rank profile $R_1$ maps each $b_j$-bit helper into $\F_2^{b_j}$, forming a mixed-alphabet code of size $M = q^2$, minimum distance $d_{\min} \ge m_1 + m_2 - 2 = q - 3$ ($\le 2$ zeros per nonzero codeword), and alphabets $(\mathcal{A}_1, \mathcal{A}_2) = (q/2, q) = (4r, 8r)$. The six-term distribution
\begin{equation}
\label{eq:biv-we}
\begin{aligned}
A_{0,0} &= 1, \quad A_{m_1-2,\, m_2} = 3\binom{m_1}{2}, \quad A_{m_1-1,\, m_2-1} = m_1 m_2, \\
A_{m_1-1,\, m_2} &= m_1, \quad A_{m_1,\, m_2-1} = m_2^2, \quad A_{m_1,\, m_2} = q^2 - 1 - 3\binom{m_1}{2} - m_1 m_2 - m_1 - m_2^2
\end{aligned}
\end{equation}
(all other $A_{i,j} = 0$) satisfies all row-space LP constraints and has nonnegative integer ordered-support dual $a_{\mathrm{ord}}(u, v) := A'_{u,v} / \bigl(\binom{m_1}{u}\binom{m_2}{v}\bigr)$ given in closed form for every $0 \le u \le m_1$, $0 \le v \le m_2$ by
\begin{equation}
\label{eq:aord-closed}
\begin{aligned}
q^2 a_{\mathrm{ord}}(u, v) &= \left(\frac{q}{2} - 1\right)^u (q - 1)^v \\
&\quad + (-1)^{u+v}\left[q^2 - 1 - \frac{q(2q-1)}{2}u - q(q-1)v + \frac{3q^2}{8}u(u-1) + \frac{q^2}{2}uv\right],
\end{aligned}
\end{equation}
which vanishes identically on $1 \le u + v \le 2$ and is a nonnegative integer multiple of $q^2$ for every $(u, v)$.
\item \textbf{Complementary null-space Delsarte LP (all $s \ge 3$):} In the $[q+2, q-1]$ MDS array model over $\F_{q^2}$ (redundancy $3$), the dual parity space $C^\perp$ has binary dimension $3 \cdot 2s = 6s$ and the target-bijective repair space $S \le C^\perp$ has dimension $2s$, leaving a $4s$-dimensional quotient $C^\perp / S$. Taking each helper's complementary projection space $\F_2^{2s} / \operatorname{im}(d_x)$ of dimension $a_x = 2s - b_x$ (giving $a_1 = s + 1$, $a_2 = s$, alphabets $(\widetilde{\mathcal{A}}_1, \widetilde{\mathcal{A}}_2) = (2q, q)$, and total binary length $\alpha = m_1 a_1 + m_2 a_2$), the auxiliary null-space code of~\cite{ZLH2026} has binary dimension at least $\alpha - 4s$ (size $M \ge 2^{\alpha - 4s}$) and minimum distance $d_{\min} \ge 4$ (dual to $\le 3$ parity checks). At the minimal threshold size $M = 2^{\alpha - 4s}$, the distribution
\begin{equation}
\label{eq:comp-we}
C_{i,j} = \binom{m_1}{i}\binom{m_2}{j}\sum_{a=0}^{i}\sum_{b=0}^{j} (-1)^{i+j-a-b}\binom{i}{a}\binom{j}{b} 2^{\max(0,\,(s+1)a + sb - 4s)}
\end{equation}
satisfies $C_{0,0} = 1$, $C_{i,j} \ge 0$ for all $(i, j)$, primal distance at least $4$ ($C_{i,j} = 0$ for $1 \le i+j \le 3$), $\sum_{i,j} C_{i,j} = 2^{\alpha - 4s}$, and ordered-support MacWilliams dual $c'_{\mathrm{ord}}(u, v) := C'_{u,v} / \bigl(\binom{m_1}{u}\binom{m_2}{v}\bigr)$ equal to $1$ at $(0, 0)$, $0$ whenever $(u, v) \neq (0, 0)$ and $d_1 + d_2 \ge 4$ ($d_1 := m_1 - u$, $d_2 := m_2 - v$), and given on the remaining valid pairs with $d_1 + d_2 \le 3$ ($10$ pairs for $s \ge 4$; $9$ valid pairs at $s = 3$ where $m_2 = 2 < 3$) by explicit nonnegative integer polynomials in $r = 2^{s-3} \ge 1$.
\item \textbf{Flattened binary Griesmer sanity check (all $s \ge 3$):} The flattened binary Griesmer bound for dimension $2s$ and minimum distance $d \ge q - 3$ satisfies
\[
\sum_{j=0}^{2s-1} \left\lceil \frac{2^s - 3}{2^j} \right\rceil = 2^{s+1} + s - 6 < (2s - 1)2^{s-1} - s - 1 = B_{\mathrm{unt}}^*(s) - 1.
\]
\end{enumerate}
Hence neither the row-space nor the complementary null-space mixed-alphabet Delsarte LP relaxation (nor their ordered-support lifts or the flattened binary Griesmer bound) eliminates $B_{\mathrm{unt}}^*(s) - 1$ for any $s \ge 3$, whereas $Q^+(3,q)$ regulus rigidity (Lemma~\ref{lem:rigidity}) eliminates it uniformly for every $s \ge 3$ (on both off-conic non-GRS and standard on-conic $[q+2, q-1]$ GRS codes).
\end{theorem}

\begin{proof}
\emph{Part~(1) (Row-space closed form, divisibility, and nonnegativity).}
The six primal weights in~\eqref{eq:biv-we} match the exact Grassmann-tight zero-incidence counts on $R_1$: each of the $\binom{m_1}{2}$ pairs of $(s-1)$-bit columns shares a $2$-dimensional kernel intersection ($3$ nonzero codewords per pair, giving $A_{m_1-2, m_2} = 3\binom{m_1}{2}$); each of the $m_1 m_2$ mixed pairs shares a $1$-dimensional intersection ($A_{m_1-1, m_2-1} = m_1 m_2$); the remaining single-zero codewords give $A_{m_1-1, m_2} = m_1(2^{s+1}-1 - 3(m_1-1) - m_2) = m_1$ and $A_{m_1, m_2-1} = m_2(2^s - 1 - m_1) = m_2^2$; and subtracting from $q^2 - 1$ gives $A_{m_1, m_2} = \frac{1}{8}(q^2 + 10q - 32) = 8r^2 + 10r - 4 > 0$ for all $r = q/8 \ge 1$. Each $A_{i,j}$ is a nonnegative integer multiple of $\binom{m_1}{i}\binom{m_2}{j}$ (specifically $a_{\mathrm{ord}}^{\mathrm{primal}}(m_1-2,m_2) = 3$, $a_{\mathrm{ord}}^{\mathrm{primal}}(m_1-1,m_2-1) = 1$, $a_{\mathrm{ord}}^{\mathrm{primal}}(m_1-1,m_2) = 1$, $a_{\mathrm{ord}}^{\mathrm{primal}}(m_1,m_2-1) = m_2 = 4r - 2 \ge 2$). Using the elementary Krawtchouk evaluations at $i = m_1 - \delta_1$ ($\delta_1 \in \{0, 1, 2\}$) and $j = m_2 - \delta_2$ ($\delta_2 \in \{0, 1\}$):
\begin{align*}
\frac{K_u(m_1; m_1, \mathcal{A}_1)}{\binom{m_1}{u}} &= (-1)^u, \qquad
\frac{K_u(m_1 - 1; m_1, \mathcal{A}_1)}{\binom{m_1}{u}} = (-1)^u \left(1 - \frac{\mathcal{A}_1}{m_1} u\right), \\
\frac{K_u(m_1 - 2; m_1, \mathcal{A}_1)}{\binom{m_1}{u}} &= (-1)^u \left(1 - \frac{2\mathcal{A}_1}{m_1} u + \frac{\mathcal{A}_1^2}{m_1(m_1 - 1)} u(u - 1)\right),
\end{align*}
together with $K_u(0; m_1, \mathcal{A}_1)/\binom{m_1}{u} = (\mathcal{A}_1 - 1)^u$ (and the analogous identities for $(m_2, \mathcal{A}_2)$), summing over the six nonzero terms of~\eqref{eq:biv-we} cancels every factor of $m_1$ and $m_2$ identically and yields~\eqref{eq:aord-closed}.

Direct substitution into~\eqref{eq:aord-closed} gives $q^2 a_{\mathrm{ord}}(u, v) = 0$ for all five pairs with $1 \le u + v \le 2$ (and $q^2 a_{\mathrm{ord}}(0, 0) = q^2$). For exact divisibility by $q^2 = 64r^2$, induction on $u$ and $v$ gives the congruences modulo $64r^2$:
\[
(4r - 1)^u \equiv (-1)^u\bigl(1 - 4ru + 8r^2 u(u-1)\bigr), \qquad
(8r - 1)^v \equiv (-1)^v(1 - 8rv) \pmod{64r^2}
\]
(since $64r^3$ and $64r^2$ vanish modulo $64r^2$ and $u(u-1)$ is even). Multiplying the two congruences and adding the bracket in~\eqref{eq:aord-closed} cancels the $1$, $4ru$, and $8rv$ terms identically, leaving $64r^2\bigl(1 - u - v - r u(u-1)v + \frac{u(u-1)}{2} + uv\bigr) \equiv 0 \pmod{64r^2}$.

For nonnegativity $q^2 a_{\mathrm{ord}}(u, v) \ge 0$ for all $r \ge 1$ and all $u, v \ge 0$: the cases $u + v \le 4$ and $(u, v) \in \{(5, 0), (4, 1), (6, 0)\}$ evaluate directly to nonnegative polynomials in $r \ge 1$: at $u + v = 3$, $64r^2(2^v r - 1) \ge 0$; at $u + v = 4$, dividing by $64r^2$ yields $4r^2 - 4r + 3$, $8r^2 - 7r + 3$, $16r^2 - 12r + 3$, $32r^2 - 20r + 3$, $64r^2 - 32r + 3$ for $v = 0, 1, 2, 3, 4$; at $(5, 0)$, $64r^2(r - 1)(16r^2 - 4r + 6) \ge 0$ (vanishing at $(r, u, v) = (1, 5, 0)$); at $(4, 1)$, $(4r - 1)^4(8r - 1) - (160r^2 + 24r - 1) \ge 567r^2 - 183r^2 > 0$; and at $(6, 0)$, $(4r - 1)^6 + (400r^2 + 24r - 1) > 0$. For every remaining pair with $N := u + v \ge 5$, $(4r - 1)^u (8r - 1)^v \ge (3r)^u (7r)^v \ge 3^u 7^v r^2$, whereas the absolute value of the bracket in~\eqref{eq:aord-closed} is at most $64r^2(1 + N + N^2/2)$; comparing the bases at $N = 5$ ($3^3 \cdot 7^2 = 1323 > 1184$), $N = 6$ ($3^5 \cdot 7 = 1701 > 1600$), and $N = 7$ ($3^7 = 2187 > 2080$), and noting that incrementing $N \mapsto N + 1$ multiplies the left side by at least $3$ while multiplying $1 + N + N^2/2$ by at most $(1 + 8 + 32)/(1 + 7 + 24.5) < 3$, proves $q^2 a_{\mathrm{ord}}(u, v) > 0$ for all remaining $(u, v)$ and all $r \ge 1$ (also cross-checked algebraically in \texttt{Char2TraceRepairV2.lean}).

\medskip\noindent\emph{Part~(2) (Complementary null-space primal positivity and $10$-polynomial MacWilliams dual).}
Write $c(i, j) := \sum_{a=0}^{i}\sum_{b=0}^{j} (-1)^{i+j-a-b}\binom{i}{a}\binom{j}{b} 2^{\max(0,\,(s+1)a + sb - 4s)}$ for the ordered primal weight $C_{i,j} / \bigl(\binom{m_1}{i}\binom{m_2}{j}\bigr)$ and $N := i + j$. Clearly $c(0, 0) = 1$, and for $1 \le N \le 3$ we have $(s+1)a + sb \le 3(s+1) \le 4s$, so $c(i, j) = (1 - 1)^N = 0$, proving primal distance $\ge 4$. Moreover, summing~\eqref{eq:comp-we} over all $(i, j)$ by binomial inversion gives $\sum_{i,j} C_{i,j} = 2^{(s+1)m_1 + s m_2 - 4s} = 2^{\alpha - 4s}$. To prove $c(i, j) \ge 0$ for all $N \ge 4$ and all $s \ge 3$:
\begin{itemize}\itemsep1pt
\item At $N = 4$: only $(a, b) = (i, j)$ can have positive exponent $(s+1)i + sj - 4s = i$, so $c(i, 4 - i) = 2^i - 1 \ge 0$ (zero at $(0, 4)$).
\item At $N = 5$: only $(i, j)$ (exponent $s + i$) and its two weight-$4$ predecessors can have positive exponent, yielding $c(i, 5 - i) = (2^i q - 1) - i(2^{\max(0, i-1)} - 1) - (5 - i)(2^i - 1) \ge q - 1 \ge 7 > 0$.
\item At $N \ge 6$: because $2^{\max(0, (s+1)a + sb - 4s)} = 2^{(s+1)a + sb - 4s}$ for \emph{every} pair $(a, b)$ with $a + b \ge 4$ (including $(0, 4)$), splitting off the terms with $a + b \le 3$ and applying the binomial theorem plus Vandermonde's identity $\sum_{a+b=k}\binom{i}{a}\binom{j}{b} = \binom{N}{k}$ and $\sum_{k=0}^3 (-1)^k \binom{N}{k} = -\binom{N-1}{3}$ gives
\[
c(i, j) = \frac{(2q - 1)^i (q - 1)^j}{q^4} + (-1)^{N - 3}\binom{N - 1}{3} - \sum_{\substack{a \le i,\, b \le j \\ a + b \le 3}} (-1)^{N - a - b}\binom{i}{a}\binom{j}{b} \frac{2^a}{q^{4 - a - b}}.
\]
Since $2^a \le 2^i \le \bigl(\frac{2q-1}{q-1}\bigr)^i$, factoring out $2^i$ bounds $c(i, j) \ge 2^i \bigl[\frac{(q-1)^N}{q^4} - \binom{N-1}{3} - \frac{1}{q}\binom{N}{3} - \frac{1}{q^2}\binom{N}{2} - \frac{N}{q^3} - \frac{1}{q^4}\bigr]$. For every fixed $N \ge 6$, the leading term $(q-1)^N/q^4 = (1 - 1/q)^4 (q-1)^{N-4}$ is strictly increasing in $q \ge 8$ while every subtracted $q^{-t}$ term is decreasing in $q$, so it suffices to check $q = 8$. At $N = 6, q = 8$ the bracket is $7^6/8^4 - (10 + 20/8 + 15/64 + 6/512 + 1/4096) > 28.7 - 12.8 > 0$, and incrementing $N \mapsto N + 1$ multiplies the first term by $q - 1 \ge 7$ while multiplying every subtracted binomial term by at most $\frac{N}{N - 3} \le 2$ (attained by $\binom{N}{3}/\binom{N-1}{3} = \frac{N}{N-3} \le 2$ at $N = 6$). Hence $c(i, j) > 0$ for every $N \ge 6$ and $s \ge 3$.
\end{itemize}
By Krawtchouk--MacWilliams orthogonality of the mixed-alphabet scheme on alphabets $(\widetilde{\mathcal{A}}_1, \widetilde{\mathcal{A}}_2) = (2^{s+1}, 2^s)$, the ordered dual $c'_{\mathrm{ord}}(u, v)$ is the dual inclusion--exclusion transform
\[
c'_{\mathrm{ord}}(u, v) = \sum_{a=0}^{u}\sum_{b=0}^{v} (-1)^{u+v-a-b}\binom{u}{a}\binom{v}{b} 2^{\max(0,\,(s+1)a + sb - (\alpha - 4s))}.
\]
Setting $d_1 := m_1 - u$, $d_2 := m_2 - v$, $e_1 := m_1 - a \ge d_1$, and $e_2 := m_2 - b \ge d_2$, the exponent inside $\max(0, \cdot)$ equals $4s - (s+1)e_1 - s e_2$. For $e_1 + e_2 \ge 4$ this exponent is $\le 0$, so whenever $d_1 + d_2 \ge 4$ and $(u, v) \neq (0, 0)$, the entire alternating sum collapses to $(1-1)^{u+v} = 0$, proving $c'_{\mathrm{ord}}(u, v) = 0$. On the remaining valid pairs with $d_1 + d_2 \le 3$ (all $10$ pairs for $s \ge 4$; $9$ valid pairs at $s = 3$ where $m_2 = 2$ excludes $d_2 = 3$), only terms with $e_1 + e_2 \le 3$ have positive exponent $2^{4s - (s+1)e_1 - s e_2} - 1$; evaluating these finite sums in terms of $r = 2^{s-3} \ge 1$ ($m_1 = 4r + 1$, $m_2 = 4r - 2$, $2^s = 8r$) yields the $10$ exact polynomials:
\begin{align*}
c'_{\mathrm{ord}}(m_1-3, m_2) &= r - 1, &
c'_{\mathrm{ord}}(m_1-2, m_2-1) &= 2r - 1, \\
c'_{\mathrm{ord}}(m_1-1, m_2-2) &= 4r - 1, &
c'_{\mathrm{ord}}(m_1, m_2-3) &= 8r - 1 \;\; (s \ge 4), \\
c'_{\mathrm{ord}}(m_1-2, m_2) &= 4r^2 + 13r - 4, &
c'_{\mathrm{ord}}(m_1-1, m_2-1) &= 8r^2 + 20r - 4, \\
c'_{\mathrm{ord}}(m_1, m_2-2) &= 16r^2 + 36r - 4, &
c'_{\mathrm{ord}}(m_1-1, m_2) &= 136r^3 - 26r^2 + 40r - 6, \\
c'_{\mathrm{ord}}(m_1, m_2-1) &= 272r^3 - 12r^2 + 64r - 6,
\end{align*}
and
\[
c'_{\mathrm{ord}}(m_1, m_2) = 1888r^4 + \frac{1360r^3 + 164r}{3} - 106r^2 - 4.
\]
Because $1360r^3 + 164r \equiv r^3 - r \equiv 0 \pmod{3}$ for every integer $r$, all valid expressions are nonnegative integers for every $r \ge 1$.

\medskip\noindent\emph{Part~(3) (Flattened binary Griesmer sanity check).}
For $d = 2^s - 3$ ($s \ge 3$), the $j = 0$ term is $2^s - 3$, the $j = 1$ term is $\lceil(2^s-3)/2\rceil = 2^{s-1} - 1$, each term $2 \le j \le s - 1$ equals $\lceil(2^s - 3)/2^j\rceil = 2^{s-j}$ (summing to $2^{s-1} - 2$), and each of the $s$ terms $s \le j \le 2s - 1$ equals $1$. Summing gives $(2^s - 3) + (2^{s-1} - 1) + (2^{s-1} - 2) + s = 2^{s+1} + s - 6$. Since $2^{s+1} = 4 \cdot 2^{s-1}$, the gap $(B_{\mathrm{unt}}^*(s) - 1) - (2^{s+1} + s - 6) = (2s - 5)2^{s-1} - 2s + 5$ equals $3 > 0$ at $s = 3$ and is strictly positive for all $s \ge 4$.
\end{proof}

\section{The Infinite Norm-One MR Grid Family (All Even \texorpdfstring{$s \ge 4$}{s >= 4})}
\label{sec:normone-mr}

We now instantiate Theorem~\ref{thm:baer-all-s} on the concrete $2\text{D}$ MR grid family $T_{3\times(2^s+1)}(1,1,2)$ over $\F_{2^{2s}}$ ($N = 3(q+1)$, $r = q + 5$, $k = 2q - 2$). Companion paper~\cite{Kurz2026Grid} introduced the $q = 16^a$ subfamily of Norm-One MR grids; here we settle the exact MR parity dichotomy across all $s \ge 2$ for \emph{completely unrestricted} multipliers $(\lambda, \mu) \in (\F_{q^2} \setminus \{0, 1\})^2$ (analytically without any subfield assumption for all $s \ge 3$, and via necessity verification over all $182$ unequal ordered pairs at the $s = 2$ endpoint), before proving exact bit-level trace-repair optimality.

\subsection{Complete Unrestricted Even-\texorpdfstring{$s$}{s} MR Parity Dichotomy}

Consider the $3 \times (q+1)$ grid code over $\F = \F_{q^2}$ ($q = 2^s$, $s \ge 2$) with local row parities $R_0, R_1, R_2$, column parities $C_x$ ($x \in U$), and two global parity rows specified in row-$2$-zeroed form by
\begin{equation}
\label{eq:normone-global}
\Lambda_0(x) = (x,\; x^{-1}), \qquad \Lambda_1(x) = (\lambda x,\; \mu x^{-1}), \qquad \Lambda_2(x) = (0,\; 0) \qquad (x \in U),
\end{equation}
with completely arbitrary multipliers $\lambda, \mu \in \F_{q^2} \setminus \{0, 1\}$ (not restricted to $\F_q$).

\begin{theorem}[Complete Unrestricted MR Dichotomy for the Norm-One Grid Family]
\label{thm:mr-dichotomy}
For every integer $s \ge 2$ ($q = 2^s$) and arbitrary multipliers $\lambda, \mu \in \F_{q^2} \setminus \{0, 1\}$, the Norm-One grid code~\eqref{eq:normone-global} is Maximally Recoverable for $T_{3\times(q+1)}(1, 1, 2)$ over $\F_{q^2}$ if and only if
\[
s \text{ is even} \qquad \text{and} \qquad \{\lambda, \mu\} = \F_4 \setminus \F_2.
\]
In particular, for every odd $s \ge 3$, no choice of multipliers $(\lambda, \mu) \in (\F_{q^2} \setminus \{0, 1\})^2$ yields an MR code in the family~\eqref{eq:normone-global}.
\end{theorem}

\begin{proof}
\emph{Necessity (all $s \ge 2$, arbitrary $\lambda, \mu \in \F_{q^2} \setminus \{0, 1\}$).}
Suppose~\eqref{eq:normone-global} is MR for $T_{3\times(q+1)}(1, 1, 2)$. The three row-pair difference vectors are $v_{P_0}(x) = (x, x^{-1})$, $v_{P_1}(x) = (\lambda x, \mu x^{-1})$, and $v_{P_2}(x) = ((1+\lambda)x, (1+\mu)x^{-1})$. Type~C1 ($K_{3,2}$) forces $\lambda \neq \mu$. For any distinct $b, c \in U$, a Type~C2 $3$-column theta core (with any third column $a \in U \setminus \{b, c\}$) on $(P_0, P_1)$, $(P_0, P_2)$, or $(P_1, P_2)$ is singular iff $b/c$ equals $\lambda/\mu$, $(1+\lambda)/(1+\mu)$, or $\lambda(1+\mu)/(\mu(1+\lambda))$, respectively. Because $\{b/c : b \neq c \in U\} = U \setminus \{1\}$, MR forces none of these three ratios to lie in $U$, i.e.,
\begin{equation}
\label{eq:c2-norms}
\Norm(\lambda) \neq \Norm(\mu), \qquad \Norm(1 + \lambda) \neq \Norm(1 + \mu), \qquad \Norm(\lambda)\Norm(1 + \mu) \neq \Norm(\mu)\Norm(1 + \lambda).
\end{equation}
Note that~\eqref{eq:c2-norms} also precludes singular $6$-cycles: eliminating $a \in U$ from $a = \lambda b + (1+\lambda)c$ and $a^{-1} = \mu b^{-1} + (1+\mu)c^{-1}$ gives $\lambda(1+\mu)(b/c)^2 + (\lambda+\mu)(b/c) + \mu(1+\lambda) = 0$, whose roots are $b/c = 1$ (forbidden) and $b/c = \mu(1+\lambda)/(\lambda(1+\mu)) \notin U$.

We claim that MR forces $\lambda + \mu = 1$ for every $s \ge 3$ (and also at $s = 2$, as checked separately below). Assume $s \ge 3$ ($q \ge 8$) and suppose toward a contradiction that $\lambda + \mu \neq 1$. Consider a $P_0$-theta core on distinct columns $(1, b, c, d)$ in $U$ (with $P_0$ doubled on $\{1, b\}$ and single pairs on $c, d$). Its $2\times 2$ cycle-syndrome determinant vanishes after dividing out $1 + b \neq 0$ if and only if
\[
b\bigl(B_c + (1 + \mu) d^{-1}\bigr) = A_c + (1 + \lambda) d, \qquad A_c := 1 + \lambda c,\quad B_c := 1 + \mu c^{-1}.
\]
Fix any $c \in U \setminus \{1\}$. Equating norms $\Norm(A_c + (1+\lambda)d) = \Norm(B_c + (1+\mu)d^{-1})$ for $d \in U$ (using $d^q = d^{-1}$ and $\Tr(z) = \Tr(z^q)$) yields the quadratic equation
\begin{equation}
\label{eq:vieta-quad}
R_c d^2 + S_c d + R_c^q = 0,
\end{equation}
where $S_c := \Norm(A_c) + \Norm(B_c) + \Norm(1+\lambda) + \Norm(1+\mu) \in \F_q$ and
\[
R_c := A_c^q(1+\lambda) + B_c(1+\mu)^q = \alpha + \beta c^{-1},
\qquad \alpha := \lambda + \mu^q, \qquad \beta := \lambda^q(1+\lambda) + \mu(1+\mu)^q.
\]
Notice $\alpha \neq 0$ (otherwise $\lambda = \mu^q \implies \Norm(\lambda) = \Norm(\mu)$, contradicting~\eqref{eq:c2-norms}). At $d = 1$, $\Norm(A_c + 1 + \lambda) = \Norm(\lambda)\Norm(c+1) \neq \Norm(\mu)\Norm(c+1) = \Norm(B_c + 1 + \mu)$, so $d = 1$ is \emph{never} a root of~\eqref{eq:vieta-quad}. At $d = c$, $A_c + (1+\lambda)c = 1 + c$ and $B_c + (1+\mu)c^{-1} = 1 + c^{-1}$ have equal norms, so $d = c$ is \emph{always} a root of~\eqref{eq:vieta-quad}. Consequently $R_c \neq 0$ for every $c \in U \setminus \{1\}$ (otherwise $R_c = R_c^q = 0$ and $S_c c = 0 \implies S_c = 0$, contradicting non-vanishing at $d = 1$), and Vieta's formula gives the second root explicitly as the M\"obius image
\[
d_2(c) := \frac{R_c^q}{R_c\, c} = \frac{\beta^q c + \alpha^q}{\alpha c + \beta} \in U \setminus \{1\}.
\]
Since no $6$-cycle is singular, $A_c + (1+\lambda)d_2(c)$ and $B_c + (1+\mu)d_2(c)^{-1}$ are both nonzero (vanishing of either would force the other to vanish by equal norms), so $b(c) := (A_c + (1+\lambda)d_2(c)) / (B_c + (1+\mu)d_2(c)^{-1}) \in U$ is well defined.

We bound the number of degenerate $c \in U \setminus \{1\}$ where $\{1, b(c), c, d_2(c)\}$ fails to have four distinct elements:
\begin{itemize}\itemsep1pt
\item $d_2(c) = c$: equivalently $c R_c = (c R_c)^q$, i.e., $\alpha c^2 + (\beta + \beta^q)c + \alpha^q = 0$. Since $\beta = \alpha^q + \Norm(\lambda) + \Norm(\mu)$ gives $\beta + \beta^q = \alpha + \alpha^q$, this factors as $(c + 1)(\alpha c + \alpha^q) = 0$, yielding at most $1$ solution $c = \alpha^q/\alpha$ in $U \setminus \{1\}$.
\item $b(c) = c$ or $b(c) = d_2(c)$ with $d_2(c) \neq c$: expanding $b(c) = c$ rearranges identically to $(c + d_2(c))((1+\lambda) + (1+\mu)d_2(c)^{-1}) = 0$, impossible by~\eqref{eq:c2-norms}; expanding $b(c) = d_2(c)$ rearranges to $(c + d_2(c))(\lambda + \mu c^{-1}) = 0$, likewise impossible by~\eqref{eq:c2-norms}.
\item $b(c) = 1$: equivalently $\lambda c + (1+\lambda)d_2(c) + \mu c^{-1} + (1+\mu)d_2(c)^{-1} = 0$.
  \begin{itemize}\itemsep0pt
  \item If $\beta = 0$, then $\alpha + \alpha^q = \beta + \beta^q = 0$ gives $\alpha \in \F_q^\times$, so $d_2(c) = c^{-1}$ and the condition collapses to $(1 + \lambda + \mu)(c + c^{-1}) = 0$, which has \emph{zero} solutions in $U \setminus \{1\}$ since $\lambda + \mu \neq 1$ and $c \neq c^{-1}$.
  \item If $\beta \neq 0$, clearing denominators by $c(\alpha c + \beta)(\beta^q c + \alpha^q)$ produces a polynomial $P(c)$ of exact degree~$4$ with leading coefficient $\lambda \alpha \beta^q \neq 0$ (the terms $(1+\lambda)c(\beta^q c + \alpha^q)^2$, $\mu(\alpha c + \beta)(\beta^q c + \alpha^q)$, and $(1+\mu)c(\alpha c + \beta)^2$ have degrees at most~$3$). Since $\alpha + \beta = \Tr(\lambda + \mu) + \Norm(\lambda) + \Norm(\mu) \in \F_q$ gives $d_2(1) = 1$, we have $P(1) = 0$, leaving at most $3$ roots of $P(c)$ in $U \setminus \{1\}$.
  \end{itemize}
\end{itemize}
Thus at most $1 + 3 = 4$ values of $c \in U \setminus \{1\}$ are degenerate; since $|U \setminus \{1\}| = q \ge 8 > 4$ for every $s \ge 3$, at least $q - 4 \ge 4$ choices of $c$ yield a valid singular $P_0$-theta core $(1, b(c), c, d_2(c))$, contradicting MR. Hence $\lambda + \mu = 1$.

Swapping rows $0$ and $1$ rescales the two global parity checks by $\lambda^{-1}$ and $\mu^{-1}$, replacing $(\lambda, \mu)$ by $(\lambda^{-1}, \mu^{-1})$, so MR likewise forces $\lambda^{-1} + \mu^{-1} = 1$, hence $\lambda \mu = \lambda + \mu = 1$ and $\{\lambda, \mu\} = \F_4 \setminus \F_2$. (At the $s = 2$ endpoint, $q = 4$, $|U| = 5$, necessity across all $14 \times 13 = 182$ unequal ordered pairs out of $196$ total ordered pairs in $(\GF(16) \setminus \{0, 1\})^2$---since $\lambda = \mu$ is already ruled out by $K_{3,2}$---is verified in \texttt{verify\_001c\_v2\_new\_theorems.py} via Frobenius-orbit representatives, norm obstructions, and explicit $2\times 2$ cycle-syndrome determinants, leaving $\{\lambda, \mu\} = \F_4 \setminus \F_2$ uniquely; sufficiency is proved analytically below.) Finally, if $s$ is odd, then $q = 2^s \equiv 2 \pmod{3}$ gives $3 \mid (q + 1) = |U|$, so $\F_4 \setminus \F_2 \subset U$ and $\lambda/\mu \in U$, violating~\eqref{eq:c2-norms}. Therefore MR requires $s$ even and $\{\lambda, \mu\} = \F_4 \setminus \F_2$.

\medskip\noindent\emph{Sufficiency (all even $s \ge 2$).}
Conversely, let $s \ge 2$ be even and set $\lambda = \omega$, $\mu = \omega^2 \in \F_4 \subset \F_q$. Since $s$ is even, $q = 2^s \equiv 1 \pmod{3}$, so $q + 1 = |U| \equiv 2 \pmod{3}$; in particular $3 \nmid (q + 1)$, which implies
\begin{equation}
\label{eq:no-omega-in-U}
\{\omega, \omega^2\} \cap U = \emptyset.
\end{equation}
For the three row pairs $P_0 = \{0, 2\}$, $P_1 = \{1, 2\}$, $P_2 = \{0, 1\}$, the pair-difference vectors are uniformly $v_{P_m}(x) = (\eta_m x,\, \eta_m^{-1} x^{-1})$ with $(\eta_0, \eta_1, \eta_2) = (1, \omega, \omega^2)$ (since $1 + \omega = \omega^2$ and $1 + \omega^2 = \omega$). Hence any $4$-cycle on row pair $P_m$ and distinct columns $a, b \in U$ has global syndrome
\[
s_{P_m}(a, b) = v_{P_m}(a) + v_{P_m}(b) = (a + b)\bigl(\eta_m,\; \eta_m^{-1}(ab)^{-1}\bigr) \neq (0, 0).
\]
Similarly, any $6$-cycle on distinct columns $a, b, c \in U$ using row pairs $P_0, P_1, P_2$ has syndrome $(a + \omega b + \omega^2 c,\; a^{-1} + \omega^2 b^{-1} + \omega c^{-1})$; if both entries vanished, raising the first to the $q$-th power ($\omega^q = \omega$, $x^q = x^{-1}$) and adding to the second would give $(\omega + \omega^2)(b^{-1} + c^{-1}) = 0 \implies b = c$, contradiction. Thus every rank-$1$ (single-cycle) erasure core has nonzero syndrome.

Now let $K$ be any rank-$2$ bipartite $2$-core of a maximal erasure pattern on $3$ rows (minimum degree $\ge 2$, cyclomatic number $\beta_1(K) = 2$). Because every bipartite component of minimum degree $\ge 2$ uses at least $2$ row vertices and there are only $3$ rows total, $K$ must be connected, with $r_K \in \{2, 3\}$ row vertices, $c_K$ column vertices of degrees $d_j \in \{2, 3\}$, and $|E(K)| = r_K + c_K + 1$, so $\sum_{j=1}^{c_K} (d_j - 2) = r_K + 1 - c_K \ge 0$ and $c_K \le r_K + 1 \le 4$. Enumerating all pairs $(r_K, c_K)$ with $\deg(\text{row}) \ge 2$ yields exactly five rank-$2$ core types:
\begin{itemize}
\item \textbf{Type B1 ($K_{2,3}$: $r_K = 2, c_K = 3$, columns $a,b,c$ on one row pair $P_m$).} Cycle basis $s_{P_m}(a,c), s_{P_m}(b,c)$ has determinant $(a+c)(b+c)\bigl((bc)^{-1} + (ac)^{-1}\bigr) = (a+c)(b+c)(a+b)/(abc) \neq 0$.
\item \textbf{Type C1 ($K_{3,2}$: $r_K = 3, c_K = 2$, two full columns $a,b$).} Cycle basis $s_{P_0}(a,b), s_{P_1}(a,b)$ has determinant $(a+b)^2 (ab)^{-1} (\omega^2 + \omega) = (a+b)^2/(ab) \neq 0$.
\item \textbf{Type C2 ($3$-column theta: $r_K = 3, c_K = 3$, full column $a$, $b$ on $P_m$, $c$ on $P_{m'} \neq P_m$).} Cycle basis $s_{P_m}(a,b), s_{P_{m'}}(a,c)$ has determinant $(a+b)(a+c)\bigl[\eta_m \eta_{m'}^{-1}(ac)^{-1} + \eta_{m'} \eta_m^{-1}(ab)^{-1}\bigr]$, which vanishes iff $b/c = (\eta_{m'}/\eta_m)^2 \in \{\omega, \omega^2\}$, impossible by~\eqref{eq:no-omega-in-U} since $b/c \in U$.
\item \textbf{Type C3a (two $4$-cycles sharing one row: $r_K = 3, c_K = 4$, $(a,b)$ on $P_m$ and disjoint $(c,d)$ on $P_{m'} \neq P_m$).} Cycle basis $s_{P_m}(a,b), s_{P_{m'}}(c,d)$ has determinant $(a+b)(c+d)\bigl[\eta_m \eta_{m'}^{-1}(cd)^{-1} + \eta_{m'} \eta_m^{-1}(ab)^{-1}\bigr]$, which vanishes iff $ab/(cd) = (\eta_{m'}/\eta_m)^2 \in \{\omega, \omega^2\}$, again impossible by~\eqref{eq:no-omega-in-U} since $ab/(cd) \in U$.
\item \textbf{Type C3b ($4$-column theta: $r_K = 3, c_K = 4$, doubled pair $P_m$ on $(a,b)$, single pairs on $c, d$).} Cyclic permutations of the three rows rescale the two global coordinates by $(\omega, \omega^2)$ (leaving every $2\times 2$ cycle-syndrome determinant unchanged), while any transposition of two rows acts via $\eta_m \mapsto \omega^k \eta_m^{-1}$ combined with the column inversion $x \mapsto x^{-1}$ on $U$ and swapping the two global coordinates (which preserves $2\times 2$ determinants up to sign). By this full $S_3$ row symmetry and $U$-shift invariance ($a = 1$), the cycle basis $s_{P_0}(1, b)$ and the $6$-cycle $(1, c, d)$ has determinant zero iff
\[
(b + 1) + \omega(b d^{-1} + c) + \omega^2(b c^{-1} + d) = 0.
\]
Raising to the $q$-th power ($\omega^q = \omega$, $x^q = x^{-1}$) and multiplying by $b$ yields $(1 + b) + \omega(d + b c^{-1}) + \omega^2(c + b d^{-1}) = 0$. Adding the two equations (using $\omega + \omega^2 = 1$) gives $(c + d)(1 + b/(cd)) = 0 \implies b = cd$; substituting back collapses the equation to $b + 1 = 0 \implies b = 1 = a$, contradicting distinctness.
\end{itemize}
Every rank-$1$ and rank-$2$ erasure core is therefore nonsingular, proving maximal recoverability for all even $s \ge 2$. (Independently cross-checked in \texttt{verify\_infinite\_normone.py} and \texttt{verify\_001c\_v2\_new\_theorems.py} over all $142{,}936$ rank-$2$ cores at $s = 4$, all $249{,}984$ normalized theta triples at $s = 6$, and all unrestricted multiplier pairs at $s \in \{2, 3, 4, 5\}$.)
\end{proof}

\subsection{Exact Per-Shard \texorpdfstring{$\F_2$}{F2}-Linear 4-Cycle Optimality and Rack-Aware Theorem Pair}

\begin{theorem}[Exact Per-Shard $\F_2$-Linear 4-Cycle Optimality on Even-$s$ Norm-One MR Grids]
\label{thm:normone-mr}
Let $s \ge 4$ be even ($q = 2^s$, $n = q + 1$, $\ell = 2s$), and let $C = \ker_{\F_{q^2}}(H)$ be the Norm-One MR grid code $T_{3\times(q+1)}(1,1,2)/\F_{q^2}$ with $\lambda = \omega, \mu = \omega^2 \in \F_4 \subset \F_q$. For every erased $4$-cycle $E = \{(i_1, x_0), (i_1, x_d), (i_2, x_0), (i_2, x_d)\}$ repaired at Site~$i_1$ in the per-shard direct-helper $\F_2$-linear model:
\begin{enumerate}
\item \textbf{Single-target optimum:} Every $\F_2$-linear single-target scheme downloads at least $P_1^*(s) = (2s-1)2^{s-1} + s$ WAN bits/symbol.
\item \textbf{Completed $4$-cycle optimum (no two-stage restriction):} Every per-shard $\F_2$-linear completed $4$-cycle repair scheme recovering all four erased shards at Site~$i_1$ downloads at least
\begin{equation}
\label{eq:total-star}
\mathrm{Total}^*_{\textup{per-shard}\,\F_2}(s) = s(q+3) - \frac{q}{2} = (2s-1)2^{s-1} + 3s \text{ WAN bits/symbol}.
\end{equation}
\item \textbf{Explicit achievability:} Both optima are achieved uniformly for every $4$-cycle by lifting the trace-adjoint map $\Gamma$ of Lemma~\ref{lem:gamma-constr} directly into $\operatorname{RowSpace}(H)$ via explicit dual completion.
\end{enumerate}
\end{theorem}

\begin{proof}
By $S_3$ row symmetry, assume $E = \{(0, x_0), (0, x_d), (1, x_0), (1, x_d)\}$ repaired at Site~$0$.

\emph{Explicit dual lifting and completion (Part~3).}
Write a general dual vector in $\operatorname{RowSpace}(H)$ as $h_{i,x} = R_i + C_x + u\,\Lambda_i^{(0)}(x) + v\,\Lambda_i^{(1)}(x)$. Given any $(\sigma(a), a, b)$ from Lemma~\ref{lem:gamma-constr} (with $b = a^q$ and rotation $u_0 \in U$ avoiding $\{x_0, x_d\}$), set
\begin{equation}
\label{eq:dual-lift}
\begin{aligned}
u &= \frac{a}{\lambda} = \omega^2 a, \qquad v = \frac{b}{\mu} = \omega b, \qquad R_1 = 0, \qquad R_2 = \sigma(a), \\
C_x &= ax + bx^{-1}, \qquad R_0 = \omega a x_d + \omega^2 b x_d^{-1}.
\end{aligned}
\end{equation}
Direct substitution gives $h_{1,x} = 0$ for all $x \in U$, $h_{2,x} = \sigma(a) + ax + bx^{-1} = d_x(a) \in \F_q$, $h_{0,x_d} = 0$, and $h_{0,x_0} = \omega a(x_0 + x_d) + \omega^2 b(x_0^{-1} + x_d^{-1}) = t(a)$. Since $\Norm(\omega(x_0+x_d)) = \omega^2 \Norm(x_0+x_d) \neq \omega \Norm(x_0+x_d) = \Norm(\omega^2(x_0^{-1}+x_d^{-1}))$, $t$ is bijective on $\F$. Letting $a$ range over an $\F_2$-basis of $\F$ gives $2s$ dual codewords recovering $(0, x_0)$ with Site-$1$ cost $0$ and Site-$2$ cost $P_1^*(s)$ (with $b_{x_0} = b_{x_d} = s$). For full $4$-cycle recovery, append binary bases of (i) the column parity $C_{x_0}$ ($2s$ equations) and (ii) $C_{x_d} + R_0$ ($2s$ equations, clearing $(0, x_d)$). This yields a $6s$-dimensional recovery system with target rank $6s$ on $((0,x_0), (1,x_0), (1,x_d))$ (and $(0, x_d)$ recovered locally via $R_0$ at $0$ WAN bits). On $(2, x_0)$ and $(2, x_d)$, the $2s$ Phase-$1$ equations span $\F_q$ (rank $s$ each), so extending each endpoint from $s$ to $2s$ bits adds only $2s$ WAN bits in total, achieving $P_1^*(s) + 2s = \mathrm{Total}^*(s)$ WAN bits.

\emph{General per-shard $\F_2$-linear lower bound (Parts~1 and~2).}
Part~1 follows directly from Lemma~\ref{lem:absorption} and Theorem~\ref{thm:baer-all-s}. For Part~2, let $V_{6s} \le C^\perp$ be any $6s$-dimensional $\F_2$-subspace of dual codewords whose physical target coefficients $(A(v), B(v), C(v))$ on $((0,x_0), (1,x_0), (1,x_d))$ form an $\F_2$-isomorphism onto $\F^3$, with $v_{0, x_d} = 0$ (achieved by subtracting $v_{0,x_d} R_0$). Applying Lemma~\ref{lem:absorption} zeroes Site~$1$ on every untouched column $x \in A = U \setminus \{x_0, x_d\}$ without increasing per-shard WAN bandwidth. In the cleaned target coordinates
\begin{equation}
\label{eq:cleaned-coords}
t(v) := A(v) + B(v) + C(v), \qquad \beta(v) := B(v), \qquad \gamma(v) := C(v),
\end{equation}
every $v \in V_{6s}$ takes the exact form
\begin{align*}
v_{2, x} &= f_v(x) := \sigma(v) + a(v)x + b(v)x^{-1} \quad (x \in A), \\
v_{2, x_0} &= f_v(x_0) + B(v), \qquad v_{2, x_d} = f_v(x_d) + C(v),
\end{align*}
where $t(v) = \omega a(v)(x_0 + x_d) + \omega^2 b(v)(x_0^{-1} + x_d^{-1})$. (Note that distinguishing $t = A + B + C$ from the physical coordinate $A$ is essential: using $A = 0$ instead of $t = 0$ allows nonzero vectors vanishing identically on $A$, whereas $t = 0$ eliminates that degeneracy.)

Let $b_0 := \rank_{\F_2}(v_{2,x_0})$, $b_d := \rank_{\F_2}(v_{2,x_d})$, and $k := 4s - (b_0 + b_d) \in \{0, \dots, 4s\}$, so the total WAN bandwidth is $\mathrm{Total} = (4s - k) + \sum_{x \in A} b_x$. Let $W_{2s} := \{v \in V_{6s} : B(v) = C(v) = 0\}$, which has exact dimension $2s$ and satisfies $t = A$ (bijective) on $W_{2s}$.
\begin{itemize}
\item \textbf{Case $k = 0$ ($b_0 = b_d = 2s$).} Restricting to $W_{2s}$ cannot increase column ranks, and $W_{2s}$ satisfies axioms (A1)--(A2). By Theorem~\ref{thm:baer-all-s}, $\sum_{x \in A} b_x \ge B_{\mathrm{unt}}^*(s)$, so $\mathrm{Total} \ge 4s + B_{\mathrm{unt}}^*(s) = \mathrm{Total}^*(s)$.
\item \textbf{Case $k \ge 1$.} Define the kernel subspace
\[
K := V_{6s} \cap \ker(t) \cap \ker(v_{2,x_0}) \cap \ker(v_{2,x_d}).
\]
By subadditivity of codimension, $\dim_{\F_2} K \ge 6s - 2s - b_0 - b_d = k$. Choose any $k$-dimensional subspace $K' \le K$. Because $t$ is injective on $W_{2s}$ and vanishes identically on $K'$, we have $W_{2s} \cap K' = \{0\}$, so $U_D := W_{2s} \oplus K'$ has exact dimension $D = 2s + k$.

We verify the \emph{triple-injectivity} ($\le 2$ untouched zeros) property on $U_D$: if $v = w + u \in U_D$ ($w \in W_{2s}$, $u \in K'$) vanishes on at least $3$ columns of $A$, then $a(v)x^2 + \sigma(v)x + b(v)$ vanishes identically, so $a(v) = b(v) = \sigma(v) = 0$, hence $f_v \equiv 0$ and $t(v) = 0$. Since $t(K') = 0$ and $t$ is injective on $W_{2s}$, this forces $w = 0$, so $v = u \in K'$. Then $0 = v_{2,x_0}(u) = f_u(x_0) + B(u) = B(u)$ and similarly $C(u) = 0$, whence $A(u) = t(u) + B(u) + C(u) = 0$; target injectivity on $V_{6s}$ forces $v = 0$.

Triple-injectivity on $U_D$ supplies two complementary bounds in terms of the restricted ranks $r_x := \dim_{\F_2}(v_{2,x}(U_D)) \le b_x$ and restricted kernels $\widetilde{K}_x := \ker(v_{2,x}|_{U_D}) \le U_D$ ($\dim_{\F_2} \widetilde{K}_x = D - r_x = 2s + k - r_x$):
\begin{enumerate}
\item \emph{Triple-injectivity rank bound:} Sorting the $q - 1$ restricted untouched ranks $r_1 \le \dots \le r_{q-1}$ on $U_D$, any three columns have trivial kernel intersection, so $r_1 + r_2 + r_3 \ge D$ and $r_j \ge \lceil D / 3 \rceil$ for all $j \ge 3$. Since $\sum_{x \in A} b_x \ge \sum_{x \in A} r_x$,
\begin{equation}
\label{eq:ti-bound}
\mathrm{Total} \ge (4s - k) + (2s + k) + (q - 4)\left\lceil \frac{2s + k}{3} \right\rceil = 6s + (q - 4)\left\lceil \frac{2s + k}{3} \right\rceil.
\end{equation}
\item \emph{Generalized-$k$ Grassmann chord bound (for $1 \le k \le s$):} Writing $e_x := s - r_x$ (so $\dim_{\F_2} \widetilde{K}_x = s + k + e_x$) and $E := \max_{x \in A} e_x$, if $E \le 0$ then $\sum_{x \in A} e_x \le 0$ and $\mathrm{Total} \ge (4s-k) + s(q-1) = \mathrm{Total}^*(s) + (q/2 - k) > \mathrm{Total}^*(s)$ since $k \le s < q/2$ for all $s \ge 3$. If $E \ge 1$, the pairwise disjointness of $\{(\widetilde{K}_i \cap \widetilde{K}_j) \setminus \{0\}\}_{j \in A \setminus \{i\}}$ inside $\widetilde{K}_i \setminus \{0\}$ ($\dim \widetilde{K}_i = s + k + E$, $\dim(\widetilde{K}_i \cap \widetilde{K}_j) \ge 2s + k - r_i - r_j = k + E + e_j$) with the chord $2^{\max(0, k + E + e)} - 1 \ge 2^{k + E}(1 + e) - 1$ yields
\[
\sum_{x \in A} e_x \le E + 2 + \left\lfloor \frac{q - 3}{2^{k + E}} \right\rfloor \le M_k := \max\!\left\{s + 2,\; 3 + \left\lfloor \frac{q - 3}{2^{k + 1}} \right\rfloor\right\},
\]
giving
\begin{equation}
\label{eq:genk-chord}
\mathrm{Total} \ge (4s - k) + \sum_{x \in A} r_x = s(q + 3) - k - \sum_{x \in A} e_x \ge s(q + 3) - k - M_k.
\end{equation}
\end{enumerate}
Together,~\eqref{eq:ti-bound} (for $k \ge 2$ at $s = 4$, and $k \ge s + 1$ at $s \ge 5$) and~\eqref{eq:genk-chord} (for $k = 1$ at $s = 4$, and $1 \le k \le s$ at $s \ge 5$) strictly exceed $\mathrm{Total}^*(s) = s(q+3) - q/2$ for every even $s \ge 4$ (indeed every $s \ge 4$) and every $1 \le k \le 4s$:
\begin{itemize}
\item At $s = 4$ ($q = 16$, $s(q+3) = 76$, $\mathrm{Total}^* = 68$): for $k = 1$, $M_1 = \max(6, 3 + \lfloor 13/4 \rfloor) = 6$, so~\eqref{eq:genk-chord} gives $\mathrm{Total} \ge 76 - 1 - 6 = 69 > 68$ (and $E \le 0$ gives $68 + (8 - 1) = 75 > 68$). For $k \ge 2$,~\eqref{eq:ti-bound} gives $\mathrm{Total} \ge 24 + 12\lceil (8+k)/3 \rceil \ge 24 + 48 = 72 > 68$.
\item For all $s \ge 5$: when $1 \le k \le s$, we have $k + s + 2 \le 2s + 2 < 2^{s-1} = q/2$, while $3 + k + \lfloor (q-3)/2^{k+1} \rfloor$ is convex in $k \in [1, s]$ with endpoint values $q/4 + 3 < q/2$ at $k = 1$ and $s + 3 < q/2$ at $k = s$; hence $k + M_k < q/2$ and~\eqref{eq:genk-chord} strictly exceeds $\mathrm{Total}^*(s)$. When $k \ge s + 1$, $\lceil (2s+k)/3 \rceil \ge s + 1$, so~\eqref{eq:ti-bound} gives at least $6s + (q-4)(s+1) = \mathrm{Total}^*(s) + (3q/2 - s - 4) > \mathrm{Total}^*(s)$ (since $3\cdot 2^{s-1} > s + 4$ for all $s \ge 5$).
\end{itemize}
(Also machine-checked universally for \emph{all} $s \ge 4$ and \emph{all} $1 \le k \le 4s$ in pure-kernel Lean~4.37.1 in \texttt{Char2TraceRepairV2.lean}, Theorem \texttt{genK\_global\_optimality\_all\_s}.)
\end{itemize}
Thus every $k \ge 1$ is strictly suboptimal, proving $\mathrm{Total} \ge \mathrm{Total}^*(s)$.
\end{proof}

\begin{proposition}[Rack-Aware Site-Aggregated Companion Bound]
\label{prop:rack-pair}
Under the rack-aware storage model~\cite{HLSH2019,CB2020}, where remote Sites~$1$ and~$2$ may linearly aggregate their surviving shards inside each site before WAN transmission, the exact minimum cross-site WAN bandwidth for a $4$-cycle erasure on $T_{3\times(2^s+1)}(1,1,2)/\F_{2^{2s}}$ (even $s \ge 2$) is $2s$ bits/symbol for single-target Phase~$1$ and $6s$ bits/symbol for completed $4$-cycle recovery at Site~$0$ ($8/24$ bits at $s=4$, $12/36$ at $s=6$, $16/48$ at $s=8$).
\end{proposition}

\begin{proof}
Because $C$ is MR and the $4$-cycle $E$ has cyclomatic number $\beta_1(E) = 1 \le h = 2$ (and deleting the single local row check $R_0$ leaves a rank-$3$ free set $((0, x_0), (1, x_0), (1, x_d))$ whose values are jointly uniform over $\F_{2^{2s}}^3$ given Site~$0$'s surviving shards), the conditional entropy of $(0, x_0)$ given Site~$0$'s surviving shards is $2s$ bits and that of the triple $((0, x_0), (1, x_0), (1, x_d))$ is $6s$ bits. For single-target repair of $(0, x_0)$, $2s$ bits is achieved by having Site~$2$ aggregate its linear combination $\sum_{x \in U} d_x(a) c_{2,x}$ into $2s$ trace bits (one per binary basis element of $\F_{2^{2s}}$). For completed $4$-cycle recovery (which determines $(0, x_d)$ from $(0, x_0)$ locally via $R_0$), $6s$ bits is achieved by having Site~$2$ transmit those $2s$ aggregated trace bits plus the two full symbols $c_{2, x_0}$ and $c_{2, x_d}$ ($6s$ bits total, $0$ bits from Site~$1$).
\end{proof}

\begin{figure}[t]
\centering
\includegraphics[width=\textwidth]{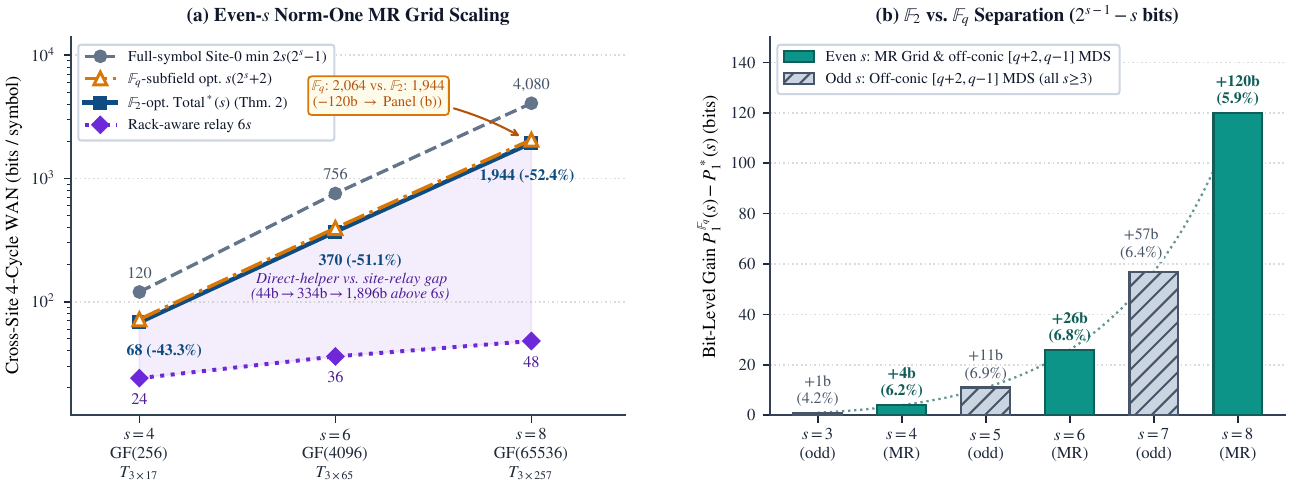}
\caption{(a) Exact cross-site $4$-cycle Site-$0$ reconstruction WAN scaling on the even-$s$ Norm-One MR grids $T_{3\times(2^s+1)}(1,1,2)/\F_{2^{2s}}$ ($s = 4, 6, 8$), contrasting per-shard $\F_2$-linear optimality $\mathrm{Total}^*(s) = (2s-1)2^{s-1} + 3s$ ($-43.3\%$, $-51.1\%$, $-52.4\%$ vs.\ exact Site-$0$ full-symbol minimum $2s(2^s-1) = 120, 756, 4{,}080$ bits) with optimal $\F_q$-subfield repair $s(2^s+2)$ and rack-aware site aggregation $6s$~\cite{HLSH2019,CB2020}. (b) Strict bit-level vs.\ subfield-linear separation $P_1^{\F_q}(s) - P_1^*(s) = 2^{s-1} - s$ bits across uniform $s \in \{3, 4, 5, 6, 7, 8\}$ ($4, 26, 120$ bits on the even-$s$ MR grids; hatched odd-$s$ bars hold for both off-conic non-GRS and standard on-conic $[q+2,q-1]$ GRS codes by Theorems~\ref{thm:mobius-sep}--\ref{thm:on-conic-uncond}).}
\label{fig:infinite-scaling}
\end{figure}

Theorem~\ref{thm:normone-mr} and Proposition~\ref{prop:rack-pair} contrast the WAN models quantitatively on every even-$s$ Norm-One MR grid. Under full-symbol reconstruction at Site~$0$, downloading Site~$0$'s $q-1$ local symbols together with any $q-1$ full symbols from Site~$2$ that include both endpoint columns $(2, x_0)$ and $(2, x_d)$ leaves $q+5$ undownloaded symbols forming a maximal MR-recoverable erasure pattern of cyclomatic number~$2$ (verified full rank $21/21$, $69/69$, and $261/261$ at $s=4, 6, 8$ in \texttt{verify\_infinite\_normone.py}), so the exact full-symbol minimum for both single-target and completed $4$-cycle reconstruction at Site~$0$ is $2s(q-1)$ bits ($120$, $756$, and $4{,}080$ bits at $s=4, 6, 8$). Without cross-shard site aggregation, per-shard $\F_2$-linear repair reduces Site-$0$ reconstruction WAN to $P_1^*(s) = (2s-1)2^{s-1}+s$ on single-target Phase~$1$ ($-50.0\%$ [$60/120$], $-52.6\%$ [$358/756$], $-52.7\%$ [$1{,}928/4{,}080$]) and to $\mathrm{Total}^*(s) = (2s-1)2^{s-1}+3s$ on completed $4$-cycle reconstruction ($-43.3\%$ [$68/120$], $-51.1\%$ [$370/756$], $-52.4\%$ [$1{,}944/4{,}080$]); charging $+4s$ bits to both sides for final delivery of the two reconstructed Site-$1$ shards back to Site~$1$ gives $84/136$ ($-38.2\%$), $394/780$ ($-49.5\%$), and $1{,}976/4{,}112$ ($-51.9\%$). Enabling intra-site linear aggregation lowers Site-$0$ reconstruction WAN to $6s$ bits ($24/36/48$ bits) when remote sites run an intra-site relay proxy. Table~\ref{tab:infinite-family} and Fig.~\ref{fig:infinite-scaling} summarize this scaling across $s = 3, 4, 5, 6, 8$.

\begin{table}[t]
\centering
\caption{Exact $\F_2$-linear optima (Theorems~\ref{thm:baer-all-s} and~\ref{thm:normone-mr}), exact $\F_q$-linear optima and strict bit-level separation $2^{s-1} - s$ (Theorem~\ref{thm:mobius-sep}), rack-aware site-aggregated optimum $6s$ (Proposition~\ref{prop:rack-pair}), and exact Site-$0$ full-symbol $4$-cycle minimum $2s(2^s-1)$ (including $+4s$ delivery back to Site~$1$ adds $4s$ to both $\mathrm{Total}^*$ and Full, yielding $84/136$, $394/780$, $1{,}976/4{,}112$). $^\dagger$MR-grid columns ($\mathrm{Total}^*$, Rack, Full) apply to even $s \ge 4$ where $T_{3\times(2^s+1)}(1,1,2)$ exists; odd-$s$ rows list abstract Baer-subline and standard on-conic $[q+2, q-1]$ GRS single-target optima ($P_1^*, P_1^{\F_q}, B_{\mathrm{unt}}^*$) only (Theorem~\ref{thm:mr-dichotomy} rules out all unrestricted multipliers $(\lambda, \mu) \in (\F_{q^2}\setminus\{0,1\})^2$ for every odd $s \ge 3$).}
\label{tab:infinite-family}
\scriptsize
\setlength{\tabcolsep}{2.0pt}
\begin{tabular}{@{}rccccrrrrrr@{}}
\toprule
& & & & & \multicolumn{4}{c}{Baer Subline (All $s \ge 3$)} & \multicolumn{2}{c}{Even-$s$ MR Grid} \\
\cmidrule(lr){6-9} \cmidrule(lr){10-11}
$s$ & Field & $n$ & $\ell$ & MR Grid? & $P_1^*$ & $P_1^{\F_q}$ & Sep. & $B_{\mathrm{unt}}^*$ & $\mathrm{Total}^*$ & Rack / Full \\
\midrule
$3$ & $\GF(64)$ & $9$ & $6$ & No (Thm.~\ref{thm:mr-dichotomy}) & $\mathbf{23}$ & $24$ & $\mathbf{1}$b & $\mathbf{17}$ & --- & --- \\
$4$ & $\GF(256)$ & $17$ & $8$ & \textbf{Yes} ($\omega \in \F_{16}$) & $\mathbf{60}$ & $64$ & $\mathbf{4}$b & $\mathbf{52}$ & $\mathbf{68}$ & $24$ / $120$ \\
$5$ & $\GF(1024)$ & $33$ & $10$ & No (Thm.~\ref{thm:mr-dichotomy}) & $\mathbf{149}$ & $160$ & $\mathbf{11}$b & $\mathbf{139}$ & --- & --- \\
$6$ & $\GF(4096)$ & $65$ & $12$ & \textbf{Yes} ($\omega \in \F_{64}$) & $\mathbf{358}$ & $384$ & $\mathbf{26}$b & $\mathbf{346}$ & $\mathbf{370}$ & $36$ / $756$ \\
$8$ & $\GF(65536)$ & $257$ & $16$ & \textbf{Yes} ($\omega \in \F_{256}$) & $\mathbf{1{,}928}$ & $2{,}048$ & $\mathbf{120}$b & $\mathbf{1{,}912}$ & $\mathbf{1{,}944}$ & $48$ / $4{,}080$ \\
\midrule
$s \ge 3$ & $\F_{2^{2s}}$ & $2^s{+}1$ & $2s$ & Even $s \ge 2$ & $(2s{-}1)2^{s-1}{+}s$ & $s 2^s$ & $2^{s-1}{-}s$ & $(2s{-}1)2^{s-1}{-}s$ & $(2s{-}1)2^{s-1}{+}3s^\dagger$ & $6s^\dagger$ / $2s(2^s{-}1)^\dagger$ \\
\bottomrule
\end{tabular}
\end{table}

\section{M\"obius Pullback to Off-Conic \texorpdfstring{$[q+2,q-1]$}{[q+2,q-1]} MDS Codes and Strict \texorpdfstring{$\F_2$}{F2} vs.\ \texorpdfstring{$\F_q$}{Fq} Separation}
\label{sec:mobius}

Why does the norm-one subgroup $U \subset \F_{q^2}^\times$ admit exact trace-repair characterization for all $s \ge 3$? All Baer $\F_q$-sublines of $\PG(1, q^2)$ are $\PGL(2, q^2)$-equivalent, so $U$ is a M\"obius image of the canonical subfield line $\mathbb{P}^1(\F_q) = \F_q \cup \{\infty\}$.

\begin{theorem}[M\"obius Pullback, Off-Conic ${[q+2, q-1]}$ MDS Arc, and Strict $\F_2$ vs.\ $\F_q$ Separation]
\label{thm:mobius-sep}
For every integer $s \ge 3$ ($q = 2^s$, $\F = \F_{q^2}$), fix any $\rho \in \F \setminus \F_q$ with $\Tr(\rho) = 1$ and $\Norm(\rho) = \delta \in \F_q^\times$.
\begin{enumerate}
\item \textbf{M\"obius bijection and off-conic $[q+2, q-1]$ non-GRS MDS code.} The fractional linear map $\phi \in \PGL(2, q^2)$ given by
\begin{equation}
\label{eq:mobius-map}
\phi(u) := \frac{u + \rho}{u + \rho^q} \quad (u \in \F_q), \qquad \phi(\infty) := 1, \qquad \phi^{-1}(x) = \frac{\rho + \rho^q x}{x + 1} \quad (x \neq 1),
\end{equation}
maps $\mathbb{P}^1(\F_q)$ bijectively onto $U$. For every $(\sigma, a, b) \in \F^3$ and every $u \in \F_q$,
\begin{equation}
\label{eq:mobius-pullback}
d_{\phi(u)}(\sigma, a, b) = \frac{P(u)}{D(u)}, \qquad D(u) := (u + \rho)(u + \rho^q) = u^2 + u + \delta \in \F_q^\times,
\end{equation}
where $P(u) = c_2 u^2 + c_1 u + c_0 \in \F[u]_{\le 2}$ with $c_2 = \sigma + a + b$, $c_1 = \sigma$, $c_0 = \delta\sigma + \rho^2 a + \rho^{2q} b$ (determinant $(\rho + \rho^q)^2 = 1$, and $d_{\phi(\infty)} = c_2$). Because $D(u) \in \F_q^\times$ preserves both $\F_q$-ranks and $\F_2$-ranks, the $q+1$ helper coordinates form the dual of the extended $[q+1, q-2]$ GRS code over $\F_{q^2}$ evaluated on the Baer subline $\mathbb{P}^1(\F_q)$ (lying on the unique conic $X_0^2 = X_1 X_2$ in $\PG(2, q^2)$). Adjoining the off-conic target $P_T = (0, \alpha, \beta)$ ($\alpha\beta \neq 0$, $\Norm(\alpha) \neq \Norm(\beta)$, which does not lie on $X_0^2 = X_1 X_2$) yields a length-$(q+2)$, dimension-$(q-1)$ \emph{non-GRS} MDS code whose parity-check columns form a $(q+2)$-arc in $\PG(2, q^2)$, and Theorem~\ref{thm:baer-all-s} determines the exact $\F_2$-linear repair optimum $P_1^*(s)$ for repairing this off-conic target node from the $q+1$ Baer-subline helpers.
\item \textbf{Exact $\F_q$-linear optimality.} Over all $\F_q$-linear repair schemes ($\dim_{\F_q} S = 2$), the exact minimum bandwidths are
\begin{equation}
\label{eq:fq-opt}
P_1^{\F_q}(s) = s \cdot 2^s, \qquad B_{\mathrm{unt}}^{\F_q}(s) = s(2^s - 2), \qquad \mathrm{Total}^{\F_q}_{\textup{per-shard}}(s) = s(2^s + 2) \text{ (even } s \ge 4\text{)}.
\end{equation}
\item \textbf{Strict bit-level separation.} For every $s \ge 3$ (and every even $s \ge 4$ on the Norm-One MR grid $T_{3\times(2^s+1)}(1,1,2)/\F_{2^{2s}}$), bit-level $\F_2$-linear trace repair strictly beats optimal $\F_q$-linear subfield repair by
\[
P_1^{\F_q}(s) - P_1^*(s) = \mathrm{Total}^{\F_q}_{\textup{per-shard}}(s) - \mathrm{Total}^*_{\textup{per-shard}\,\F_2}(s) = 2^{s-1} - s \text{ bits}.
\]
\end{enumerate}
\end{theorem}

\begin{proof}
(1) For $u \in \F_q$, $\phi(u)^q = (u + \rho^q)/(u + \rho) = \phi(u)^{-1}$, so $\phi(u) \in U \setminus \{1\}$; the inverse formula $\phi^{-1}(x) = (\rho + \rho^q x)/(x+1)$ satisfies $(\phi^{-1}(x))^q = (\rho^q + \rho x^{-1})/(x^{-1} + 1) = \phi^{-1}(x) \in \F_q$, proving bijectivity. Expanding $\sigma + a \frac{u+\rho}{u+\rho^q} + b \frac{u+\rho^q}{u+\rho}$ over the common denominator $D(u) = (u+\rho)(u+\rho^q) = u^2 + \Tr(\rho)u + \Norm(\rho) = u^2 + u + \delta \in \F_q^\times$ (nonzero since $X^2 + X + \delta$ is irreducible over $\F_q$) directly yields~\eqref{eq:mobius-pullback}. The linear map $(\sigma, a, b) \mapsto (c_2, c_1, c_0)$ has determinant $\rho^{2q} + \rho^2 = (\rho + \rho^q)^2 = 1 \neq 0$ (up to sign in characteristic~$2$). For the $(q+2)$-arc property, any secant through $x_1 \neq x_2$ in $U$ passes through $P_T = (0, \alpha, \beta)$ iff $\alpha(x_1^{-1} + x_2^{-1}) + \beta(x_1 + x_2) = 0$, i.e., $\alpha/\beta = x_1 x_2 \in U$, contradicting $\Norm(\alpha) \neq \Norm(\beta)$.

(2) \emph{Achievability:} Choose any silent helper $x_* \in A = U \setminus \{x_0, x_d\}$ and set $b(a) = a^q$, $\sigma(a) = \Tr(a x_*)$ for $a \in \F$. This map is $\F_q$-linear in $a$ and gives $d_x(a) = \Tr(a(x + x_*)) \in \F_q$, with $b_{x_*} = 0$ and $b_x = s$ for all $x \neq x_*$, while $t(a) = \alpha a + \beta a^q$ is bijective since $\Norm(\alpha) \neq \Norm(\beta)$. This achieves $P_1 = s\cdot q$, $B_{\mathrm{unt}} = s(q-2)$, and $\mathrm{Total} = s(q+2)$.

\emph{Lower bound:} In any $\F_q$-linear scheme, $\dim_{\F_q} S = 2$ and every $b_x = s \cdot \dim_{\F_q}(d_x(S)) \in \{0, s, 2s\}$. Let $n_0$ be the number of silent columns ($b_x = 0$). Because every nonzero $v \in S$ has at most $2$ zeros in $U$, we have $n_0 \le 2$:
\begin{itemize}
\item $n_0 = 0 \implies \sum_{x \in U} b_x \ge s(q+1) > sq$ and $\sum_{x \in A} b_x \ge s(q-1) > s(q-2)$;
\item $n_0 = 1 \implies \sum_{x \in U} b_x \ge sq$ and $\sum_{x \in A} b_x \ge s(q-2)$;
\item $n_0 = 2$ (silent at $x_1 \neq x_2$): every $v \in S$ must have $d_x(v) = \lambda(v) x^{-1}(x+x_1)(x+x_2)$, and $\dim_{\F_q} S = 2$ forces $\lambda(S) = \F$, so $b_x = 2s$ on all remaining $q-1$ columns. Hence $\sum_{x \in U} b_x = 2s(q-1) > sq$ and $\sum_{x \in A} b_x \ge 2s(q-3) \ge s(q-2)$ for all $q \ge 4$.
\end{itemize}
For per-shard $\F_q$-linear $4$-cycle repair, $k = 4s - (b_0 + b_d) \in \{0, s, 2s, 3s, 4s\}$: $k = 0$ gives at least $4s + s(q-2) = s(q+2)$, while $k \ge s$ gives at least $6s + (q-4)s = s(q+2)$ by~\eqref{eq:ti-bound} (since $r_j \in \{0, s, 2s\}$ and $r_1 + r_2 + r_3 \ge 2s + k \ge 3s$ implies $r_j \ge s$ for all $j \ge 3$).

(3) Subtracting~\eqref{eq:thm1-bounds} and~\eqref{eq:total-star} from~\eqref{eq:fq-opt} immediately gives $2^{s-1} - s > 0$ for all $s \ge 3$.
\end{proof}

\begin{theorem}[Unconditional Optimal Bit-Level Repair of Standard On-Conic ${[q+2, q-1]}$ GRS Codes]
\label{thm:on-conic-uncond}
For \emph{every} integer $s \ge 3$ ($q = 2^s$) and \emph{every} off-subline evaluation point $u_T \in \F_{q^2} \setminus \F_q$, consider the standard extended $[q+2, q-1]$ GRS code over $\F_{q^2}$ evaluated on $\mathbb{P}^1(\F_q) \cup \{u_T\}$. Fix any $\rho \in \F_{q^2} \setminus (\F_q \cup \{u_T, u_T^q\})$ with $\Tr(\rho) = 1$ (at least $q - 2 \ge 6$ choices exist), set $x_T := \phi(u_T) = (u_T + \rho)/(u_T + \rho^q) \in \F_{q^2}^\times \setminus U$, $N_T := \Norm(x_T) \in \F_q^\times \setminus \{1\}$, and let $u_0 := x_T / \sqrt{N_T} \in U$ (where $\sqrt{N_T} := N_T^{q/2} \in \F_q^\times$ is the unique square root in characteristic~$2$). Then:
\begin{enumerate}
\item The target evaluation map $t_{u_0}(a) := \sigma_{u_0}(a) + a x_T + a^q x_T^{-1}$ of Lemma~\ref{lem:gamma-constr} is an $\F_2$-linear bijection of $\F_{q^2}$.
\item Consequently, the explicit trace-adjoint scheme $\Gamma$ rotated by $u_0$ repairs the node $u_T$ from all $q + 1$ helpers on $\mathbb{P}^1(\F_q)$ using exactly $P_1^*(s) = (2s - 1)2^{s-1} + s$ bits, no $\F_2$-linear scheme achieves fewer bits, and optimal $\F_q$-linear repair requires exactly $s \cdot 2^s$ bits (strict separation $2^{s-1} - s$ bits).
\item \textbf{Partial-column optimum on any $(q - 1)$-subset $A \subset \mathbb{P}^1(\F_q)$ and Delsarte LP separation on standard GRS codes:} For \emph{any} prescribed pair of distinguished active helpers $\{u_1, u_2\} \subset \mathbb{P}^1(\F_q)$ and complementary $(q - 1)$-subset $A := \mathbb{P}^1(\F_q) \setminus \{u_1, u_2\}$, every all-helper $\F_2$-linear repair scheme for $u_T$ downloads at least $B_{\mathrm{unt}}^*(s) = (2s - 1)2^{s-1} - s$ bits across $A$ (versus exact $\F_q$-linear minimum $s(2^s - 2)$ bits across $A$), and pulling back the scheme of Part~(2) by a suitable element $\tau \in \mathrm{Stab}_{\PGL(2,q)}(u_T)$ attains exact partial bandwidth $\sum_{u \in A} b_u = B_{\mathrm{unt}}^*(s)$ simultaneously with $b_{u_1} = b_{u_2} = s$ and total bandwidth $P_1^*(s)$. Both $Q^+(3, q)$ regulus rigidity (Lemma~\ref{lem:rigidity}) and Theorem~\ref{thm:delsarte-all-s}'s all-$s$ Delsarte LP separation for this partial-column objective apply verbatim to standard on-conic $[q+2, q-1]$ GRS codes. (By contrast, standalone $d = q - 1 = k$ MDS repair with $u_1, u_2$ silent forces every remaining helper to send all $2s$ bits, costing $2s(q - 1)$ bits with zero $\F_2$-vs.-$\F_q$ separation.)
\end{enumerate}
\end{theorem}

\begin{proof}
(1) Since $\Tr(\rho) = 1$ defines a $q$-element affine set in $\F_{q^2} \setminus \F_q$ and $|\{u_T, u_T^q\}| = 2$, at least $q - 2 \ge 6$ choices of $\rho$ avoid $\{u_T, u_T^q\}$, ensuring $x_T = \phi(u_T) \notin \{0, \infty\} \cup U$, hence $N_T := \Norm(x_T) \in \F_q^\times \setminus \{1\}$. Putting $y := \sqrt{N_T} = N_T^{q/2} \in \F_q^\times \setminus \{1\}$, we have $u_0 := x_T / y \in U$ since $\Norm(u_0) = N_T / y^2 = 1$.

Suppose $a \in \ker(t_{u_0})$, so $\sigma_{u_0}(a) = a x_T + a^q x_T^{-1}$. Because $\sigma_{u_0}(a) \in \F_q$, the right-hand side is fixed by the $q$-th power Frobenius:
\[
a x_T + a^q x_T^{-1} = a^q x_T^q + a x_T^{-q} \iff (a x_T + a^q x_T^q)(1 + N_T^{-1}) = 0.
\]
Since $N_T \neq 1$, this forces $a x_T \in \F_q$, so $a = c\, x_T^{-1}$ for some $c \in \F_q$. Substituting $a = c x_T^{-1}$ back into $t_{u_0}(a) = 0$ yields $\sigma_{u_0}(c x_T^{-1}) = c(1 + N_T^{-1})$, i.e., $c \in \ker(M)$ for the $\F_2$-linear map $M : \F_q \to \F_q$, $M(c) := \sigma_{u_0}(c x_T^{-1}) + (1 + N_T^{-1}) c$. Taking the $T$-adjoint $M^* : \F_q \to \F_q$ via $T(\lambda M(c)) = T(M^*(\lambda) c)$ and using $T(\lambda \sigma_{u_0}(c x_T^{-1})) = \Tr_{\F/\F_2}(u_0 \Gamma(\lambda) c x_T^{-1}) = T\bigl(c \Tr(u_0 \Gamma(\lambda) x_T^{-1})\bigr)$, we obtain
\[
M^*(\lambda) = \Tr\bigl(u_0 \Gamma(\lambda) x_T^{-1}\bigr) + (1 + N_T^{-1})\lambda.
\]
By construction $u_0 x_T^{-1} = y^{-1} \in \F_q^\times$, while from~\eqref{eq:gamma-def} we have $\Tr(\Gamma(\lambda)) = \Tr(u^2 + \varepsilon\theta) = \varepsilon = T(\lambda) \in \{0, 1\}$. Therefore
\[
M^*(\lambda) = 0 \iff (1 + y^{-2})\lambda = \frac{T(\lambda)}{y}.
\]
If $T(\lambda) = 0$, then $1 + y^{-2} \neq 0$ (as $y \neq 1$) forces $\lambda = 0$. If $T(\lambda) = 1$, solving for $\lambda$ gives
\[
\lambda = \frac{y^{-1}}{1 + y^{-2}} = \frac{y}{(y + 1)^2} = \frac{1}{y + 1} + \left(\frac{1}{y + 1}\right)^2.
\]
Applying the Frobenius-invariant absolute trace $T$ gives $T(\lambda) = T((y+1)^{-1}) + T((y+1)^{-2}) = 0$, contradicting $T(\lambda) = 1$. Hence $\ker(M^*) = \{0\}$, so $\ker(M) = \{0\}$ and $\ker(t_{u_0}) = \{0\}$; since $\F_{q^2}$ is finite, $t_{u_0}$ is bijective.

(2) Because every nonzero dual codeword in a target-bijective repair subspace of the $[q+2, q-1]$ GRS code has degree at most~$2$ and is nonzero at $u_T$, it vanishes on at most~$2$ points of $\mathbb{P}^1(\F_q)$. Note also that arbitrary nonzero GRS column multipliers $w_j \in \F_{q^2}^\times$ (in particular $w_j = 1/(u_j - u_T)$) act as $\F_2$-linear bijections of $\F_{q^2}$ and therefore leave every per-column $\F_2$-rank $b_j$ unchanged. The $\le 2$-zeros property is all Lemma~\ref{lem:chord-p1} and the $\F_q$-linear lower bound of Theorem~\ref{thm:mobius-sep}(2) require, giving lower bounds $P_1^*(s)$ (for $\F_2$-linear) and $s\cdot 2^s$ (for $\F_q$-linear). Part~(1) shows that $\Gamma$ rotated by $u_0$ recovers $u_T$ at exact cost $P_1^*(s)$. For $\F_q$-linear achievability at $s\cdot 2^s$, the scheme $d_x(a) = \Tr(a x_*) + a x + a^q x^{-1}$ ($x_* \in U$) evaluates at $x_T \notin U$ to $a(x_T + x_*) + a^q(x_T^{-1} + x_*^{-1})$, which is bijective because
\[
\frac{\Norm(x_T + x_*)}{\Norm(x_T^{-1} + x_*^{-1})} = \Norm(x_T x_*) = \Norm(x_T) \neq 1.
\]

(3) For the lower bound on $A = \mathbb{P}^1(\F_q) \setminus \{u_1, u_2\}$ ($|A| = q - 1$), under the M\"obius pullback~\eqref{eq:mobius-pullback}, the evaluations take the form $d_x(v) = \sigma(v) + a(v)x + b(v)x^{-1}$ on $U$ with target $t(v) = d_{x_T}(v) = \sigma(v) + a(v)x_T + b(v)x_T^{-1}$. On any helper kernel $K_i = \ker(d_{x_i})$, $a(v) = b(v) = 0$ forces $0 = d_{x_i}(v) = \sigma(v)$, hence $t(v) = 0$ and $v = 0$; thus $v \mapsto (a(v), b(v))$ is injective on $K_i$, so Lemma~\ref{lem:rigidity} ($Q^+(3,q)$ rigidity) and Theorem~\ref{thm:baer-all-s}(1) apply verbatim and prove $\sum_{u \in A} b_u \ge B_{\mathrm{unt}}^*(s)$ (and Theorem~\ref{thm:delsarte-all-s}'s mixed-alphabet LP separation holds for the exact same profile $R_1$). For achievability, consider the stabilizer $\mathrm{Stab}_{\PGL(2,q)}(u_T)$: under $\psi(u) := (u - u_T)/(u - u_T^q)$ (which maps $\mathbb{P}^1(\F_q) \xrightarrow{\sim} U$ and $u_T \mapsto 0$), $\mathrm{Stab}_{\PGL(2,q)}(u_T) = \{\psi^{-1} \circ (\cdot c) \circ \psi : c \in U\}$ has order $q + 1$ and acts simply transitively on $\mathbb{P}^1(\F_q)$. Pulling back the homogeneous degree-$2$ form $F(X, Y) = c_2 X^2 + c_1 XY + c_0 Y^2$ of each dual polynomial $P(u) = F(u, 1)$ from Part~(2) by $\tau \in \mathrm{Stab}_{\PGL(2,q)}(u_T)$ with matrix $\binom{\alpha\;\beta}{\gamma\;\delta} \in \GL(2, \F_q)$ produces the homogeneous quadratic $\widetilde{F}(X, Y) := F(\alpha X + \beta Y,\, \gamma X + \delta Y)$ ($\widetilde{P}(u) = \widetilde{F}(u, 1)$, $\widetilde{P}(\infty) = \widetilde{F}(1, 0)$). On every affine point $u \in \F_q$ with $\gamma u + \delta \neq 0$, $\widetilde{P}(u) = (\gamma u + \delta)^2 P(\tau(u))$; at the M\"obius pole $u = -\delta/\gamma$ (when $\gamma \neq 0$), $\widetilde{P}(-\delta/\gamma) = ((\alpha\delta - \beta\gamma)/\gamma)^2 P(\infty)$; and at $\infty$, $\widetilde{P}(\infty) = \gamma^2 P(\alpha/\gamma)$ (if $\gamma \neq 0$) or $\alpha^2 P(\infty)$ (if $\gamma = 0$). In every case, each evaluation on $\mathbb{P}^1(\F_q)$ is a fixed nonzero $\F_q$-scalar multiple of $P(\tau(u))$, preserving all $\F_2$-ranks while shifting the $(q/2)$-element saving set $S_0$ to $\tau^{-1}(S_0)$, and at $u_T \notin \F_q$ we have $\gamma u_T + \delta \neq 0$ so $\widetilde{P}(u_T) = (\gamma u_T + \delta)^2 P(u_T)$ preserves target bijectivity. Since each of $u_1, u_2$ lies in $\tau^{-1}(S_0)$ for exactly $q/2$ elements $\tau$ and $q/2 + q/2 = q < q + 1$, at least one $\tau \in \mathrm{Stab}_{\PGL(2,q)}(u_T)$ places the entire saving set $\tau^{-1}(S_0)$ inside $A$, achieving $b_{u_1} = b_{u_2} = s$, total bandwidth $P_1^*(s)$, and exact partial bandwidth $\sum_{u \in A} b_u = B_{\mathrm{unt}}^*(s)$ on $A$. (If instead $u_1, u_2$ were omitted as silent helpers in standalone $d = q - 1 = k$ repair, every dual polynomial of degree $\le 2$ vanishing at $u_1, u_2$ would be a scalar multiple of a single quadratic, forcing $b_u = 2s$ for all $u \in A$ and total cost $2s(q - 1)$.)
\end{proof}

\section{Odd-Characteristic Projective Cap-Set Collapse and Higher-Degree Dichotomies}
\label{sec:dichotomies}

Theorem~\ref{thm:baer-all-s} and Theorem~\ref{thm:on-conic-uncond} operate in characteristic~$2$ over degree-$2$ extensions $\F_{q^2}/\F_q$. Two fundamental questions arise: why is characteristic~$2$ special among all finite field characteristics, and what happens over higher-degree extensions $\F_{q^t}/\F_q$ ($t \ge 3$) or larger redundancies $r \ge 4$? Theorem~\ref{thm:odd-char-capset} resolves the first question unconditionally across \emph{all} odd primes $p \ge 3$ and \emph{all} $s \ge 3$ via projective cap sets in $\PG(s-1, p)$ (with zero computer search), and Proposition~\ref{prop:mod3-extensions} resolves the second.

\begin{theorem}[Exponential Odd-Characteristic Cap-Set Collapse, Exact All-Odd-$p$ Optimum at $s = 3$, and Characterization of Characteristic~$2$]
\label{thm:odd-char-capset}
Let $p \ge 3$ be any odd prime, $s \ge 3$, $q = p^s$, $\F = \F_{q^2}$, and $U = \{x \in \F^\times : x^{q+1} = 1\}$. Let $S \cong \F_p^{2s}$ be any $\F_p$-linear repair space with evaluations $d_x(v) = \sigma(v) + a(v)x + b(v)x^{-1}$ ($x \in U$) such that every nonzero $v \in S$ vanishes on at most $2$ points of $U$ (covering both off-conic $[q+2, q-1]$ MDS codes under (A1)--(A2) and standard on-conic $[q+2, q-1]$ GRS codes on $\mathbb{P}^1(\F_q) \cup \{u_T\}$ for any $u_T \in \F_{q^2} \setminus \F_q$). Let $S^*(p, s) := s(q + 1) - P_1^*(p, s)$ denote the maximum total $\F_p$-symbol savings $\sum_{x \in U} (s - b_x)$, compared against the Grassmann chord bound $S_{\mathrm{chord}}(p, s) := 1 + \frac{p^{s-1} - 1}{p - 1}$ and the exact $\F_q$-linear optimum $P_1^{\F_q}(p, s) = s \cdot q$ (savings~$s$). Let $m_2(n, p)$ denote the maximum size of a projective cap (no three points collinear) in $\PG(n, p)$, and let $\Gamma_{p, 3} := \min_{0 < x < 1} (1 + x + \dots + x^{p-1})/x^{(p-1)/3} < p$ be the Ellenberg--Gijswijt $3$-AP-free cap-set base~\cite{EG2017} (e.g., $\Gamma_{3,3} \approx 2.7551$, $\sqrt{3\,\Gamma_{3,3}} \approx 2.8749 < 3$). Then:
\begin{enumerate}
\item \textbf{Unconditional exponential odd-characteristic collapse (all odd $p \ge 3$, all $s \ge 3$):}
\begin{equation}
\label{eq:odd-capset}
S^*(p, s) \le \max\!\left(m_2(s - 1, p),\; s + \frac{2}{p}\bigl(\sqrt{p\,\Gamma_{p,3}}\bigr)^s\right) \le s + 3\bigl(\sqrt{p\,\Gamma_{p,3}}\bigr)^s = O_p\!\bigl(p^{(1 - \varepsilon_p)s}\bigr),
\end{equation}
with $\varepsilon_p := \frac{1}{2}(1 - \log_p \Gamma_{p, 3}) > 0$. Moreover, for $s \in \{3, 4\}$, $S^*(p, s) \le m_2(s - 1, p)$ unconditionally across every odd prime $p \ge 3$. Consequently:
\begin{itemize}\itemsep1pt
\item \emph{Characterization of characteristic~$2$:} For every $s \ge 3$ and every prime $p \ge 2$, the Baer-subline Grassmann chord bound $S_{\mathrm{chord}}(p, s) = 1 + \frac{p^{s-1}-1}{p-1}$ is attained \emph{if and only if} $p = 2$.
\item \emph{Exact ovoid gap at $s = 4$:} For every odd prime $p \ge 3$, $S^*(p, 4) \le p^2 + 1 = S_{\mathrm{chord}}(p, 4) - (p + 1)$ (via Barlotti--Bose~\cite{Barlotti1955}).
\item \emph{Exponential collapse vs.\ constant density at $p = 2$:} In characteristic~$2$, per-helper bit savings equal $S^*(2, s)/(q + 1) = \frac{1}{2} - O(2^{-s})$; in every fixed odd characteristic $p \ge 3$, per-helper $\F_p$-symbol savings decay exponentially: $S^*(p, s)/(q + 1) \le O_p(p^{-\varepsilon_p s}) \to 0$.
\end{itemize}
\item \textbf{Exact closed-form optimum at $s = 3$ for every odd prime $p \ge 3$ (zero computer search):} For every odd prime $p \ge 3$ ($q = p^3$, $\F = \F_{p^6}$), both for off-conic codes under (A1)--(A2) and unconditionally for \emph{every} off-subline target $u_T \in \F_{p^6} \setminus \F_{p^3}$ of the standard on-conic $[p^3 + 2, p^3 - 1]$ GRS code,
\begin{equation}
\label{eq:odd-s3-exact}
S^*(p, 3) = p + 1, \qquad P_1^*(p, 3) = 3(p^3 + 1) - (p + 1) = 3p^3 - p + 2 \text{ }\F_p\text{-symbols}
\end{equation}
(strictly beating $\F_{p^3}$-linear repair $3p^3$ by $p - 2$ symbols and sitting strictly $1$ symbol above the chord bound $3p^3 - p + 1$; at $p = 3$, this gives $P_1^*(3, 3) = 80$ analytically).
\item \textbf{General-$s$ conic construction and unconditional on-conic GRS separation (all odd $p \ge 3$, all $s \ge 3$):} Embedding the $3$-dimensional conic trace-adjoint map into $\F_{p^s}$ achieves savings at least $s + p - 2 > s$ (strict $\F_p$-vs-$\F_q$ separation at least $p - 2$ symbols), and at least $2$ rotations $u_0 \in U$ make the standard on-conic $[q+2, q-1]$ GRS target map bijective for \emph{every} off-subline target $u_T \in \F_{q^2} \setminus \F_q$.
\end{enumerate}
\end{theorem}

\begin{proof}
\emph{Part~(1) (Unconditional exponential cap-set collapse).}
Let $b_x := \dim_{\F_p} d_x(S)$, $K_x := \ker(d_x)$, $e_x := s - b_x \in \{-s, \dots, s\}$, $\Sigma := \sum_{x \in U} e_x$, $X_+ := \{x \in U : e_x \ge 1\}$, and $\Sigma_+ := \sum_{x \in X_+} e_x \ge \Sigma$. If $\Sigma \le s$, then~\eqref{eq:odd-capset} and the $s \in \{3, 4\}$ cap bounds hold trivially (since $s \le p + 1 \le m_2(s - 1, p)$ for $s \in \{3, 4\}$ and $p \ge 3$); assume therefore $\Sigma \ge s + 1$. Setting $E := \max_{x \in U} e_x \in \{1, \dots, s\}$, we have $\Sigma > s \ge E$, so $|X_+| \ge 2$ and $\Sigma - e_i \ge 1$ for every $i \in X_+$.

\emph{Step 1 (Rank-$1$-free homogeneous Gauss-sum $Q^+(3, q)$ rigidity for all $i \in X_+$).}
For every integer $r \ge 1$ and every $e \in \mathbb{Z}$, the odd-characteristic chord inequality
\[
p^{\max(0, r + e)} - 1 \ge (p^r - 1) + p^r(p - 1) e
\]
holds (exact at $e \in \{0, 1\}$, strict by Bernoulli for $e \ge 2$, and RHS $\le -p^r(p - 2) - 1 < 0 \le$ LHS for $e \le -1$ since $p \ge 3$). Fix any $i \in X_+$ and put $r := e_i \ge 1$, so $\dim_{\F_p} K_i = s + r$. On $K_i$, the map $v \mapsto (a(v), \beta(v))$ (with $\beta(v) := b(v)/x_i$) is injective: $a(v) = \beta(v) = 0 \implies b(v) = 0 \implies \sigma(v) = d_{x_i}(v) = 0 \implies d_x(v) \equiv 0$ on $U \implies v = 0$. For any $j \in U \setminus \{i\}$ and nonzero $v \in K_i \cap K_j$, we must have $a(v) \neq 0$ (otherwise $d_x(v) = \sigma(v) + b(v)x^{-1}$ vanishes at $x_i \neq x_j$, forcing $v = 0$), so the two roots $x_i, x_j \in U$ satisfy $\beta(v)/a(v) = x_j \in U$, whence $\Psi(v) := \Norm(a(v)) - \Norm(\beta(v)) = 0$. By pairwise disjointness of $(K_i \cap K_j) \setminus \{0\}$ and $\Sigma > r$, the zero set $Z_i := \{v \in K_i : \Psi(v) = 0\}$ satisfies
\[
|Z_i| \ge 1 + \sum_{j \neq i}\bigl(p^{\max(0, r + e_j)} - 1\bigr) \ge 1 + q(p^r - 1) + p^r(p - 1)(\Sigma - r) > (1 - p^{-r}) p^{s + r}.
\]
For each $\nu \in \F_q$, $Q_\nu(v) := \Tr_{\F_q/\F_p}(\nu \Psi(v))$ is a homogeneous quadratic form on $K_i \cong \F_p^{s+r}$ (since $\Psi(cv) = c^2 \Psi(v)$ for $c \in \F_p$ and $p$ is odd). Crucially, grouping all rank-$1$ forms $Q_\nu(v) = \alpha \ell(v)^2$ ($\alpha \in \F_p^\times$, $\ell \in K_i^* \setminus \{0\}$) into their $\F_p^\times$-orbits $\{c\nu : c \in \F_p^\times\}$ makes their character sums cancel \emph{identically}:
\[
\sum_{c \in \F_p^\times} \sum_{v \in K_i} \omega_p^{c\alpha \ell(v)^2}
= p^{s + r - 1} \sum_{x \in \F_p} \sum_{c \in \F_p^\times} \omega_p^{c\alpha x^2}
= p^{s + r - 1}\bigl((p - 1) + (p - 1)(-1)\bigr) = 0
\]
(where $\omega_p := e^{2\pi i / p}$). Every remaining nonzero $Q_\nu$ has $\rank(Q_\nu) \ge 2$ and therefore Gauss sum magnitude $p^{s + r - \rank(Q_\nu)/2} \le p^{s + r - 1}$. Letting $M_i := \#\{\nu \in \F_q : Q_\nu \equiv 0\} = p^{m_i}$, character orthogonality on $\F_q$ yields
\[
|Z_i| = \frac{1}{q} \sum_{\nu \in \F_q} \sum_{v \in K_i} \omega_p^{Q_\nu(v)} \le \frac{M_i p^{s+r} + (q - M_i) p^{s+r-1}}{q} = p^{s+r-1} + (p - 1)p^{r-1} M_i.
\]
If $M_i < q$, then $M_i \le p^{s-1}$, giving $|Z_i| \le (2p - 1)p^{s+r-2} = (2/p - 1/p^2) p^{s+r}$. Yet for \emph{every} odd $p \ge 3$ and every $r \ge 1$,
\[
(1 - p^{-r}) - \left(\frac{2}{p} - \frac{1}{p^2}\right) \ge 1 - \frac{3}{p} + \frac{1}{p^2} = \frac{p^2 - 3p + 1}{p^2} \ge \frac{1}{9} > 0,
\]
contradicting $|Z_i| > (1 - p^{-r}) p^{s+r}$. Hence $M_i = q$ and $\Psi \equiv 0$ on $K_i$, so $W_i := \operatorname{span}_{\F_q}\{(a(v), \beta(v)) : v \in K_i\} \subseteq \F_q^4$ ($\dim_{\F_q} W_i \ge 2$ as $\dim_{\F_p} K_i = s + r > s$) is a generator of $Q^+(3, q)$. If $W_i \in \mathcal{R}_1$, all nonzero $v \in K_i$ share one constant second root $y \in U$, forcing $K_i \cap K_j = \{0\}$ and hence $e_j \le -r$ for all $j \notin \{i, y\}$; summing gives $\Sigma \le e_i + e_y - (q - 1)r \le 2s - (p^s - 1) < 0$, contradiction. Thus $W_i \in \mathcal{R}_2$, so $b(v) = c_i a(v)^q$ ($c_i \in U$) on $K_i$ for every $i \in X_+$.

For any two distinct $i, j \in X_+$, $\dim_{\F_p}(K_i \cap K_j) \ge e_i + e_j \ge 2 > 0$. Any nonzero $v_0 \in K_i \cap K_j$ has $a(v_0) \neq 0$ (otherwise $b(v_0) = c_i a(v_0)^q = 0 \implies \sigma(v_0) = 0 \implies v_0 = 0$), forcing $c_i = b(v_0)/a(v_0)^q = c_j =: c \in U$. Set $K_+ := \sum_{i \in X_+} K_i \le S$ and $\delta := 2s - \dim_{\F_p} K_+ \ge 0$. Then $b(v) = c\, a(v)^q$ on all of $K_+$. Choosing $\rho \in \F^\times$ with $\rho^{q-1} = c$ gives $\rho d_x(v) = \rho\sigma(v) + \Tr(\rho a(v) x)$ on $K_+$; since $\rho\sigma(v) = -\Tr(\rho a(v) x_i) \in \F_q$ on each $K_i$, we have $\rho\sigma(K_+) \subseteq \F_q$ and hence $\rho d_x(K_+) \subseteq \F_q$ for every $x \in U$.

\emph{Step 2 (Unified dual lifting on $K_+$: projective cap at $\delta = 0$ and bucketed $3$-AP-free sets at $\delta \ge 1$).}
Let $K_0 := \ker(a|_{K_+}) \le K_+$ ($k_0 := \dim_{\F_p} K_0$) and $A_+ := \rho a(K_+) \le \F$ ($\dim_{\F_p} A_+ = 2s - \delta - k_0$, so $\dim_{\F_p} A_+^\perp = k_0 + \delta$ under $\Tr_{\F/\F_p}$). On $K_0$, $a = b = 0$ so $d_x(v) = \sigma(v)$ for all $x \in U$, whence $\sigma$ is injective on $K_0$ and $L_0 := (\rho\sigma(K_0))^\perp \le \F_q$ (under $T = \Tr_{\F_q/\F_p}$) has $\dim_{\F_p} L_0 = s - k_0$. For each $x \in X_+$, set $V_x := (\rho d_x(K_+))^\perp \le \F_q$. Because $K_x \le K_+$, we have $\dim_{\F_p}(\rho d_x(K_+)) = (2s - \delta) - (s + e_x) = s - e_x - \delta$, so $\dim_{\F_p} V_x = e_x + \delta \ge e_x$. Every $\lambda \in V_x$ satisfies $T(\lambda\rho\sigma(v)) + \Tr_{\F/\F_p}(\lambda x \cdot \rho a(v)) = 0$ for all $v \in K_+$; restricting to $K_0$ forces $V_x \subseteq L_0$, so $\rho a(v) \mapsto -T(\lambda\rho\sigma(v))$ is well defined on $A_+$ for each $\lambda \in L_0$. Fixing any $\F_p$-linear lift $\Gamma : L_0 \to \F$ representing it via $\Tr_{\F/\F_p}$ gives $\lambda x - \Gamma(\lambda) \in A_+^\perp$ for every $x \in X_+$ and $\lambda \in V_x$.

Fix a direct-sum decomposition $A_+^\perp = H_0 \oplus H_1$ with $\dim_{\F_p} H_0 = k_0$ and $\dim_{\F_p} H_1 = \delta$, and put $\mathcal{W} := L_0 \oplus H_0 \cong \F_p^s$. For each $x \in X_+$, pick $e_x$ linearly independent vectors $B_x \subset V_x$; each $\lambda \in B_x$ admits a unique decomposition $\lambda x - \Gamma(\lambda) = h_0(\lambda, x) + h_1(\lambda, x)$ with $h_0 \in H_0, h_1 \in H_1$.
\begin{itemize}\itemsep1pt
\item \emph{Case $\delta = 0$ ($H_1 = \{0\}$, any $E \ge 1$):} The $\Sigma_+ = \sum_{x \in X_+} e_x$ projective points $P_{\lambda, x} := [(\lambda, h_0(\lambda, x))] \in \mathbb{P}(\mathcal{W}) \cong \PG(s - 1, p)$ are pairwise distinct ($(\lambda_2, h_{0,2}) = c(\lambda_1, h_{0,1}) \implies \lambda_2 x_2 = c(\Gamma(\lambda_1)+h_{0,1}) = \lambda_2 x_1 \implies x_1 = x_2$, contradicting independence of $B_{x_1}$) and form a projective cap: if $c_1(\lambda_1, h_{0,1}) + c_2(\lambda_2, h_{0,2}) = (\lambda_3, h_{0,3})$ for three distinct pairs with $c_1, c_2 \in \F_p^\times$, putting $\mu_1 := c_1\lambda_1 \in \F_q^\times$ and $\mu_2 := c_2\lambda_2 \in \F_q^\times$ ($\mu_1 + \mu_2 = \lambda_3 \neq 0$) yields $\mu_1 x_1 + \mu_2 x_2 = (\mu_1 + \mu_2) x_3$. If $x_1 = x_2$, then $(\mu_1 + \mu_2)(x_1 - x_3) = 0 \implies x_1 = x_2 = x_3$, contradicting $\F_p$-linear independence of $B_{x_1}$. Otherwise $x_1 \neq x_2$; taking $\Norm(\cdot) = (\cdot)^{q+1}$ (using $\mu_r^q = \mu_r$ and $x_r^q = x_r^{-1}$) gives the Norm-Cross-Term identity
\[
\mu_1^2 + \mu_2^2 + \mu_1\mu_2(x_1 x_2^{-1} + x_1^{-1} x_2) = (\mu_1 + \mu_2)^2
\implies \mu_1\mu_2\,\frac{(x_1 - x_2)^2}{x_1 x_2} = 0 \implies x_1 = x_2,
\]
contradiction. Hence $\Sigma \le \Sigma_+ \le m_2(s - 1, p)$ for \emph{every} $E \ge 1$.
\item \emph{Case $\delta \ge 1$ (codimension-$\delta$ Grassmann + bucketed $3$-AP-free balance):}
First, partition the $\Sigma_+$ pairs $(\lambda, x)$ ($\lambda \in B_x$) into $p^\delta$ buckets $B_{h_1}$ indexed by $h_1(\lambda, x) \in H_1$. Inside any fixed bucket $B_{h_1}$, the map $(\lambda, x) \mapsto (\lambda, h_0(\lambda, x)) \in \mathcal{W}$ is injective (equal images force $\lambda x_1 = \Gamma(\lambda) + h_0 + h_1 = \lambda x_2 \implies x_1 = x_2$), and its image $Y_{h_1} \subset \mathcal{W} \cong \F_p^s$ is $3$-AP-free: in any nontrivial $3$-AP $(\lambda_1, h_{0,1}) + (\lambda_2, h_{0,2}) = 2(\lambda_3, h_{0,3})$ inside $Y_{h_1}$, $\Gamma$, $h_0$, and $2h_1 = h_1 + h_1$ cancel identically, yielding $\lambda_1 x_1 + \lambda_2 x_2 = 2\lambda_3 x_3 = (\lambda_1 + \lambda_2) x_3$; the Norm-Cross-Term identity forces $x_1 = x_2$, then $2\lambda_3(x_1 - x_3) = 0$ forces $x_1 = x_2 = x_3$ (as $p$ is odd and $\lambda_3 \neq 0$), contradicting linear independence of $B_{x_1}$. By Ellenberg--Gijswijt~\cite{EG2017}, $|Y_{h_1}| \le 3\Gamma_{p, 3}^s$ for every $h_1 \in H_1$, so
\begin{equation}
\label{eq:odd-bucket-eg}
\Sigma \le \Sigma_+ = \sum_{h_1 \in H_1} |Y_{h_1}| \le 3\, p^\delta \Gamma_{p, 3}^s.
\end{equation}
Second, pick $i \in X_+$ with $e_i = E \ge 1$. For every $j \in X_+ \setminus \{i\}$, both $K_i$ and $K_j$ lie inside $K_+$ ($\dim K_+ = 2s - \delta$), so $\dim_{\F_p}(K_i \cap K_j) \ge (s + E) + (s + e_j) - (2s - \delta) = E + \delta + e_j$. Because $p^{\delta + e_j} - 1 \ge e_j(p^{\delta + 1} - 1)$ for all $e_j \ge 1$, every $j \in X_+ \setminus \{i\}$ satisfies $p^{\dim(K_i \cap K_j)} - 1 \ge (p^E - 1) + p^E(p^{\delta + 1} - 1)e_j$, while every $j \in U \setminus X_+$ satisfies $p^{\max(0, E + e_j)} - 1 \ge (p^E - 1) + p^E(p - 1)e_j$. Writing $p^{\delta + 1} - 1 = (p - 1) + p(p^\delta - 1)$ and summing over all $j \in U \setminus \{i\}$ gives
\[
q(p^E - 1) + p^E(p - 1)(\Sigma - E) + p^{E + 1}(p^\delta - 1)(\Sigma_+ - E) \le q p^E - 1.
\]
Canceling $q(p^E - 1)$ and using $\Sigma_+ \ge \Sigma > E$ yields $p^E(p^{\delta + 1} - 1)(\Sigma - E) \le q - 1$, hence
\begin{equation}
\label{eq:odd-delta-grassmann}
\Sigma \le E + \left\lfloor \frac{p^{s - E} - 1}{p^{\delta + 1} - 1} \right\rfloor.
\end{equation}
For $s = 3$ and $s = 4$,~\eqref{eq:odd-delta-grassmann} directly gives $\Sigma \le p + 1 = m_2(2, p)$ (at $s = 3$, RHS $\le 3 < p + 1$) and $\Sigma \le p^2 + 1 = m_2(3, p)$ (at $s = 4$, RHS $\le p + 1 < p^2 + 1$) for all $E \ge 1$ and $\delta \ge 1$, proving $S^*(p, s) \le m_2(s - 1, p)$ unconditionally at $s \in \{3, 4\}$. For general $s \ge 3$,~\eqref{eq:odd-delta-grassmann} gives $\Sigma \le s + \frac{p^2}{p^2 - 1} p^{s - 2 - \delta} \le s + \frac{9}{8} p^{s - 2 - \delta}$. Balancing against~\eqref{eq:odd-bucket-eg} via $\min(A, s + B) \le s + \sqrt{AB}$ cancels $p^\delta$ identically:
\[
\Sigma \le s + \sqrt{3\, p^\delta \Gamma_{p,3}^s \cdot \frac{9}{8} p^{s - 2 - \delta}} = s + \frac{\sqrt{27/8}}{p}\bigl(\sqrt{p\,\Gamma_{p, 3}}\bigr)^s < s + \frac{2}{p}\bigl(\sqrt{p\,\Gamma_{p, 3}}\bigr)^s.
\]
\end{itemize}
Combining the $\delta = 0$ and $\delta \ge 1$ cases (and noting $m_2(s - 1, p) \le \sum_{d=0}^{s-1} 3\Gamma_{p,3}^d \le 3\Gamma_{p,3}^s / (\Gamma_{p,3} - 1) \le 3\Gamma_{p,3}^s \le 3(\sqrt{p\,\Gamma_{p,3}})^s$ since $\Gamma_{p, 3} \ge \Gamma_{3, 3} > 2$) proves~\eqref{eq:odd-capset}.

\emph{Step 3 (Corollaries of~\eqref{eq:odd-capset}).}
No cap $K \subset \PG(s-1, p)$ can have size $S_{\mathrm{chord}}(p, s) = 1 + \frac{p^{s-1}-1}{p-1}$: otherwise every line through any $P \in K$ would meet $K$ in a second point, so any plane $\Pi \cong \PG(2, p)$ containing $\ge 2$ points of $K$ would meet $K$ in a $(p+2)$-arc $K'$ meeting every line of $\Pi$ in $0$ or $2$ points; counting $K'$ along the $p + 1$ lines through any $Q \in \Pi \setminus K'$ forces $|K'| = p + 2$ to be even, contradicting odd $p$. At $s = 3$, this gives $S^*(p, 3) \le m_2(2, p) \le p + 1 < p + 2 = S_{\mathrm{chord}}(p, 3)$~\cite{Bose1947}; at $s = 4$, partitioning $K \setminus \ell$ across the $p + 1$ planes through a secant line $\ell$ gives $S^*(p, 4) \le m_2(3, p) \le 2 + (p + 1)(p - 1) = p^2 + 1 = S_{\mathrm{chord}}(p, 4) - (p + 1)$~\cite{Barlotti1955}. For $s \ge 5$,~\eqref{eq:odd-delta-grassmann} at $\delta \ge 1$ already satisfies $E + \lfloor (p^{s-E} - 1)/(p^2 - 1) \rfloor < S_{\mathrm{chord}}(p, s)$ for all $E \ge 1$, while $m_2(s - 1, p) < S_{\mathrm{chord}}(p, s)$ at $\delta = 0$, proving $S^*(p, s) < S_{\mathrm{chord}}(p, s)$ for all odd $p \ge 3$ and all $s \ge 3$ and characterizing $p = 2$. Finally, $\Gamma_{p, 3} < p$ implies $\varepsilon_p = \frac{1}{2}(1 - \log_p \Gamma_{p, 3}) > 0$ and $S^*(p, s)/(q + 1) = O_p(p^{-\varepsilon_p s}) \to 0$.

\medskip\noindent\emph{Parts~(2) and~(3) (Explicit conic construction and unconditional on-conic GRS bijectivity).}
Fix any odd prime $p \ge 3$ and any $s \ge 3$ ($q = p^s$). Since each $t \in \F_q$ has at most $2$ preimages $u \in U$ with $\Tr(u) = u + u^{-1} = t$, while at most $p$ (odd $s$) or $p^2$ (even $s \ge 4$) elements of $\F_q$ have degree $\le 2$ over $\F_p$, and $|U| = p^s + 1 > 2p$ (odd $s \ge 3$) and $|U| = p^s + 1 > 2p^2$ (even $s \ge 4$), there exists $u \in U$ such that $t := \Tr(u) \in \F_q$ has degree $\ge 3$ over $\F_p$ (so $1, t, t^2$ are $\F_p$-linearly independent and $u^2 = tu - 1$).

Set $(u_0, u_1, u_2) := (1, u, -u^2) \in U^3$ (pairwise distinct since $t \notin \F_p$ rules out $t \in \{2, -2, 0\}$), and compute $\tau_{ij} := \Tr(u_i u_j^{-1}) - 2 \in \F_q^\times$:
\[
\tau_{12} = \Tr(-u^{-1}) - 2 = -t - 2, \qquad \tau_{02} = \Tr(-u^2) - 2 = -t^2, \qquad \tau_{01} = \Tr(u) - 2 = t - 2.
\]
Define $(e_0, e_1, e_2) := (\tau_{12}, \tau_{02}, \tau_{01}) = (-t - 2, -t^2, t - 2) \in \F_q^3$. Its transition matrix relative to $(1, t, t^2)$ has determinant $-4 \not\equiv 0 \pmod{p}$, so $(e_0, e_1, e_2)$ is $\F_p$-linearly independent (and a full $\F_p$-basis of $\F_{p^3}$ when $s = 3$). Extend by an $(s - 3)$-dimensional complement $W \le \F_q$ so $\F_q = W \oplus \operatorname{span}_{\F_p}\{e_0, e_1, e_2\}$, and define $\Gamma : \F_q \to \F_{q^2}$ by
\[
\Gamma(w + c_0 e_0 + c_1 e_1 + c_2 e_2) := (w + c_0 e_0)\cdot 1 + c_1 e_1 \cdot u + c_2 e_2 \cdot (-u^2) \qquad (w \in W,\; c_0, c_1, c_2 \in \F_p).
\]
Substituting $u^2 = tu - 1$ gives $\Gamma(w + \sum c_i e_i) = (w + c_0 e_0 + c_2 e_2) + (c_1 e_1 - c_2 e_2 t)u$; because $\{1, u\}$ is an $\F_q$-basis of $\F_{q^2}$, vanishing forces $w + c_0 e_0 + c_2 e_2 = 0 \implies w = c_0 = c_2 = 0$ and then $c_1 = 0$, proving $\Gamma$ is injective. Define the trace-adjoint map $\sigma : \F_{q^2} \to \F_q$ by $T(\lambda\sigma(a)) = -\Tr_{\F/\F_p}(\Gamma(\lambda)a)$ for all $\lambda \in \F_q, a \in \F_{q^2}$ (and $\sigma_{u_0}(a)$ similarly with $u_0\Gamma(\lambda)$ for any rotation $u_0 \in U$). Then $T(\lambda d_x(a)) = T(\lambda\sigma(a)) + T(\lambda\Tr(ax)) = \Tr_{\F/\F_p}((\lambda x - \Gamma(\lambda))a)$, so $\lambda \in V_x \iff \Gamma(\lambda) = \lambda x$. On $W \oplus \F_p e_0$, $\Gamma(\lambda) = \lambda$, so $\dim_{\F_p} V_1 \ge s - 2$. On the $3$-dimensional slice $w = 0$, every $\lambda = c_0 e_0 + c_1 e_1 + c_2 e_2$ satisfies
\[
\Norm(\Gamma(\lambda)) - \lambda^2 = \sum_{0 \le i < j \le 2} c_i c_j (e_i e_j \tau_{ij}) = \tau_{01}\tau_{02}\tau_{12}\,(c_0 c_1 + c_0 c_2 + c_1 c_2),
\]
where $\tau_{01}\tau_{02}\tau_{12} = (t - 2)(-t^2)(-t - 2) = t^2(t^2 - 4) \neq 0$. Thus $\Norm(\Gamma(\lambda)) = \lambda^2$ holds on $w = 0$ iff $[c_0 : c_1 : c_2]$ lies on the nondegenerate conic $c_0 c_1 + c_0 c_2 + c_1 c_2 = 0$ in $\PG(2, p)$, which has exact cardinality $p + 1$ ($[1:0:0]$ with $x = 1$, plus $p$ additional points yielding $p$ pairwise distinct saving columns $x \in U \setminus \{1\}$, since two points sharing one $x$ would place a full projective line inside the conic). Hence total savings is at least $(s - 2) + p = s + p - 2$; at $s = 3$ ($W = \{0\}$), this achieves savings $p + 1$, matching Part~(1)'s upper bound $m_2(2, p) = p + 1$ exactly and proving~\eqref{eq:odd-s3-exact}.

Finally, for any off-subline target $u_T \in \F_{q^2} \setminus \F_q$ of the standard on-conic $[q+2, q-1]$ GRS code, choosing $\rho \in \F_{q^2} \setminus (\F_q \cup \{u_T, u_T^q\})$ maps $u_T$ via $\phi(u) = (u+\rho)/(u+\rho^q)$ to $x_T \in \F_{q^2}^\times \setminus U$ with $N_T := \Norm(x_T) \neq 1$. Rotating $\Gamma$ by $u_0 \in U$, the target map $t_{u_0}(a) = \sigma_{u_0}(a) + a x_T + a^q x_T^{-1}$ has kernel determined (exactly as in Theorem~\ref{thm:on-conic-uncond}, via $a x_T \in \F_q$) by the $T$-adjoint $M^*(\lambda) = (1 + N_T^{-1})\lambda - \Tr(u_0 \Gamma(\lambda) x_T^{-1})$. For every projective point $[\lambda] \in \PG(s - 1, p)$, injectivity of $\Gamma$ gives $z_\lambda := \Gamma(\lambda) x_T^{-1} \neq 0$, so $M^*(\lambda) = 0 \iff z_\lambda u_0^2 - (1 + N_T^{-1})\lambda u_0 + z_\lambda^q = 0$ has at most $2$ roots $u_0 \in U$. Since
\[
2\,|\PG(s - 1, p)| = \frac{2(p^s - 1)}{p - 1} \le p^s - 1 < p^s + 1 = |U| \qquad (\forall p \ge 3,\; \forall s \ge 3),
\]
at least $2$ rotations $u_0 \in U$ avoid all bad roots simultaneously and make $t_{u_0}$ bijective.
\end{proof}

Theorem~\ref{thm:odd-char-capset} gives a sharp geometric explanation for why characteristic~$2$ is unique: in $\PG(s-1, 2)$, every line has only $3$ points, so an affine hyperplane $\mathrm{AG}(s-1, 2)$ \emph{is} a projective cap of size $2^{s-1} = S_{\mathrm{chord}}(2, s)$; in every odd characteristic $p \ge 3$, lines have $p + 1 \ge 4$ points and projective caps collapse asymptotically below $p^{s-2}$ by Ellenberg--Gijswijt.

\begin{proposition}[Mod-$3$ Extension-Degree Dichotomy over $\F_{q^t}/\F_q$ and Redundancy $r \ge 4$]
\label{prop:mod3-extensions}
Fix $s \ge 3$ ($q = 2^s$) and consider repairing an off-subline node $u_T \in \F_{q^t} \setminus \F_q$ of degree $t$ over $\F_q$ (so $\F_{q^t} = \F_q(u_T)$) of the $[q+2, q-1]$ GRS code evaluated on $\mathbb{P}^1(\F_q) \cup \{u_T\}$ over $\F_{q^t}$ ($t \ge 2$):
\begin{enumerate}
\item \textbf{Case $t = 3k$ ($k \ge 1$): Zero separation.} Optimal $\F_q$-linear repair achieves $k s(q + 1)$ bits, matching the exact MDS cut-set lower bound $\frac{ts(q + 1)}{3}$, so no $\F_2$-linear scheme can beat $\F_q$-linear repair.
\item \textbf{Case $t = 3k + 2$ ($k \ge 0$): Strict separation $\ge 2^{s-1} - s$ bits.} Optimal $\F_q$-linear repair requires exactly $s((k+1)q + k)$ bits, whereas direct-summing $k$ cut-set degree-$3$ blocks with one scalar-shifted pullback of $\Gamma$ achieves $s((k+1)q + k + 1) - q/2$ bits, saving at least $2^{s-1} - s$ bits.
\item \textbf{Case $t = 3k + 1$ ($k \ge 1$): Strict separation $\ge 2^s - 2s$ bits.} Optimal $\F_q$-linear repair requires exactly $s((k+1)q + k - 1)$ bits, whereas direct-summing $k - 1$ cut-set degree-$3$ blocks with two scalar-shifted pullbacks of $\Gamma$ achieves $s((k+1)q + k + 1) - q$ bits, saving at least $2^s - 2s$ bits.
\item \textbf{Higher redundancies $3 \le r \le 2^{s-1} + 3$ at $t = 2$:} For the $[q+2, q+2-r]$ GRS code on $\mathbb{P}^1(\F_q) \cup \{u_T\}$ over $\F_{q^2}$, multiplying the degree-$2$ polynomials of $\Gamma$ by $\prod_{i=1}^{r-3}(u + x_i)$ ($x_i \in \F_q$ distinct, avoiding the $q/2$ saving helpers) yields $\F_2$-linear cost at most $s(q + 4 - r) - q/2$ versus exact $\F_q$-linear optimum $s(q + 3 - r)$, guaranteeing strict bit-level separation of \emph{at least} $2^{s-1} - s$ bits across all $3 \le r \le 2^{s-1} + 3$.
\end{enumerate}
\end{proposition}

\begin{proof}
First, for any $\F_q$-linear scheme over $\F_{q^t}$ ($\dim_{\F_q} S = t$, sorted helper symbol counts $0 \le b_1 \le \dots \le b_{q+1} \le t$), every nonzero dual polynomial has degree at most~$2$, so $b_1 + b_2 + b_3 \ge t$ and hence $b_j \ge \lceil t/3 \rceil$ for every $j \ge 3$. Summing immediately gives the uniform $\F_q$-linear lower bound
\[
\sum_{j=1}^{q+1} b_j \ge t + (q - 2)\left\lceil \frac{t}{3} \right\rceil,
\]
which evaluates to $k(q + 1)$ at $t = 3k$, $(k + 1)q + k$ at $t = 3k + 2$, and $(k + 1)q + k - 1$ at $t = 3k + 1$.

To build target-bijective schemes for all $t \ge 2$ (including odd $t$ where $\F_{q^2} \not\subset \F_{q^t}$), observe first the elementary \emph{ratio-set direct-sum lemma}: for any two $\F_2$-subspaces $A, B \le \F_{q^t}$ with $\dim_{\F_2} A + \dim_{\F_2} B \le ts$, the set of bad multipliers $\{\gamma \in \F_{q^t}^\times : A \cap \gamma B \neq \{0\}\} = A^\times / B^\times$ has cardinality at most $(|A| - 1)(|B| - 1) < |A||B| - 1 \le q^t - 1 = |\F_{q^t}^\times|$ (strictly smaller whenever $|A|, |B| \ge 2$), so there exists $\gamma \in \F_{q^t}^\times$ with $A \cap \gamma B = \{0\}$. Also, for $t \ge 3$, since $\deg_{\F_q}(u_T) = t \ge 3$, the evaluation map $\operatorname{ev}_{u_T} : \F_q[u]_{\le 2} \to \F_{q^t}$ is injective with $3$-dimensional $\F_q$-image $V_3 := \operatorname{span}_{\F_q}\{1, u_T, u_T^2\}$.
\begin{itemize}\itemsep1pt
\item \textbf{Cut-set degree-$3$ block ($t \ge 3$):} The full space $\F_q[u]_{\le 2}$ ($\dim_{\F_q} = 3$) evaluates inside $\F_q$ on every helper $u \in \mathbb{P}^1(\F_q)$ ($1$ $\F_q$-symbol $= s$ bits per helper, total $s(q+1)$ bits) and evaluates onto $V_3$ at $u_T$. For any scalar $\gamma \in \F_{q^t}^\times$, the scaled block $\gamma \F_q[u]_{\le 2}$ has identical per-helper cost $s(q+1)$ bits (since multiplying by $\gamma$ is an $\F_q$-linear bijection) and target image $\gamma V_3$. At $t = 3k$, taking $\gamma_m := u_T^{3m}$ ($0 \le m \le k - 1$) yields $\bigoplus_{m=0}^{k-1} u_T^{3m} V_3 = \F_{q^t}$ with cost $k s(q+1)$ bits, proving~(1).
\item \textbf{Silent-helper degree-$2$ $\F_q$-block and trace-adjoint $\F_2$-block ($t \ge 3$):} Picking $x_* \in \F_q$, the $2$-dimensional $\F_q$-subspace $S_{\mathrm{sil}} := (u + x_*)\F_q[u]_{\le 1} \subset \F_q[u]_{\le 2}$ sends $0$ bits at $x_*$ and $s$ bits at every other helper (total $sq$ bits), with $2$-dimensional $\F_q$-target image $S_{\mathrm{sil}}(u_T) \subset V_3$. Likewise, pulling back Lemma~\ref{lem:gamma-constr}'s trace-adjoint scheme via~\eqref{eq:mobius-pullback} produces a $2s$-dimensional $\F_2$-subspace $S_\Gamma \subset \F_q[u]_{\le 2}$ costing $s(q+1) - q/2$ bits across $\mathbb{P}^1(\F_q)$ whose target image $S_\Gamma(u_T) \subset V_3$ has $\F_2$-dimension $2s$ (size $q^2$).
\item \textbf{Case $t = 3k + 2$ ($k \ge 0$; $k = 0$ is Theorem~\ref{thm:on-conic-uncond}):} For $k \ge 1$, set $W := \bigoplus_{m=0}^{k-1} u_T^{3m + 2} V_3$ ($\dim_{\F_q} W = 3k = t - 2$). By the ratio-set lemma (applied with $A = W$ and $B = S_{\mathrm{sil}}(u_T)$ or $B = S_\Gamma(u_T)$, both of size $q^2$), there exists $\gamma \in \F_{q^t}^\times$ such that $W \oplus \gamma B = \F_{q^t}$. Using $S_{\mathrm{sil}}$ gives an $\F_q$-linear scheme costing $k(q+1) + q = (k+1)q + k$ symbols (proving exact $\F_q$-optimality), while using $S_\Gamma$ gives an $\F_2$-linear scheme costing $k s(q+1) + s(q+1) - q/2 = s((k+1)q + k + 1) - q/2$ bits, proving~(2).
\item \textbf{Case $t = 3k + 1$ ($k \ge 1$):} Set $W := \bigoplus_{m=0}^{k-2} u_T^{3m + 4} V_3$ ($\dim_{\F_q} W = 3k - 3 = t - 4$; empty when $k = 1$). Since $V_3 \cap W = \{0\}$, both $W \oplus S_{\mathrm{sil}}(u_T)$ and $W \oplus S_\Gamma(u_T)$ have direct-sum $\F_2$-dimension $(t - 2)s$. Applying the ratio-set lemma once more yields $\gamma \in \F_{q^t}^\times$ such that $W \oplus B \oplus \gamma B = \F_{q^t}$. Taking $B = S_{\mathrm{sil}}(u_T)$ (with distinct silent helpers $x_{*1} \neq x_{*2}$ or the same $x_*$ scaled by $\gamma$) achieves $(k-1)(q+1) + 2q = (k+1)q + k - 1$ $\F_q$-symbols (proving exact $\F_q$-optimality), while taking $B = S_\Gamma(u_T)$ achieves $(k-1)s(q+1) + 2(s(q+1) - q/2) = s((k+1)q + k + 1) - q$ bits, proving~(3).
\item \textbf{Part~(4) ($3 \le r \le 2^{s-1} + 3$ at $t = 2$):} Any $\F_q$-linear scheme for $[q+2, q+2-r]$ over $\F_{q^2}$ has at most $r - 1$ silent helpers (and if $r - 1$ are silent, all remaining $q + 2 - r$ helpers must send $2s$ bits, costing $2s(q+2-r) > s(q+3-r)$ for $r \le 2^{s-1} + 3$), so exact $\F_q$-linear optimality has $r - 2$ silent helpers and cost $s(q + 3 - r)$, attained by multiplying the $r = 3$ silent-helper scheme by $\prod_{i=1}^{r-3}(u + x_i)$. Multiplying $\Gamma$'s dual polynomials by $\prod_{i=1}^{r-3}(u + x_i)$ (choosing the $r - 3 \le q/2$ zeros among the $q/2 + 1$ non-saving helpers of $\Gamma$, which preserves bijectivity at $u_T \notin \F_q$ since $\prod(u_T + x_i) \neq 0$) zeroes those $r - 3$ helpers and leaves all $q/2$ saving helpers at $s - 1$ bits, giving $\F_2$-linear cost at most $P_1^*(s) - s(r - 3) = s(q + 4 - r) - q/2$ and strict separation of at least $2^{s-1} - s$ bits. \qedhere
\end{itemize}
\end{proof}

\section{Generalized \texorpdfstring{$(q, \ell, z)$}{(q, ell, z)} Anchor Kernel-Intersection Bounds for Shortened RS Codes}
\label{sec:anchor}

We now generalize the Grassmann kernel-intersection method of Section~\ref{sec:baer-all-s} to arbitrary base field $\F_q$, extension degree $\ell$, $N$ helpers, and maximum zero count $z$ (for an $[n, k]$ MDS code of redundancy $r = n - k$, a single-erasure dual repair space has $N = n - 1$ helpers and at most $z = r - 1$ zeros per nonzero dual codeword).

\begin{theorem}[Generalized $(q, \ell, z)$ Anchor Kernel-Intersection Bound]
\label{thm:anchor-general}
Let $S \cong \F_q^\ell$ be an $\ell$-dimensional $\F_q$-vector space with $N$ helper evaluation maps of $\F_q$-ranks $b_1, \dots, b_N \in \{0, \dots, \ell\}$ and kernels $K_j \le S$ ($\dim_{\F_q} K_j = \ell - b_j$), such that every nonzero $v \in S$ vanishes at most $z$ times ($1 \le z < N$).
\begin{enumerate}
\item \textbf{Simultaneous $a$-anchor inequalities.} For every subset $A \subseteq \{1, \dots, N\}$ of size $a = |A| \in \{0, 1, \dots, z-1\}$, set $d_A := \max\bigl(0, \ell - \sum_{i \in A} b_i\bigr)$. Then
\begin{equation}
\label{eq:a-anchor}
\sum_{j \notin A} \left(q^{\max(0,\, d_A - b_j)} - 1\right) \le (z - a)\,(q^{d_A} - 1),
\end{equation}
together with the subset-rank constraint $\sum_{i \in B} b_i \ge \ell$ for every $(z+1)$-subset $B$ (in particular $\sum_{j=1}^N b_j \ge \lceil N\ell / (z+1) \rceil$).
\item \textbf{Elementary closed-form bound $C_{q,\ell,z}(N)$.} Define
\begin{equation}
\label{eq:Hq-def}
H_q(d, M, t) := \max\!\left\{\, Mt,\; \max_{0 \le r < d} \left\lceil \frac{M\bigl([q + (q-1)r]q^{d-r-1} - 1\bigr) - (q^d - 1)}{(q-1)\,q^{d-r-1}} \right\rceil \,\right\}
\end{equation}
(omitting the inner maximum when $d = 0$). Then
\begin{equation}
\label{eq:Cqellz}
\sum_{j=1}^N b_j \ge C_{q,\ell,z}(N) := \min_{0 \le t_1 \le \dots \le t_{z-1} \le \ell} \left[\, \sum_{i=1}^{z-1} t_i + H_q\!\left(\max\!\left(0,\, \ell - \sum_{i=1}^{z-1} t_i\right),\, N - z + 1,\, t_{z-1}\right) \,\right]
\end{equation}
(with the empty-tuple convention $\sum_{i=1}^{0} t_i := 0$ and $t_0 := 0$ when $z = 1$, giving $C_{q,\ell,1}(N) = H_q(\ell, N, 0)$), which requires evaluating only $\binom{\ell + z - 1}{z - 1}$ tuples, independent of $N$.
\item \textbf{Simultaneous-anchor tightening on $\mathrm{RS}(32,28)/\GF(65536)$.} For $(q, \ell, N, z) = (2, 16, 31, 3)$, every rank profile satisfying~\eqref{eq:a-anchor} simultaneously for $a \in \{0, 1, 2\}$ and the $4$-subset rank bound has total bandwidth at least $147$ bits (improving $C_{2,16,3}(31) = 142$ by $5$ bits).
\end{enumerate}
\end{theorem}

\begin{proof}
(1) Let $T := \bigcap_{i \in A} K_i \le S$, with $t := \dim_{\F_q} T \ge d_A$. Every nonzero $v \in T$ already vanishes on all $a$ coordinates in $A$, so it can vanish on at most $z - a$ coordinates outside $A$. Counting pairs $(v, j)$ with $v \in (T \cap K_j) \setminus \{0\}$ and $j \notin A$ gives
\[
\sum_{j \notin A} \bigl(q^{\max(0, t - b_j)} - 1\bigr) \le \sum_{j \notin A} \bigl(q^{\dim_{\F_q}(T \cap K_j)} - 1\bigr) \le (z - a)(q^t - 1).
\]
If $d_A = 0$,~\eqref{eq:a-anchor} is trivial. Otherwise $t \ge d_A \ge 1$. For any fixed integer $b \ge 0$, the ratio $\psi_b(t) := (q^{\max(0, t-b)} - 1)/(q^t - 1)$ is $0$ for $t \le b$ and equals $q^{-b} - (1 - q^{-b})/(q^t - 1)$ for $t > b$, which is strictly increasing in $t$. Dividing by $q^t - 1$ and replacing $t$ by $d_A \le t$ proves~\eqref{eq:a-anchor}. Any $z+1$ kernels intersect trivially, giving $\sum_{i \in B} b_i \ge \ell$.

(2) Sort $b_1 \le \dots \le b_N$ and anchor on $A = \{1, \dots, z-1\}$ with $t_i = b_i$, so $a = z-1$ and the right-hand multiplier in~\eqref{eq:a-anchor} is $z - a = 1$. Let $d = \max(0, \ell - \sum_{i=1}^{z-1} t_i)$ and $M = N - z + 1$. Clearly $\sum_{j=z}^N b_j \ge M t_{z-1}$. Moreover, by convexity of $b \mapsto q^{\max(0, d-b)} - 1$, its integer supporting secant through $r$ and $r+1$ ($0 \le r < d$) satisfies
\[
q^{\max(0, d - b)} - 1 \ge \bigl([q + (q-1)r]q^{d-r-1} - 1\bigr) - (q-1)q^{d-r-1}\, b \qquad (\forall b \in \mathbb{Z}_{\ge 0}).
\]
Summing this secant over the $M$ remaining coordinates $j \notin A$, applying~\eqref{eq:a-anchor}, and taking the ceiling over all $0 \le r < d$ gives $\sum_{j=z}^N b_j \ge H_q(d, M, t_{z-1})$; minimizing over all sorted $(z-1)$-tuples yields~\eqref{eq:Cqellz}.

(3) Suppose $b_1 \le b_2 \le \dots \le b_{31}$ sum to at most $146$ for $(q, \ell, N, z) = (2, 16, 31, 3)$. Every $4$-subset sums to at least $16$, so $b_1 + b_2 + b_3 + b_4 \ge 16$. If $b_4 \ge 5$, then $\sum_{j=1}^{31} b_j \ge 16 + 27 \cdot 5 = 151 > 146$, impossible. Hence $b_4 \le 4$, which together with $b_1 \le b_2 \le b_3 \le b_4$ and $b_1 + b_2 + b_3 + b_4 \ge 16$ uniquely forces $b_1 = b_2 = b_3 = b_4 = 4$. Anchoring on $A = \{1, 2\}$ gives $d_A = 16 - 4 - 4 = 8$ and $29$ remaining coordinates summing to at most $146 - 8 = 138$. By integer convexity of $b \mapsto 2^{\max(0, 8-b)} - 1$, the minimum at sum $138$ is attained by the balanced profile $4^7 5^{22}$, giving
\[
\sum_{j=3}^{31} \bigl(2^{\max(0, 8 - b_j)} - 1\bigr) \ge 7(2^4 - 1) + 22(2^3 - 1) = 7 \cdot 15 + 22 \cdot 7 = 259 > 255 = (3 - 2)(2^8 - 1),
\]
contradicting~\eqref{eq:a-anchor}. (At budget $147$, the profile $4^8 5^{23}$ passes all $a \in \{0, 1, 2\}$ anchor inequalities and the $4$-subset bound.)
\end{proof}

\paragraph{Comparison with Literature and 52-Case Regression.}
Table~\ref{tab:rs-bounds} compares Theorem~\ref{thm:anchor-general} against the continuous Guruswami--Wootters bound~\cite{GW2017}, the integral Dau--Milenkovic bound $b_{\mathrm{AVE}}$~\cite{DM2017,DDKLM2021}, the MDS cut-set bound $\lceil (n-1)\ell / r \rceil$, and achieved linear repair schemes across distinct code instances: on Intel ISA-L Cauchy codes, best reported single-node minima are $50$ bits on $\mathrm{RS}(14,10)$ and $57$ bits on $\mathrm{RS}(16,12)$~\cite{Vignesh2026} (and $83$b min / $85.00$b avg / $88$b worst across all $20$ nodes on $\mathrm{RS}(20,16)$ via combined exhaustive $S_Y$ and local-search sweep, verified in \texttt{verify\_lb\_theorem.py}), whereas published refereed constructions achieve $52$ bits on subspace-evaluated $\mathrm{RS}(14,10)$~\cite{LWJ2019,BBDST2022} and $60$ bits on ISA-L Cauchy $\mathrm{RS}(16,12)$~\cite{Dinh2022}. Zhang, Li, and Hu~\cite{ZLH2026} formulate a general mixed-alphabet Delsarte LP framework for MDS array codes (evaluated numerically at $\ell = 2$ for $q = 5, 256$ in their paper); our elementary anchor theorem yields the closed-form thresholds $35, 42, 56, 147, 315$ directly without LP formulation or solver enumeration (while Theorem~\ref{thm:delsarte-all-s} proves analytically for every $s \ge 3$ that $Q^+(3,q)$ geometry strictly beats the specified mixed-alphabet support-enumerator Delsarte LP). In \texttt{verify\_anchor\_and\_mrlrc.py}, we regression-tested $C_{q,\ell,z}(N)$ across $52$ benchmark cases spanning full-length GW/DM tight binary and nonbinary RS codes ($q \in \{2,3,4,5,7\}$), $18$ shortened $\GF(256)$ RS codes from~\cite{Dinh2022,BBDST2022,Vignesh2026}, $5$ shortened $\GF(16)/\GF(64)$ MDS codes, and all $5$ Baer-subline/Norm-One exact-optimum cases ($s = 3,4,5,6,8$), observing $0$ violations and $14$ exact ties.

\begin{table}[t]
\centering
\caption{Comparison of single-erasure $\F_2$-linear repair bandwidth lower bounds (in wire bits/symbol) on practical shortened RS codes ($r = 4, z = 3$). Profile lists a surviving anchor-feasible scalar rank profile (relaxation witness, not an asserted achievable scheme). $^*$Combined local-search sweep on Intel ISA-L Cauchy $\mathrm{RS}(20,16)$ verified in \texttt{verify\_lb\_theorem.py}.}
\label{tab:rs-bounds}
\scriptsize
\setlength{\tabcolsep}{3.2pt}
\begin{tabular}{@{}lrrrrr@{\;\;}ll@{}}
\toprule
Shortened RS Code / Field & GW16~\cite{GW2017} & DM17~\cite{DM2017} & Cut-Set & $C$ & \multicolumn{2}{c}{All-Anchor (Thm.~\ref{thm:anchor-general})} & Best Linear Achieved \\
\midrule
$\mathrm{RS}(14,10) / \GF(256)$ & $27.26$ & $28$ & $26$ & $\mathbf{35}$ & $\mathbf{35}$ & $(2^4 3^9)$ & $52$~\cite{LWJ2019,BBDST2022} / $62$~\cite{Dinh2022} ($50$~\cite{Vignesh2026}) \\
$\mathrm{RS}(16,12) / \GF(256)$ & $34.49$ & $36$ & $30$ & $\mathbf{42}$ & $\mathbf{42}$ & $(2^3 3^{12})$ & $60$~\cite{Dinh2022} ($57$~\cite{Vignesh2026}) \\
$\mathrm{RS}(20,16) / \GF(256)$ & $50.03$ & $52$ & $38$ & $\mathbf{56}$ & $\mathbf{56}$ & $(2^1 3^{18})$ & $83$ min / $85.00$ avg / $88$ worst$^*$ \\
$\mathrm{RS}(32,28) / \GF(65536)$ & $104.44$ & $107$ & $124$ & $142$ & $\mathbf{147}$ & $(4^8 5^{23})$ & open ($< 448$ naive) \\
$\mathrm{RS}(64,60) / \GF(65536)$ & $276.69$ & $282$ & $252$ & $\mathbf{315}$ & $\mathbf{315}$ & $(5^{63})$ & open ($< 960$ naive) \\
\bottomrule
\end{tabular}
\end{table}

\section{Reproducibility, Formalization, and Companion Artifacts}
\label{sec:artifacts}

All infinite-family theorems in Sections~\ref{sec:baer-all-s}--\ref{sec:anchor} are proved analytically in the text. Selected all-$s$ algebraic and arithmetic cores are formally machine-checked in pure-kernel Lean~4.37.1, and all finite instances, computer-assisted bounds (Appendix~\ref{app:mrlrc} and the $s = 2$ endpoint of Theorem~\ref{thm:mr-dichotomy}), and numerical tables are backed by standalone, standard-library-only Python verifiers bundled in \texttt{anc/} and wired into \texttt{bash verifiers/verify\_all.sh} in our public repository (\url{https://github.com/jameskurz-filecoin/storage-research}):
\begin{itemize}
\item \textbf{All-$s$ Pure-Kernel Lean~4.37.1 Formalization (\texttt{Char2TraceRepairV2.lean}, $26$ public theorems):} Pure-kernel Lean~4.37.1 module ($0$ \texttt{sorry}, $0$ \texttt{native\_decide}, standard axioms only, bundled in \texttt{anc/}) checking the core algebraic and arithmetic inequalities across all $s \ge 3$ and all odd $p \ge 3$: the Grassmann chord inequality, strict maximizer, untouched $E \ge 2$ bound, and strict $\F_2$-vs-$\F_q$ separation (Theorems~\ref{thm:baer-all-s} and~\ref{thm:mobius-sep}); the universal generalized-$k$ $4$-cycle arithmetic optimality inequality for all $s \ge 4$ and $1 \le k \le 4s$ (Theorem~\ref{thm:normone-mr}); the $Q^+(3, q)$ rigidity power-of-two threshold (Lemma~\ref{lem:rigidity}); the algebraic cores of Theorem~\ref{thm:delsarte-all-s} (closed-form $a_{\mathrm{ord}}$ vanishing, divisibility by $q^2$, and nonnegativity; integrality and nonnegativity of the $10$ complementary dual polynomials $c'_{\mathrm{ord}}(r)$; and Griesmer separation); the abstract characteristic-$2$ Artin--Schreier trace identity and adjoint injectivity of Theorem~\ref{thm:on-conic-uncond}; and the six all-$(p \ge 3, s \ge 3)$ odd-characteristic algebraic inequalities of Theorem~\ref{thm:odd-char-capset} (chord inequality, codimension-$\delta$ chord inequality, small-$s \in \{3, 4\}$ cap dominance at $\delta \ge 1$, rank-$1$-free Gauss-sum rigidity threshold $p^2 - 3p + 1 \ge 1$, $\mathcal{R}_1$ exclusion $2s < p^s - 1$, and projective pigeonhole rotations). (These formalize the algebraic/arithmetic cores rather than full finite-geometry or MacWilliams-transform foundations; the repository also retains the Lean~4.20.0 concrete $\GF(256)$ dual-basis trace-recovery check \texttt{TraceRepair.lean}.)
\item \textbf{Version-2 Analytic Theorem Verifiers (\texttt{verify\_001c\_v2\_new\_theorems.py} and \texttt{verify\_001c\_v2\_extensions.py}, bundled in \texttt{anc/}):} Independently verify: Theorem~\ref{thm:on-conic-uncond}(1)--(2) across $100\%$ of off-$U$ targets at $s \in \{2, 3, 4, 5\}$ ($10/10, 54/54, 238/238, 990/990$, $0$ failures) and Theorem~\ref{thm:on-conic-uncond}(3) via explicit M\"obius pullback of the actual degree-$\le 2$ repair polynomials by $\mathrm{Stab}_{\PGL(2,q)}(u_T)$ checking full target $\F_2$-rank $2s$, $b_{u_1} = b_{u_2} = s$, and exact partial bandwidth $B_{\mathrm{unt}}^*(s)$ across all $36/36$ ($s = 3$) and $136/136$ ($s = 4$) pairs $\{u_1, u_2\} \subset \mathbb{P}^1(\F_q)$; Theorem~\ref{thm:delsarte-all-s} closed-form $a_{\mathrm{ord}}$ against direct bivariate Krawtchouk transforms at $s \in \{3, 4, 5, 6\}$ and full MacWilliams transforms of $c'_{\mathrm{ord}}$ at $s \in \{3, 4\}$ (with alternating-sum checks at $s \in \{5, 6\}$) plus Griesmer bounds through $s = 20$; Theorem~\ref{thm:mr-dichotomy} necessity across all unequal ordered pairs $(\lambda, \mu) \in (\F_{q^2}\setminus\{0,1\})^2$ ($182$ unequal ordered pairs out of $196$ total at $s = 2$, and all $s \in \{2, 3, 4, 5\}$) via Frobenius-orbit representatives, norm obstructions, and explicit $2\times 2$ cycle-syndrome determinants (sufficiency is proved analytically); Theorem~\ref{thm:odd-char-capset}'s rank-$1$-orbit Gauss-sum cancellation, codimension-$\delta$ chord bounds, conic construction at $p \in \{3, 5, 7, 11\}$ ($s = 3$), embedded $(p = 3, s = 4)$ conic construction (savings $5 = s + p - 2$), and standard on-conic GRS target bijectivity across all $700/700$ off-$U$ targets at $(p = 3, s = 3)$; and Proposition~\ref{prop:mod3-extensions}'s explicit finite-field ratio-set direct-sum schemes over Frobenius-verified irreducible extensions $\F_{8^t}$ ($t \in \{3, 4, 5\}$) and $r = 4$ polynomial-factor scheme (checking both full target $\F_2$-rank and per-helper bandwidth).
\item \textbf{Repository Verifiers (\texttt{verify\_infinite\_normone.py} and \texttt{verify\_anchor\_and\_mrlrc.py}):} Cross-check full code decoding on $240/240$ binary basis codewords ($s=4$), $1{,}512/1{,}512$ ($s=6$), and $32{,}896/32{,}896$ column-pair rotations ($s=8$); $52/52$ anchor regression checks ($0$ violations); and all Appendix~\ref{app:mrlrc} Baer-subline coset checks ($4{,}112$ sublines, $1{,}820$ tag sets, $82/84$b bounds, and $3 \times 248 = 744$ binary basis codewords across all three $110$b MR-LRC sites on $Z$).
\item \textbf{Companion C11 SIMD Codecs:} Deferred to a companion systems study, the repository includes the buffer-isolated split-slice C11 SIMD codec \texttt{bench\_normone\_68b.c} (SHA-256 verified with $1$-bit corruption negative controls on Apple M4~Pro NEON and AMD Zen~5 AVX-512 GFNI) and live Intel ISA-L Cauchy $\mathrm{RS}(20,16)$ evaluations ($85.00$b average, $83$b min, $88$b worst).
\end{itemize}

\section{Conclusion and Open Problems}
\label{sec:conclusion}

We determined the exact $\F_2$-linear trace-repair bandwidth of an infinite family of both standard on-conic $[q+2, q-1]$ GRS codes and off-conic non-GRS MDS codes on a Baer subline ($q = 2^s$, all $s \ge 3$) and of every even-$s$ Norm-One MR grid code $T_{3\times(2^s+1)}(1,1,2)/\F_{2^{2s}}$ in the per-shard direct-helper model. Bit-level projection beats optimal $\F_q$-subfield repair by exactly $2^{s-1} - s$ bits via an explicit trace-adjoint map $\Gamma$, norm-balancing rotation $u_0 = x_T/\sqrt{\Norm(x_T)}$, and $\mathrm{Stab}_{\PGL(2,q)}(u_T)$, while the final bit of the lower bound comes from $Q^+(3,q)$ two-regulus rigidity rather than kernel counting or the row-space and complementary null-space mixed-alphabet Delsarte LP relaxations (proved analytically for every $s \ge 3$). A Vieta--M\"obius proof resolves maximal recoverability of the Norm-One grid family for unrestricted multipliers across all $s \ge 3$ (with $s = 2$ verified exhaustively), and Theorem~\ref{thm:odd-char-capset} establishes an unconditional exponential odd-characteristic collapse $S^*(p, s) \le \max(m_2(s - 1, p), s + \frac{2}{p}(\sqrt{p\,\Gamma_{p,3}})^s) = O_p(p^{(1 - \varepsilon_p)s})$ via rank-$1$-free Gauss-sum rigidity and bucketed Ellenberg--Gijswijt bounds, characterizing characteristic~$2$ and determining $P_1^*(p, 3) = 3p^3 - p + 2$ for every odd prime $p \ge 3$.

Three open problems remain:
\begin{enumerate}
\item \textbf{Tight odd-characteristic asymptotics for $s \ge 4$:} Theorem~\ref{thm:odd-char-capset} proves $s + p - 2 \le S^*(p, s) \le \max\bigl(m_2(s-1, p),\, s + \frac{2}{p}(\sqrt{p\,\Gamma_{p,3}})^s\bigr)$ for all odd $p \ge 3, s \ge 3$ (exact $p + 1$ at $s = 3$, and $S^*(p, 4) \le p^2 + 1$ at $s = 4$). Can explicit odd-characteristic trace-adjoint schemes achieve $S^*(p, s) = \Omega_p(p^{s/2})$ (e.g., matching the ovoid bound $p^2 + 1$ at $s = 4$), or is the true optimum bounded by $m_2(s - 1, p)$ for all $s \ge 3$?
\item \textbf{Exact bit-level optima at $t \equiv 1, 2 \pmod{3}$ ($t \ge 4$) and $r \ge 4$:} Proposition~\ref{prop:mod3-extensions} establishes strict separations $\ge 2^{s-1} - s$ ($t \equiv 2 \pmod 3$, or $r \ge 4$ at $t = 2$) and $\ge 2^s - 2s$ ($t \equiv 1 \pmod 3$, $t \ge 4$). Can sharper constructions achieve $\Theta(s \cdot 2^s)$ savings at $r = 4$ or $t = 4$?
\item \textbf{Closing the $26$-bit MR-LRC gap ($84 \le B_{\mathrm{lin}}^*(Z) \le 110$ on $T_{3\times 12}(0,1,2)$ in Appendix~\ref{app:mrlrc}):} Raising the lower bound above $84$ bits requires subspace-realizability constraints on $W \le \F_{256}^2$ (such as bounding $|f^{-1}(d_1\F_{16} \cup d_2\F_{16})|$ for the $\F_2$-quadratic map $f(u, v) = u^{16} v$ on $W$), while better dual-space constructions may narrow the gap from above.
\end{enumerate}

\section*{Acknowledgment}
AI research assistants (large language models) assisted with algebraic exploration, verification scripts, Lean~4 formalization, literature cross-checks, and manuscript editing; all theorems, proofs, Lean modules, and standalone verification scripts were independently checked by the author, who takes full responsibility for the entire manuscript.

\appendix
\renewcommand{\thetheorem}{\thesection.\arabic{theorem}}
\renewcommand{\theHtheorem}{\thesection.\arabic{theorem}}
\setcounter{theorem}{0}

\section{Three-Site MR-LRC \texorpdfstring{$T_{3\times 12}(0, 1, 2)/\GF(256)$}{T\_\{3x12\}(0, 1, 2)/GF(256)}: Baer-Subline Bounds and Uniform 110-Bit Witnesses}
\label{app:mrlrc}

While the main body of this paper focuses on infinite-family closed-form theorems, we record here our concrete finite-field analysis of double-erasure repair inside a single geographic site for $3$-site single-local-parity MR-LRCs $T_{3\times n}(0, 1, 2)$ over $\GF(256)$ (\texttt{0x11d}), where $a = 0$, $b = 1$ (local XOR row parities $R_0, R_1, R_2$), and $h = 2$ global parities ($N = 3n$, $k = 3n - 5$). Following~\cite{GHJY2014,GGY2020}, the \emph{Subfield-Coset Frobenius MR-LRC} chooses $n \le 16$ distinct column tags $Z = \{z_0, \dots, z_{n-1}\} \subseteq Q := \GF(16) \subset \GF(256)$ and three site multipliers $d_0, d_1, d_2 \in \GF(256)^\times$ in pairwise distinct cosets of $Q^\times$ (concretely $d_0=1, d_1=2, d_2=3$), with global parities
\begin{equation}
\label{eq:mrlrc-h2}
\gamma^{(1)}_{i,j} = z_j, \qquad \gamma^{(2)}_{i,j} = d_i\, z_j^2 \qquad (i \in \{0, 1, 2\},\; 0 \le j < n).
\end{equation}
Every maximal $5$-erasure pattern ($3+1+1$ or $2+2+1$) is invertible because $z_j \in Q$ gives Vandermonde determinants inside each site and $d_{i_1}/d_{i_2} \notin Q^\times$ prevents $d_{i_2}\delta_2 + d_{i_1}\delta_1 = 0$ for $\delta_1, \delta_2 \in Q^\times$. When Site~$0$ suffers a double failure $\{(0, j_1), (0, j_2)\}$, recovering $(0, j_1)$ reconstructs $(0, j_2)$ locally via $R_0$ with $0$ extra WAN bits. Full-symbol baselines require $8(2n-3)$ WAN bits (exact $2$-global single-dual minimum: $168$ bits at $n=12$) or $16(n-1)$ bits (drop-$1$: $176$ bits); a closed-form subfield-coset trace scheme achieves $12(n-1)$ bits ($132$ bits at $n=12$) by collapsing one remote site into $Q$; and a rack-aware star gateway requires exactly $2\ell = 16$ WAN bits (by the $(1,3,1)$ MR property).

\begin{theorem}[Baer-Subline Bounds and Uniform $110$-Bit Witnesses for $T_{3\times 12}(0, 1, 2)$]
\label{thm:mrlrc-baer}
Consider double-erasure repair inside a single site on $T_{3\times 12}(0, 1, 2)$ over $\GF(256)$ in the per-shard direct-helper $\F_2$-linear model.
\begin{enumerate}
\item \textbf{Baer-subline coset intersection.} Let $d_1 Q^\times$ and $d_2 Q^\times$ be any two distinct multiplicative cosets of $Q^\times = \GF(16)^\times$ in $\GF(256)^\times$. Across all $4{,}112$ Baer $\F_{16}$-sublines $L \subset \PG(1, 256)$, the set of ordered intersection sizes $(|L \cap d_1 Q^\times|,\; |L \cap d_2 Q^\times|)$ is precisely
\begin{equation}
\label{eq:baer-coset}
\{0, 1, 2\}^2 \cup \{(15, 0),\; (0, 15)\}.
\end{equation}
\item \textbf{Universal same-site pair bound ($79$b at $n = 12$).} For \emph{every} $T_{3\times n}(0, 1, 2)/\GF(256)$ MR-LRC (not restricted to~\eqref{eq:mrlrc-h2}), every $\F_2$-linear scheme satisfies
\begin{equation}
\label{eq:mrlrc-79}
\begin{aligned}
\sum_{i=1}^2 \sum_{0 \le j < k < n} \left(2^{\max(0,\, 8 - b_{i,j} - b_{i,k})} - 1\right) &\le 255 \\
\implies B &\ge \max_{0 \le r \le 7} \left\lceil \frac{n(n-1)\bigl((2+r)2^{7-r} - 1\bigr) - 255}{2^{7-r}(n-1)} \right\rceil,
\end{aligned}
\end{equation}
yielding $B \ge 29, 45, 79, 112$ bits at $n = 6, 8, 12, 16$ respectively (strictly tightening the $72$-bit GW-style counting bound at $n = 12$).
\item \textbf{Computer-assisted subfield-coset lower bounds ($82$ bits across all $1{,}820$ tag sets, $84$ bits for affine-plane complements).} For the Subfield-Coset Frobenius code~\eqref{eq:mrlrc-h2} at $n = 12$, the $\binom{16}{12} = 1{,}820$ choices of $Z \subset Q$ form exactly two $\mathrm{AGL}(4, 2)$-orbits according to the four omitted tags $\{a, b, c, d\} = Q \setminus Z$:
\begin{itemize}
\item $1{,}680$ affinely independent complements ($a+b+c+d \neq 0$; difference-matching multiplicities $4^9, 5^6$): every $\F_2$-linear scheme requires at least $82$ WAN bits;
\item $140$ affine-plane complements ($a+b+c+d = 0$; multiplicities $4^{12}, 6^3$): every $\F_2$-linear scheme requires at least $84$ WAN bits.
\end{itemize}
In particular, the canonical affine-plane tag set $Z = \{0, 1, 10, 11, \allowbreak 68, 69, \allowbreak 78, 79, \allowbreak 146, 147, \allowbreak 152, 153\}$ (under \textup{\texttt{0x11d}}) omits $\{214, 215, \allowbreak 220, 221\}$, which satisfies $214 \oplus 215 \oplus 220 \oplus 221 = 0$, so the $84$-bit lower bound applies to $Z$.
\item \textbf{Uniform $110$-bit all-site witnesses on $Z$.} For the affine-plane tag set $Z$ on $T_{3\times 12}(0, 1, 2)/\GF(256)$ with $(d_0, d_1, d_2) = (1, 2, 3)$, joint-$3$-site dual-space witnesses achieve $110$ WAN bits ($40 + 70$) uniformly across \emph{all three sites} (Site~$0$: $[80, 40, 70]$; Site~$1$: $[70, 80, 40]$; Site~$2$: $[70, 40, 80]$; $-34.5\%$ vs.\ $168$-bit exact $2$-global min, $-37.5\%$ vs.\ $176$-bit drop-$1$), repairing all $66$ erased pairs per site (by adjusting the failed-site row parity $R_{\mathrm{fs}}$). Hence $84 \le B_{\mathrm{lin}}^*(Z) \le 110$ on $Z$ (an open $26$-bit gap; for arbitrary $12$-tag sets $Z' \subset Q$, Part~(3) gives $B_{\mathrm{lin}}^*(Z') \ge 82$, while constructing $110$-bit witnesses for other tag sets is not asserted).
\end{enumerate}
\end{theorem}

\begin{proof}
(1) Each set $C_i := d_i Q^\times \cup \{0, \infty\}$ ($i \in \{1, 2\}$) is itself a Baer $\F_{16}$-subline of $\PG(1, 256)$. Two distinct Baer $\F_{16}$-sublines share at most $2$ points (any $3$ shared points can be mapped to $\{0, 1, \infty\}$ by $\PGL(2, 256)$, forcing both sublines to equal $Q \cup \{\infty\}$). Thus any Baer subline $L \notin \{C_1, C_2\}$ meets each of $d_1 Q^\times$ and $d_2 Q^\times$ in at most $2$ points (attaining $(0, 0)$, for example, when $L = d' Q^\times \cup \{0, \infty\}$ for one of the other $15$ cosets $d' Q^\times$), whereas $L = C_1$ gives $(15, 0)$ and $L = C_2$ gives $(0, 15)$. Exhaustive enumeration of all $4{,}112$ sublines across all $16$ coset ratios in \texttt{verify\_anchor\_and\_mrlrc.py} confirms that every pair in $\{0,1,2\}^2 \cup \{(15,0),(0,15)\}$ is attained and no others occur.

(2) In any $T_{3\times n}(0,1,2)$ MR-LRC, no nonzero repair dual $v \in V$ ($\dim_{\F_2} V = 8$) can vanish on $3$ nodes inside one remote site (which forms an invertible $(1,3,1)$ MR pattern forcing $v \propto R_{i'}$ and $v_{0,j_1}=0$) nor on $2+2$ nodes across both remote sites (invertible $(1,2,2)$ MR pattern). Hence every nonzero $v \in V$ belongs to at most one same-site pair intersection $K_{i,j} \cap K_{i,k}$ across both remote sites, proving the left-hand packing inequality in~\eqref{eq:mrlrc-79}. For each integer $r \in \{0, \dots, 7\}$, the integer supporting secant to $s \mapsto 2^{\max(0, 8-s)} - 1$ through $s = r$ and $s = r + 1$ satisfies $2^{\max(0, 8-s)} - 1 \ge \bigl((2+r)2^{7-r} - 1\bigr) - 2^{7-r} s$ for all $s \in \mathbb{Z}_{\ge 0}$. Summing over all $2\binom{n}{2} = n(n-1)$ pairs (where each node $b_{i,j}$ appears in $n-1$ pairs) yields $n(n-1)\bigl((2+r)2^{7-r} - 1\bigr) - 2^{7-r}(n-1)B \le 255$, proving~\eqref{eq:mrlrc-79} (taking $r = 4, 5, 6, 6$ gives $29, 45, 79, 112$ at $n = 6, 8, 12, 16$). Exhaustive enumeration over all $\binom{20}{8} = 125{,}970$ sorted single-site profiles in $\{0, \dots, 8\}^{12}$ satisfying within-site kernel-intersection inequalities confirms that budget $78$ has minimum pair cost $270 > 255$, while budget $79$ admits $(3^9, 4^3)$ and $(3^8, 4^4)$ with pair cost $135 + 116 = 251 \le 255$, so $79$ is exact for universal constraints alone.

(3) On the subfield-coset code~\eqref{eq:mrlrc-h2}, remote evaluations take the form $g_{i,j} = \alpha_i + u z_j + d_i v z_j^2$, and $g \mapsto (u, v) \in \F^2$ is injective (image $W \le \F^2$, $\dim_{\F_2} W = 8$). For each $i \in \{1, 2\}$ and $\delta \in Q^\times$, the $30$ direction subspaces $L_{i,\delta} := \{g \in V : u = d_i \delta v\}$ have pairwise trivial intersections (slopes in $d_1 Q^\times \sqcup d_2 Q^\times$), so $\sum_{i,\delta} (2^{\dim L_{i,\delta}} - 1) \le 255$, and every same-site pair with $z_j + z_k = \delta$ satisfies $K_{i,j} \cap K_{i,k} \subseteq L_{i,\delta}$ (moreover $g_{i,j} = g_{i,k}$ identically on $L_{i,\delta}$, so $K_{i,j} \cap L_{i,\delta} = K_{i,k} \cap L_{i,\delta}$ has dimension at least $\max(8 - b_{i,j} - b_{i,k},\; \dim L_{i,\delta} - \min(b_{i,j}, b_{i,k}))$).

We first prove the \emph{Baer-subline rigidity fact}: if an $8$-dimensional $\F_2$-subspace $W \le \F_{256}^2$ meets at least $6$ projective lines in dimension $4$, then its dimension-$4$ lines form a full $17$-point Baer $\F_{16}$-subline. Indeed, mapping three such lines to $\{0, 1, \infty\}$ via $\PGL(2, 256)$ forces $W \cap (\{0\}\times\F_{256}) = \{0\}\times T_2$ and $W \cap (\F_{256}\times\{0\}) = T_1\times\{0\}$ ($\dim_{\F_2} T_1 = \dim_{\F_2} T_2 = 4$), so $W = T_1 \times T_2$, and meeting the diagonal line $1$ in dimension $4$ forces $T_1 = T_2 =: T$. Then a line $\lambda \in \F_{256}^\times$ meets $W = T \times T$ in dimension $4$ iff $\lambda T = T$; the multiplier set $K := \{\lambda \in \F_{256} : \lambda T \subseteq T\} = \{0\} \cup \{\lambda \neq 0 : \lambda T = T\}$ is a subfield of $\F_{256}$ (closed under addition, multiplication, and inverses of nonzero elements), so $|K| \in \{2, 4, 16\}$ and the number of dimension-$4$ lines is $|K| + 1 \in \{3, 5, 17\}$. Hence $\ge 6$ dimension-$4$ lines forces $K = \F_{16}$ and a full $17$-point Baer $\F_{16}$-subline $L$.

Consequently, if $\ge 6$ lines meet $W$ in dimension $4$, those $17$ pairwise-disjoint $4$-dimensional subspaces already partition all $17 \cdot 15 = 255$ nonzero vectors of $W$, leaving $\dim L_{i,\delta} = 0$ on every direction outside $L$. Across all $125{,}970$ sorted single-site profiles in $\{0,\dots,8\}^{12}$ satisfying within-site kernel packing, the global minimum single-site budget is $B_i \ge 37$, pair cost $0$ requires $b_{i,j} + b_{i,k} \ge 8$ for all pairs (hence $B_{\text{other}} \ge 48$, achieved by $4^{12}$), and pair cost $\le 30$ requires $B_i \ge 46$. By Part~(1), either $L \in \{C_1, C_2\}$ (so the other site has all $15$ directions at dimension $0$, forcing pair cost $0$ and $B_{\text{other}} \ge 48$, hence $B_1 + B_2 \ge 37 + 48 = 85$) or $|L \cap d_i Q^\times| \le 2$ for both sites (so each site has direction capacity $\le 30$, forcing $B_i \ge 46$ and $B_1 + B_2 \ge 92$). Thus any scheme with $B \le 84$ has at most $5$ dimension-$4$ directions across both cosets combined (and whenever at least $2$ directions require minimal dimension $h^{\min} = 4$, no direction can have actual dimension $\ge 5$ since $5 + 4 > 8$).

Second, if three dimension-$4$ directions lie in one coset $d_i Q^\times$, no direction in that coset can have intersection dimension $3$: mapping those three directions to $\{0, 1, \infty\}$ via $\PGL(2, Q)$ puts $W = T \times T$ ($\dim_{\F_2} T = 4$), and any remaining coset direction maps to $\lambda \in Q^\times \setminus \{1\}$. If $\dim_{\F_2}(T \cap \lambda T) = 3$, then $T_k := \sum_{m=0}^k \lambda^m T$ has $d_0 = 4$, $d_1 = 5$, and nonincreasing increments $1 = d_1 - d_0 \ge d_2 - d_1 \ge \dots \ge 0$; once $d_k = d_{k-1}$, $T_{k-1}$ is an $\F_2(\lambda)$-subspace, whose $\F_2$-dimension must be divisible by $[\F_2(\lambda) : \F_2] \in \{2, 4\}$. For $[\F_2(\lambda) : \F_2] = 2$, $T_2 = T_1$ has odd dimension $5$ (impossible); for $[\F_2(\lambda) : \F_2] = 4$, $T_4 = T_3$ has dimension $\le 7$ (impossible, since $4 < d_3 \le 7$ cannot be a multiple of $4$). Hence, whenever $\ge 3$ directions in one coset have minimal required dimension $4$, every direction in that coset with minimal required dimension $\ge 3$ must actually have dimension $4$, forcing $\#\{\delta : h^{\min}_{i,\delta} \ge 3\} \le 5$.

Finally, every $12$-subset of $Q \cong \F_2^4$ is $\mathrm{AGL}(4, 2)$-equivalent to either the affinely independent canonical set $Z_{\mathrm{ind}} = \F_2^4 \setminus \{0,1,2,4\}$ ($|\mathrm{Aut}(Z_{\mathrm{ind}})| = 192$) or the affine-plane canonical set $Z_{\mathrm{pln}} = \F_2^4 \setminus \{0,1,2,3\}$ ($|\mathrm{Aut}(Z_{\mathrm{pln}})| = 2{,}304$). Because the scalar rank-and-direction relaxation solved above depends only on the additive difference-edge graph $\{(z_j, z_k) : z_j + z_k = \delta\}$ on $Z \subset \F_2^4$ and the scalar direction bounds $\le 5$ (and $\dim \neq 3$ when $\ge 3$ directions hit~$4$), every constraint of this relaxation is invariant under the affine automorphism group $\mathrm{Aut}(Z) \le \mathrm{AGL}(4, 2)$ (even though $\mathrm{AGL}(4, 2)$ maps are not $\F_{16}$-linear). Direct exhaustive $\mathrm{Aut}(Z)$-orbit enumeration in \texttt{verify\_anchor\_and\_mrlrc.py} inspects all $3{,}394$ $\mathrm{Aut}(Z_{\mathrm{ind}})$-orbits covering all $418{,}652$ labeled single-site candidates ($149{,}493$ survivors) to eliminate every total $T \in \{79, 80, 81\}$ ($0$ valid pairs), and inspects all $8{,}228$ $\mathrm{Aut}(Z_{\mathrm{pln}})$-orbits covering all $8{,}679{,}535$ labeled single-site candidates ($801{,}205$ survivors) to eliminate every total $T \in \{79, 80, 81, 82, 83\}$ ($0$ valid pairs). Feasible scalar relaxation certificates survive at $82$ bits ($(3^7, 4^5) \times 2$, direction capacity $226$) and $84$ bits ($(3^6, 4^6) \times 2$, direction capacity $210$).

(4) Verified directly from \nolinkurl{mrlrc_t3x12_uniform_110b_witnesses.json} in \nolinkurl{verify_anchor_and_mrlrc.py}: dual orthogonality $D G^T = 0$, zero rank on the second erased coordinate, full rank $8/8$ on the target-difference map for all $\binom{12}{2} = 66$ erased pairs per site ($198/198$ pairs total), exact per-site bit totals, and bit-exact recovery on all $3 \times (31 \times 8) = 744$ binary basis codewords ($248$ per site, proving correctness over all $2^{248}$ codewords for $Z$).
\end{proof}

\begin{figure}[t]
\centering
\includegraphics[width=\textwidth]{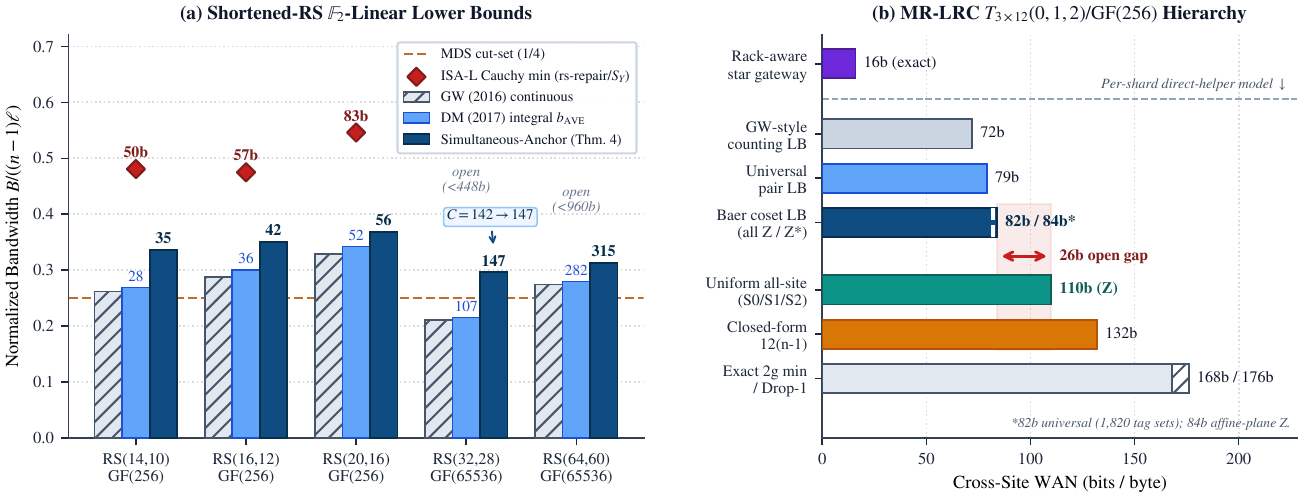}
\caption{(a) Normalized single-erasure $\F_2$-linear repair bandwidth $B / ((n-1)\ell)$ on five shortened RS codes comparing GW16~\cite{GW2017}, DM17 $b_{\mathrm{AVE}}$~\cite{DM2017}, the $1/4$ MDS cut-set line, our Simultaneous-Anchor bound (Theorem~\ref{thm:anchor-general}), and best single-node ISA-L Cauchy linear schemes on $\GF(256)$ ($52$b subspace RS~\cite{BBDST2022}, $60$b Cauchy~\cite{Dinh2022}, $50/57$b from~\cite{Vignesh2026}, and $83$b min / $85.00$b avg via local-search sweep on $\mathrm{RS}(20,16)$ in Table~\ref{tab:rs-bounds}). (b) Three-band bandwidth hierarchy for $3$-site MR-LRC $T_{3\times 12}(0,1,2)/\GF(256)$ (Theorem~\ref{thm:mrlrc-baer}), showing the computer-assisted $82/84$-bit Baer-coset lower bound, uniform $110$-bit all-site witnesses on $Z$, and the $26$-bit open gap.}
\label{fig:anchor-mrlrc}
\end{figure}

Fig.~\ref{fig:anchor-mrlrc} visualizes both the shortened-RS lower-bound hierarchy of Theorem~\ref{thm:anchor-general} and the $T_{3\times 12}(0,1,2)$ MR-LRC bandwidth hierarchy of Theorem~\ref{thm:mrlrc-baer}; Table~\ref{tab:mrlrc-summary} summarizes our $T_{3\times n}(0,1,2)$ bounds and achieved schemes across $n \in \{6, 8, 12, 16\}$.

\begin{table}[t]
\centering
\caption{Cross-site WAN wire bits/byte for single-site double-erasure repair on Subfield-Coset Frobenius MR-LRCs $T_{3\times n}(0,1,2)/\GF(256)$ in the per-shard direct-helper $\F_2$-linear model (rack-aware star gateway minimum: $16$ bits for all $n$). At $n=12$, computer-assisted lower bounds give $82$b across all $1{,}820$ tag sets and $84^*$b for affine-plane complements including $Z$, paired with uniform $110/110/110$ all-site witnesses on $Z$ ($66/66$ pairs per site and $3 \times 248 = 744$ binary basis codewords verified).}
\label{tab:mrlrc-summary}
\scriptsize
\setlength{\tabcolsep}{2.4pt}
\begin{tabular}{@{}lrrrrrr@{\;\;}lr@{}}
\toprule
MR-LRC Grid ($\GF(256)$) & Exact 2g / Drop-1 & GW Cnt & Univ.\ Pair & Baer ($Z^*$) & $12(n{-}1)$ & \multicolumn{2}{c}{Uniform Achieved} & Cut (vs.\ 2g) \\
\midrule
$T_{3\times 6}(0,1,2)$ & $72 / 80$ & $24$ & $29$ & --- & $60$ & $49$ & (Site~$0$) & $31.9\%$ \\
$T_{3\times 8}(0,1,2)$ & $104 / 112$ & $40$ & $45$ & --- & $84$ & $70$ & (Site~$0$) & $32.7\%$ \\
$T_{3\times 12}(0,1,2)$ & $168 / 176$ & $72$ & $\mathbf{79}$ & $\mathbf{82 / 84^*}$ & $132$ & $\mathbf{110}$ & (all 3 sites) & $\mathbf{34.5\%}$ \\
$T_{3\times 16}(0,1,2)$ & $232 / 240$ & $111$ & $112$ & --- & $180$ & $154$ & (Site~$0$, $2$-trans.) & $33.6\%$ \\
\bottomrule
\end{tabular}
\end{table}

\end{document}